\pdfoutput=1

\documentclass[10pt,twocolumn]{article}

\usepackage[letterpaper,hmargin=0.875in,vmargin=1in,columnsep=0.25in]{geometry}
\usepackage{times}
\usepackage{microtype}
\usepackage{graphicx}
\usepackage{booktabs}
\usepackage{algorithm}
\usepackage[noend]{algorithmic}
\usepackage[round]{natbib}
\usepackage[font=small]{caption}
\usepackage[hidelinks]{hyperref}
\hypersetup{
  pdftitle={Validating Identifying Functionals Across Causal Diagrams},
  pdfkeywords={Causal Inference, Causal Effect Identification, Do-Calculus, Data Fusion, Machine Learning},
}

\usepackage{amsmath}
\usepackage{amssymb}
\usepackage{mathtools}
\usepackage{amsthm}

\usepackage[T1]{fontenc}
\usepackage{multirow}
\usepackage{enumitem}
\usepackage{tikz}
\usetikzlibrary{arrows.meta,positioning,calc,fit,backgrounds,shapes.misc}
\usepackage{pgfplots}
\pgfplotsset{compat=1.16}
\definecolor{rawc}{HTML}{2A78D6}
\definecolor{normc}{HTML}{EB6834}
\definecolor{certc}{HTML}{2A78D6}
\definecolor{failc}{HTML}{D03B3B}

\usepackage[appendix=append,bibliography=common]{apxproof}
\makeatletter
\def\axp@section#1{\makeatother}
\makeatother

\theoremstyle{plain}
\newtheoremrep{theorem}{Theorem}[section]
\newtheoremrep{proposition}[theorem]{Proposition}
\newtheoremrep{lemma}[theorem]{Lemma}
\newtheoremrep{corollary}[theorem]{Corollary}
\theoremstyle{definition}
\newtheorem{definition}[theorem]{Definition}
\newtheorem{example}[theorem]{Example}
\theoremstyle{remark}
\newtheorem{remark}[theorem]{Remark}

\newcommand{\indep}{\mathrel{\perp\!\!\!\perp}}
\newcommand{\given}{\,|\,}
\newcommand{\doo}[1]{\mathrm{do}(#1)}
\newcommand{\An}{\mathrm{An}}

\newcommand{\De}{\mathrm{De}}
\newcommand{\Var}{\mathrm{Var}}
\newcommand{\dom}{\mathrm{dom}}
\newcommand{\cert}{\mathrm{cert}}
\newcommand{\D}{\mathcal{D}}
\newcommand{\Mod}{\mathbb{M}}
\newcommand{\aug}[2]{#1^{+}_{\overline{#2}}}
\newcommand{\Rr}[2]{\mathsf{R#1}^{#2}}
\newcommand{\rM}{\mathsf{M}}
\newcommand{\rC}{\mathsf{C}}
\newcommand{\rP}{\mathsf{P}}
\newcommand{\sem}[1]{[\![#1]\!]}
\newcommand{\HR}{\mathrm{HR}}
\newcommand{\ID}{\textup{\textsc{ID}}}
\newcommand{\IDDAG}{\textup{\textsc{ID-DAG}}}
\newcommand{\IDC}{\textup{\textsc{IDC}}}
\newcommand{\IDCDAG}{\textup{\textsc{IDC-DAG}}}
\newcommand{\CD}{\mathsf{CD}}
\newcommand{\CF}{\mathsf{CF}}
\newcommand{\Cc}{\mathcal{C}}
\newcommand{\fID}{f_{\mathrm{ID}}}
\newcommand{\bott}{\bot}

\tikzset{
  >={Stealth[length=4pt]},
  term/.style={draw, rounded corners=2pt, inner sep=2pt, font=\footnotesize, fill=white},
  inp/.style={term, fill=black!10},
  qry/.style={term, line width=1pt},
  rl/.style={font=\scriptsize\sffamily, fill=white, inner sep=0.8pt},
  dl/.style={font=\scriptsize, fill=white, inner sep=0.8pt, text=black},
  vtx/.style={circle, draw, inner sep=0pt, minimum size=5mm, font=\footnotesize},
  bi/.style={<->, dashed},
}

\title{Validating Identifying Functionals Across Causal Diagrams}

\author{Santtu Tikka\\
  Department of Mathematics and Statistics, University of Jyvaskyla, Finland\\
  \texttt{santtu.tikka@jyu.fi}}
\date{}

\begin{document}

\maketitle

\begin{abstract}
Causal identification results are stated relative to one causal diagram, yet diagrams are routinely revised, contested, and reused. When an identifying formula has already been derived and possibly estimated, the practical question is whether the functional that it defines remains valid under another diagram. We present an approach to validating it for arbitrary finite collections of observational, conditional, and interventional input distributions over discrete, continuous, or mixed variables. The approach is based on derivation DAGs: directed acyclic graphs that explicitly encode how the functional was obtained from the inputs. A derivation DAG separates two parts: a symbolic computation that builds the identifying formula without reference to a diagram, and a certificate, a finite set of separation statements about the diagram. If the certificate holds in a target diagram, the functional is valid there. Checking this takes one separation test per do-calculus step, and a statement that fails shows which part of the derivation must be replaced. Some valid functionals have no derivation whose certificate holds in the target; we certify many of them by dropping variables that are irrelevant there. In experiments with random diagrams that differ from the source by one edge, this recognizes at least 98\% of the valid functionals.
\end{abstract}

\section{Introduction}
\label{sec:intro}

Causal effect identification asks whether an interventional distribution can be computed from the distributions at hand, given qualitative knowledge encoded in a causal diagram. Building on do-calculus~\citep{pearl1995causal}, complete algorithms exist for the classical setting with a single observational input~\citep{tian2002general,huang2006identifiability,shpitser2006identification}, and search over the rules of do-calculus extends identification to arbitrary collections of observational, conditional, and interventional inputs~\citep{hyttinen2015calculus,tikka2021dosearch}. Such searches are sound, but for arbitrary inputs do-calculus is not complete: some queries are identifiable from a few observational marginals without any do-calculus derivation~\citep{kivva2026incompleteness}. In each case the result is an \emph{identifying formula}, which expresses the query in terms of the inputs and is then estimated from data. The map from inputs to query that it defines is the \emph{identifying functional}.

Every identification result is conditional on the diagram, and diagrams change. Domain experts may disagree about the direction of an edge, a reviewer might suspect an unobserved confounder, a study is repeated where a mechanism differs, or an analyst entertains several diagrams compatible with the data. By then an estimator for a specific functional may already be implemented, estimated, and reported. The question that matters is not whether the effect is identifiable in the revised diagram but whether the \emph{same} functional remains correct. We refer to answering this question as \emph{validation}.

Running identification again in the target diagram, or \emph{re-identification}, does not answer this question. Identification asks whether \emph{some} functional exists, and which one is returned depends on the procedure. Do-search~\citep{tikka2021dosearch}, for example, applies rules in a fixed or heuristic order and stops at the first derivation of the query, so it need not derive a specific functional, even one that is valid in the target. Checking whether the returned formula and the one in use define the same functional is itself nontrivial~\citep{tikka2017simplifying,freni2026verifying}, and the search becomes slow as diagrams grow (Section~\ref{sec:experiments}).

We approach validation through \emph{derivation DAGs} (directed acyclic graphs). A derivation DAG records how a query was obtained: its leaves are input distributions, its unique root is the query, and every vertex that is not a leaf records one application of a rule of do-calculus or of probability calculus (marginalization, conditioning, or the product of two distributions). Such graphs are natural byproducts of identification by search~\citep{tikka2019csi,tikka2021dosearch}. Algorithms that do not search return a formula without such a graph: ID for a single observational input~\citep{shpitser2006identification}, IDC for conditional effects~\citep{shpitser2006conditional}, and gID and c-gID for general identifiability and conditional generalized identifiability, which allow interventional inputs~\citep{lee2019general,kivva2022revisiting,kivva2023conditional}. They rely on do-calculus, which is complete for these problems~\citep{huang2006pearl,lee2019general,kivva2026incompleteness}, so each algorithmic step can be expressed as rule applications. Appendix~\ref{app:iddag} does this for all four: the resulting variants return a derivation DAG, without search, whenever the original algorithm succeeds. Our key observation is that a derivation DAG separates two things that an identifying formula conflates: a symbolic computation, which builds the formula without reference to a diagram, and a \emph{certificate}, a finite set of separation statements, which is the only place where the diagram enters. Validation then reduces to checking the certificate in the target.

Our contributions are as follows.
\begin{itemize}[leftmargin=*,itemsep=1pt,topsep=2pt]
\item We present an approach to validation based on derivation DAGs, which build an identifying formula by symbolic operations on the inputs (Section~\ref{sec:dg}). It covers arbitrary finite collections of observational, conditional, and interventional inputs, conditional queries, and target diagrams that may have additional variables, beyond the observational inputs and unconditional effects of \citet{freni2026verifying}; Appendix~\ref{app:densities} covers continuous and mixed variables.
\item We prove the validation theorem: if the certificate of a derivation obtained in the source also holds in the target, the functional is valid there. Checking this takes one separation test per do-calculus step. We add partial validation, local repair, and a result that validates a functional in a whole family of diagrams with one test (Section~\ref{sec:validation}).
\item We give a normalization that keeps the functional and lets the certificate hold in at least as many diagrams, and describe the limits of the approach: the test is sufficient but not necessary, and some valid functionals have no derivation that is admissible in the target, even for a single observational input. We certify many of them by dropping variables that are irrelevant in the target (Section~\ref{sec:limits}).
\item In experiments with more than 100\,000 diagrams that differ from the source by one edge, the test never accepted an invalid functional, was exact on four benchmark derivations, and recognized 98--99.9\% of valid functionals after normalization and dropping variables, from nearly all with one do-step to 93\% with four or more. The test takes about 20 microseconds per diagram and less than 40 with ten vertices. Re-identification by the ID algorithm is similarly fast but does not check a given functional, and for general inputs it requires a search, which slows down by a factor of about four per vertex (Section~\ref{sec:experiments}).
\end{itemize}

Among related work, \citet{freni2026verifying} formalize \emph{verification} of a given formula in a given diagram for observational formulas and unconditional effects; validation is verification in the target for arbitrary inputs and conditional queries. Their randomized falsifier is almost surely correct relative to a parametric family; our test is deterministic and sound for all positive models of the target, but only sufficient. DoVerifier~\citep{he2026uncovering} searches for rewrites of an expression into a reference expression in a given DAG instead of reusing a derivation. For collections of diagrams with an observational input, \citet{yvernes2026causal} prove that identifiability by a common formula does not imply identifiability by a common derivation; a derivation DAG whose certificate holds in a family of diagrams is such a common derivation, and \citet{hyttinen2015calculus} search for one over an equivalence class. Further related work is in Appendix~\ref{app:related}, and all proofs are in Appendix~\ref{app:proofs}.

\begin{toappendix}
\section{Related Work}
\label{app:related}
This appendix extends the brief discussion in Section~\ref{sec:intro}. We first review identification by do-calculus, then work that asks for one functional in several diagrams or verifies a given formula, and finally connections to robustness, estimation, and certifying algorithms.

\subsection{Identification and the Completeness of Do-Calculus}
Do-calculus~\citep{pearl1995causal} reduces identification to symbolic derivation. For a single observational input it is complete~\citep{huang2006pearl,shpitser2006identification}, and polynomial-time algorithms decide identifiability and return identifying functionals in the observational data setting~\citep{tian2002general,huang2006identifiability,shpitser2006conditional,shpitser2006identification}; the results extend to identification of counterfactual queries~\citep{shpitser2008complete}. We use the augmented formulation with intervention vertices~\citep{spirtes2000causation,dawid2002influence,hyttinen2015calculus,tikka2021dosearch}, in which every side condition is a single separation statement. Related calculi cover stochastic interventions~\citep{correa2020calculus}, cycles and selection bias~\citep{forre2020causal}, context-specific independences~\citep{tikka2019csi}, and Markov equivalence classes~\citep{jaber2022causal}; derivations in any such calculus induce a certificate in the sense of Definition~\ref{def:certificate} whenever their steps depend on the diagram only through separation statements.

For multiple inputs, completeness has been established for surrogate experiments~\citep{bareinboim2012z} and for general identifiability (gID) from arbitrary surrogate experiments~\citep{lee2019general}. \citet{kivva2022revisiting} showed that the latter requires a positivity assumption, without which the rules of do-calculus are not sound, and gave a sound and complete algorithm; \citet{kivva2023conditional} extended it to conditional effects (c-gID). Completeness of do-calculus has also been demonstrated for specific transportability problems~\citep{bareinboim2013general,bareinboim2014transportability,lee2020general}. \citet{lee2020identification} give general identification algorithms for arbitrary sets of observational and interventional distributions using single-world intervention graphs and nested factorizations. These algorithms are complete when the inputs are ancestral marginals. \citet{kivva2026incompleteness} formalize what it means for do-calculus to be complete, confirm completeness for the classical, gID, and c-gID problems, and show that do-calculus is \emph{not} complete for universal identifiability, where inputs are arbitrary observational and interventional marginals. Their counterexample needs the solution of a linear system, which no finite sequence of rule applications expresses. Since that setting is a special case of ours, the search of \citet{tikka2021dosearch} is sound but cannot establish non-identifiability for arbitrary inputs. Proposition~\ref{prop:rational} makes the consequence for validation explicit, and Example~\ref{ex:hr2} suggests that such gaps also arise in natural data fusion problems.

Collections of several inputs arise in data fusion, which combines observational and experimental data from heterogeneous sources~\citep{bareinboim2016data}. Special cases include surrogate experiments~\citep{bareinboim2012z,lee2019general}, surrogate outcomes~\citep{tikka2019surrogate}, transportability~\citep{bareinboim2013general,bareinboim2014transportability,pearl2014external,lee2020general}, selection bias~\citep{bareinboim2015recovering,correa2018generalized}, and missing data~\citep{bhattacharya2019identification,mohan2021graphical}. Do-search handles arbitrary combinations, including missing-data mechanisms, and records the derivation it finds~\citep{tikka2021dosearch}. Because transportability and selection mechanisms enter the diagram as ordinary vertices, our results also apply when a target diagram changes these mechanisms, for example when a new domain discrepancy is suspected.

\subsection{One Functional, Many Diagrams}
Several lines of work ask for a single identifying expression that is valid in every diagram of a class. \citet{hyttinen2015calculus} identify effects from an equivalence class of causal diagrams by running do-calculus inference against a logical representation of the separation constraints delivered by structure learning, so that every step holds in every member. For Markov equivalence classes represented by partial ancestral graphs, \citet{jaber2018causal,jaber2019causal,jaber2022causal} give a complete algorithm and a complete calculus. Generalized adjustment criteria characterize covariate adjustments that are valid in all diagrams of an equivalence class~\citep{maathuis2015generalized,perkovic2015complete,perkovic2018complete}. Other approaches bound effects over an equivalence class~\citep{maathuis2009estimating,malinsky2017estimating}, select covariates from data~\citep{entner2013data}, or find the most plausible subgraph of a probabilistic causal graph in which an effect is identifiable~\citep{akbari2023causal}.

Closest to our work, \citet{yvernes2025identifiability,yvernes2026causal} study identifiability over a collection of diagrams induced by a causal abstraction, with the observational distribution $P(V)$ as the only input. A query is \emph{identifiable through graphs} (IG) if a single functional of $P(V)$ identifies it in every model whose diagram belongs to the collection. It is \emph{identifiable by common derivation} (ICD; ``common do-calculus'' in the earlier paper) if one derivation, a finite sequence of do-calculus rules and standard probability manipulations, transforms the query into an observational expression and holds in every member of the collection, that is, all of its separation statements hold there. Further notions require a common back-door set, front-door set, adjustment set, or graphical criterion, or assume $P(V)$ known. \citet{yvernes2025identifiability} show that ICD implies IG and that ICD is equivalent to identifiability by a common graphical criterion, because the conjunction of the separation statements of a common derivation is itself such a criterion; for a derivation DAG, these statements form the certificate. They also show that all of these notions, except the one that assumes $P(V)$ known, are determined by the maximal elements of the collection under edge inclusion, an argument that rests, like Proposition~\ref{prop:envelope}, on the fact that separation statements survive edge deletion, and they conjecture that IG does not imply ICD.

\citet{yvernes2026causal} state the reduction to maximal elements for all notions, including the one that assumes $P(V)$ known, under the assumption that every member of the collection lies below a maximal one, which holds for finite collections, and prove the conjecture: the adjustment formula $\sum_z P(y\given x,z)P(z)$ identifies $P(y\given\doo{x})$ in both $Z\leftarrow X\to Y$ and $X\leftarrow Z\to Y$, yet no derivation of the query holds in both diagrams. Their proof uses the step graph of a derivation, whose edges are its do-calculus rewrites: a derivation holds in $G$ if and only if its step graph is a subgraph of the derivation graph of $G$, the graph of all rewrites by one rule that are valid in $G$~\citep{yvernes2026unveiling}. In these terms, $H$-admissibility of a derivation DAG states that its do-calculus steps form a subgraph of the derivation graph of $H$, and Theorem~\ref{thm:validation} adds that the functional computed along it is then valid in $H$, for arbitrary inputs. Propositions~\ref{prop:nonnecessity} and~\ref{prop:noderivation} are the counterparts for a single target: a given derivation of a valid functional need not be admissible in the target, although another derivation of the same functional may be, and for some valid functionals, none is. The proof of Proposition~\ref{prop:noderivation} uses the same formula and the target $Z\leftarrow X\to Y$, with $W$ in place of $Z$. ICD asks for a derivation of the query, whichever functional it induces, and in this single diagram, one exists, since $P(y\given\doo{x})=P(y\given x)$ by Rule~2. Proposition~\ref{prop:noderivation} asks for a derivation of the given functional. It also covers the gID and c-gID problems, which include the case of a single observational input: do-calculus is complete for them, but completeness only guarantees that some identifying functional has a derivation.

Both papers also show that IG and ICD coincide when the collection has a greatest element. The argument uses the completeness of do-calculus in a single diagram, which holds for an observational input but not for arbitrary inputs: in the instance of \citet{kivva2026incompleteness}, which is a single diagram, the query is identifiable although no derivation exists. Our setting differs in four further ways: the target need not be known in advance or belong to a predefined class, it may have more variables than the source, the inputs are arbitrary collections of distributions, and the object of study is a given functional whose certificate is checked again in the target, with partial validation, repair, and normalization.

For collections of input distributions, \citet{tabell2026clustering} relate a diagram to a smaller one that results from pruning or clustering variables. They give conditions under which a query is identifiable in both diagrams or in neither, and show how an identifying functional for the smaller diagram yields one for the larger. This is validation for targets that extend the source in specific ways, with a guarantee in both directions. Our test applies to any target whose variables include those of the source, but it is only sufficient.

\subsection{Verification and Equivalence of Formulas}
Instead of one functional for many diagrams, one can also start from a given formula and a single diagram. \citet{freni2026verifying} formalize verification: deciding whether a given formula identifies an interventional distribution in a given diagram. They show that sound and complete identification algorithms do not solve this problem, that derivability in do-calculus is only semi-decidable and naive derivation search need not terminate, and they propose a randomized falsifier that is almost surely correct relative to exponential-family submodels, with an application to front-door formulas. Their formulas are functionals of the observational distribution, built from its marginals and conditionals, and their targets are unconditional interventional distributions $P(Y\given\doo{X})$; they name functionals of interventional distributions as a direction for future work. Validation is verification in the target diagram when a derivation from the source is available, generalized to arbitrary collections of observational, conditional, and interventional inputs, as in surrogate experiments, gID, c-gID, and data fusion, and to conditional queries. The two approaches are complementary. A falsifier refutes invalid formulas and, almost surely, confirms valid ones within a parametric family; the procedure by which we determine validity in Section~\ref{sec:experiments} is such a falsifier for discrete models, applied also to interventional inputs. A certificate gives a deterministic guarantee for all positive models of the target, names the assumptions on which the functional rests, and is checked in linear time against any number of targets, but it may be inconclusive.

\citet{he2026uncovering} study verification as a way to evaluate the causal reasoning of large language models, whose answers are often correct but differ syntactically from the reference answer. Given a DAG, their DoVerifier runs a breadth-first search, up to a depth bound and with cycle detection, over the expressions reachable from a predicted expression by do-calculus and probability rules, and returns the sequence of rules once the reference expression is reached. This is validation with a single input in a single diagram: the derivation is found by search in the diagram at hand instead of being supplied, and no other diagram is considered. Their completeness argument appeals to the completeness of do-calculus for identification, which concerns the existence of some identifying formula rather than the derivability of a given one~\citep{freni2026verifying} and fails for arbitrary inputs~\citep{kivva2026incompleteness}. A recorded derivation DAG would let such a verifier re-check an answer against another diagram, for instance a corrected one, with one separation test per do-calculus step.

A derivation DAG is not a \emph{derivation graph}, a term that \citet{yvernes2026unveiling} and \citet{he2026uncovering} use for search spaces determined by a diagram: all rewrites by one rule that are valid in it, and all expressions reachable from a given one. A derivation DAG records one derivation from given inputs and is closest to the \emph{step graph} of \citet{yvernes2026causal}.

For covariate adjustment, complete graphical criteria characterize validity in a single diagram~\citep{shpitser2010validity,perkovic2018complete,vanderzander2019separators}. Graph distances that count how often an identification strategy based on a candidate graph is wrong in a reference graph are built on the same question: the adjustment identification distance~\citep{henckel2024adjustment} does so for adjustment, and \citet{li2025graph} extend the idea to ADMGs using identification by fixing and a symbolic verifier. Our checker is a fast, sound component for such comparisons whenever the functional comes with a derivation.

Different formulas can define the same functional. Identifying expressions can often be simplified~\citep{tikka2017simplifying}, and irrelevant vertices can be pruned before identification~\citep{tikka2018pruning}. Two expressions may agree on every distribution of a model while differing elsewhere; the nested Markov model characterizes the equality constraints, such as Verma constraints, that marginals of hidden-variable DAG models satisfy~\citep{richardson2023nested}. We define functionals on the inputs of all positive models, whatever their diagram, so equality of functionals does not depend on a diagram (Section~\ref{sec:prelim}), while validity in the target is semantic (Definition~\ref{def:ident}). Normalization (Proposition~\ref{prop:normalization}) changes the certificate but not the functional.

\subsection{Robustness, Estimation, and Certificates}
Quantitative sensitivity analyses ask how strong unobserved confounding would have to be to overturn a conclusion, for example through the E-value~\citep{vanderweele2017sensitivity} or extensions of omitted variable bias~\citep{cinelli2020making}. Robustness profiles (Section~\ref{sec:envelopes}) answer a qualitative, structural question: which additional edges could invalidate the identifying functional at all. Testing the implications of a diagram against data~\citep{textor2016robust,ankan2021testing} and robustness tests based on multiple valid adjustment sets~\citep{su2022robustness} are complementary: data can falsify a diagram, whereas certificates show which of its features a functional depends on.

Validity concerns identification only, whereas efficient estimation depends on the full model: efficient adjustment sets~\citep{rotnitzky2020efficient,henckel2022graphical} and semiparametric estimators for hidden-variable models~\citep{bhattacharya2022semiparametric} exploit the structure of the diagram. A plug-in estimator, which applies the functional to separately estimated inputs (Lemma~\ref{lem:welldefined}), therefore stays consistent in a target in which the functional is valid, but the efficient estimator of the same functional may differ between source and target.

Our use of certificates follows ideas from computer science. Certifying algorithms output a witness that a simple checker can verify~\citep{mcconnell2011certifying}, proof-carrying code ships proofs that hosts check before execution~\citep{necula1997proof}, and translation validation checks each output of a compiler rather than the compiler itself~\citep{pnueli1998translation}. Derivation DAGs play the same role in causal identification: an identification algorithm or search is the producer, and the derivation is a witness whose validity can be re-established against any diagram without trusting or rerunning the producer.
\end{toappendix}

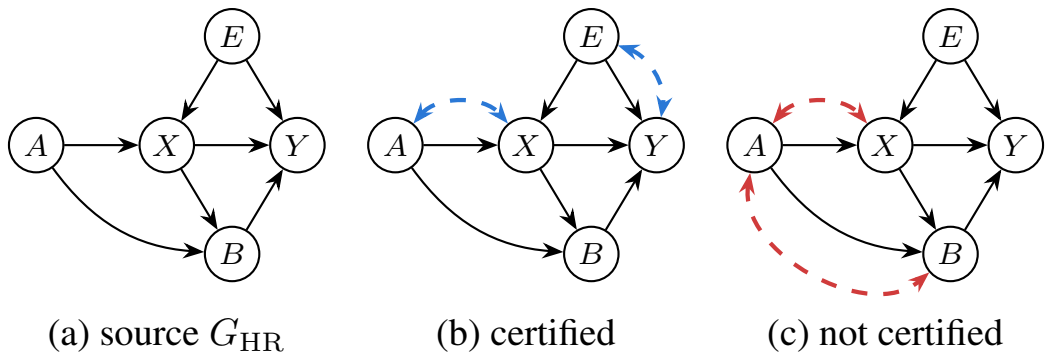
\begin{figure}[t]
\centering
\begin{tikzpicture}[scale=0.72, every node/.style={transform shape}]
  \begin{scope}
    \node[vtx] (A) at (0,0) {$A$};
    \node[vtx] (X) at (1.2,0) {$X$};
    \node[vtx] (Y) at (2.4,0) {$Y$};
    \node[vtx] (E) at (1.8,1.0) {$E$};
    \node[vtx] (B) at (1.8,-1.0) {$B$};
    \draw[->] (A) -- (X); \draw[->] (X) -- (Y); \draw[->] (E) -- (X); \draw[->] (E) -- (Y);
    \draw[->] (X) -- (B); \draw[->] (B) -- (Y); \draw[->] (A) to[bend right=25] (B);
    \node at (1.2,-1.75) {\normalsize (a) source $G_\HR$};
  \end{scope}
  \begin{scope}[xshift=3.3cm]
    \node[vtx] (A) at (0,0) {$A$};
    \node[vtx] (X) at (1.2,0) {$X$};
    \node[vtx] (Y) at (2.4,0) {$Y$};
    \node[vtx] (E) at (1.8,1.0) {$E$};
    \node[vtx] (B) at (1.8,-1.0) {$B$};
    \draw[->] (A) -- (X); \draw[->] (X) -- (Y); \draw[->] (E) -- (X); \draw[->] (E) -- (Y);
    \draw[->] (X) -- (B); \draw[->] (B) -- (Y); \draw[->] (A) to[bend right=25] (B);
    \draw[bi, certc, thick] (A) to[bend left=50] (X);
    \draw[bi, certc, thick] (E) to[bend left=40] (Y);
    \node at (1.2,-1.75) {\normalsize (b) certified};
  \end{scope}
  \begin{scope}[xshift=6.6cm]
    \node[vtx] (A) at (0,0) {$A$};
    \node[vtx] (X) at (1.2,0) {$X$};
    \node[vtx] (Y) at (2.4,0) {$Y$};
    \node[vtx] (E) at (1.8,1.0) {$E$};
    \node[vtx] (B) at (1.8,-1.0) {$B$};
    \draw[->] (A) -- (X); \draw[->] (X) -- (Y); \draw[->] (E) -- (X); \draw[->] (E) -- (Y);
    \draw[->] (X) -- (B); \draw[->] (B) -- (Y); \draw[->] (A) to[bend right=25] (B);
    \draw[bi, failc, thick] (A) to[bend left=50] (X);
    \draw[bi, failc, thick] (A) to[bend right=70] (B);
    \node at (1.2,-1.75) {\normalsize (c) not certified};
  \end{scope}
\end{tikzpicture}
\caption{(a) Source diagram $G_\HR$ of the human resources example. (b) A target with two unobserved confounders in which formula~\eqref{eq:hr} is certified, that is, shown to be valid. (c) $A\leftrightarrow B$ and $A\leftrightarrow X$ are each harmless alone but jointly invalidate~\eqref{eq:hr}.}
\label{fig:hr}
\end{figure}

\paragraph{Running example.}
In the human resources example of \citet{tikka2021dosearch}, the effect of performance $X$ on salary $Y$ is identified from two data sources that cannot be linked, a registry $P(Y,B,E,X)$ and a survey $P(A,B,X)$, where $A$, $B$, and $E$ are attitude, bonus, and education (Figure~\ref{fig:hr}a). The identifying formula is (assuming discrete $A,B,E$ and positivity; Section~\ref{sec:models})
\begin{equation}\label{eq:hr}
\begin{split}
P(Y\given \doo{X}) &= \sum_{B,A} P(A)\,P(B\given X,A)\\
&\qquad\times \sum_{E} P(E)\,P(Y\given X,B,E).
\end{split}
\end{equation}
Does~\eqref{eq:hr} remain valid if attitude and performance share an unobserved cause? If attitude also affects salary directly? If both of two individually harmless confounders are present? Our test answers each question quickly (Example~\ref{ex:hr2}).

\section{Preliminaries}
\label{sec:prelim}

\subsection{Diagrams, Models, and Do-Calculus}
\label{sec:models}
A causal diagram is an acyclic directed mixed graph (ADMG) $G$ over a finite set of vertices, which represent variables: directed edges ($\to$) form no directed cycle, and bidirected edges ($\leftrightarrow$) represent unobserved common causes. Throughout, $V$ denotes the vertex set of the source diagram; a target diagram may have further vertices. For a set $S$ of vertices, $\An_G(S)$ consists of the vertices in $S$ and their ancestors in $G$, and $\De_G(S)$ of the vertices in $S$ and their descendants in $G$. For a set $Z$ of vertices let $I_Z=\{I_z: z\in Z\}$. The augmented graph $G^+$ adds an intervention vertex $I_v$ and an edge $I_v\to v$ for every vertex $v$ of $G$~\citep{spirtes2000causation,dawid2002influence}. For a set $B$ of vertices, $\aug{G}{B}$ is obtained from $G^+$ by removing every edge with an arrowhead at a vertex of $B$. An interior vertex of a path is a \emph{collider} if both of its edges on the path have arrowheads at it, and a \emph{non-collider} otherwise. A path in a graph $H$ is \emph{m-connecting} given $S$ if its non-colliders lie outside $S$ and its colliders lie in $\An_H(S)$; sets $X$ and $Y$ are \emph{m-separated} given $S$ in $H$, written $(X\indep Y\given S)_H$, if no m-connecting path joins them~\citep{richardson2003markov}. m-separation in an ADMG coincides with d-separation in its canonical DAG, which replaces each bidirected edge by an unobserved common parent, and it can be decided in linear time~\citep{geiger1990identifying,shachter1998bayes}. For ADMGs $H'$ and $H$, $H'\subseteq H$ means that all vertices and edges of $H'$ belong to $H$.

Each variable $v$ takes values in a finite set $\dom(v)$. For a set $A$ of variables, $\dom(A)$ is the product of their domains, and lowercase letters denote values, $a\in\dom(A)$. Appendix~\ref{app:densities} extends all definitions and all results except Proposition~\ref{prop:rational} to continuous and mixed variables, where distributions are represented by densities and sums become integrals; normalization (Section~\ref{sec:normalization}) then needs a restriction.

We focus on distributions generated by structural causal models (causal models for short). Such a model has finitely many variables, each a function of its parents, which are other variables or unobserved variables, and of an independent noise term. We assume that it is \emph{semi-Markovian}: every unobserved variable has no parents and exactly two children~\citep{kivva2022revisiting}. The causal diagram $G_M$ of a causal model $M$ has the variables of $M$ as vertices, an edge $v\to w$ if $v$ is a parent of $w$, and an edge $v\leftrightarrow w$ if $v$ and $w$ are the children of an unobserved variable. The model is \emph{positive} if, for every set $B$ of its variables and every value $b$, every value of the remaining variables has positive probability under $\doo{B{=}b}$, as is standard in this setting~\citep{huang2006identifiability,tikka2021dosearch}. For an ADMG $G$, $\Mod(G)$ is the class of positive models over the vertices of $G$ with $G_M\subseteq G$.

We refer to the distributions of a model by terms. A \emph{term} is an expression $\tau = P(A\given\doo{B},C)$ with pairwise disjoint $A,B,C\subseteq V$ and $A\neq\emptyset$; $\Var(\tau)=A\cup B\cup C$, and $A$ is its \emph{response set}. A \emph{distribution for} $\tau$ is a positive function $h$ on $\dom(\Var(\tau))$ such that $\sum_a h(a,b,c)=1$ for all $(b,c)$, that is, a conditional distribution of $A$ given $C$ for each value of $B$. In a positive model $M$ whose variables include $\Var(\tau)$, the term $\tau$ denotes the distribution $\tau^M(a,b,c)=P^M(A{=}a\given\doo{B{=}b},C{=}c)$, which is a distribution for $\tau$ by positivity. We call $\tau^M$ the \emph{$M$-interpretation} of $\tau$: the term is a symbol, and $\tau^M$ is the function it stands for in $M$. Observational, conditional, and interventional distributions are all denoted by terms.

Do-calculus relates terms to each other by separation statements in the diagram. For an ADMG $G$, pairwise disjoint sets $A,B,C,Z$ of its vertices with $A,Z\neq\emptyset$, and all $M\in\Mod(G)$, Rules~1 to~3 of~\citet{pearl1995causal}, in the augmented form of \citet{dawid2002influence}, \citet{hyttinen2015calculus}, and \citet{tikka2021dosearch}, are
\begin{align*}
&\text{R1: } P(A\given \doo{B},C,Z) = P(A\given \doo{B},C)\\
&\hspace{9em}\text{if } (A\indep Z\given B,C)_{\aug{G}{B}},\\
&\text{R2: } P(A\given \doo{B,Z},C) = P(A\given \doo{B},C,Z)\\
&\hspace{9em}\text{if } (A\indep I_Z\given B,C,Z)_{\aug{G}{B}},\\
&\text{R3: } P(A\given \doo{B,Z},C) = P(A\given \doo{B},C)\\
&\hspace{9em}\text{if } (A\indep I_Z\given B,C)_{\aug{G}{B}},
\end{align*}
where the equalities hold for all values of all arguments; \citet{forre2020causal} prove the rules for arbitrary probability distributions.

\subsection{Identification and Validation}
\label{sec:identification}
Identification asks whether one term can be computed from others. Let $\Pi=(\pi_1,\dots,\pi_k)$ be a finite collection of \emph{input} terms and $Q$ a \emph{query} term. Input distributions cannot be arbitrary, because they describe one system under several regimes; for example, observational inputs $P(A,B)$ and $P(B,C)$ must induce the same marginal distribution of $B$. We call $h=(h_1,\dots,h_k)$, with $h_i$ a distribution for $\pi_i$, \emph{compatible} if $h_i=\pi_i^M$ for all $i$ and some positive model $M$ over a finite set of variables that contains those of $\Pi$ and $Q$. A \emph{functional} for $(\Pi,Q)$ is a map $f$ that takes compatible inputs $h$ to a distribution for $Q$; two functionals are equal if they agree on all compatible inputs.

Most functionals of interest are given by formulas. A \emph{formula} over $\Pi$ is built from the input symbols $\pi_1,\dots,\pi_k$ by products $\phi\cdot\psi$, quotients $\phi/\psi$, sums $\sum_Z\phi$ over sets $Z$ of variables, and substitutions $\phi[Z{:=}z^\circ]$, where $z^\circ\in\dom(z)$ is a reference value that we fix once for every variable $z$. The free variables of $\pi_i$ are $\Var(\pi_i)$; sums bind, and substitutions remove, the variables in $Z$. For inputs $h$, the value $\phi(h)$ is the function of the free variables of $\phi$ obtained by replacing each $\pi_i$ by $h_i$ and carrying out the operations. It is defined whenever no denominator vanishes, in particular for positive inputs. Identifying formulas such as~\eqref{eq:hr} are formulas in this sense once marginals and conditionals of the inputs are written out, for instance $P(A)=\sum_{B,X}P(A,B,X)$; when a formula is written out, bound variables are renamed where necessary.

\begin{definition}\label{def:ident}
Let $G$ be an ADMG whose vertices include the variables of $\Pi$ and $Q$. A functional $f$ \emph{identifies} $Q$ from $\Pi$ in $G$ if $Q^M = f(\pi_1^M,\dots,\pi_k^M)$, as functions on $\dom(\Var(Q))$, for every $M\in\Mod(G)$; a formula $\phi$ identifies $Q$ if the functional $h\mapsto\phi(h)$ does. The query is identifiable from $\Pi$ in $G$ if some functional identifies it.
\end{definition}

\begin{definition}[Validation]\label{def:validation}
Let $f$ be a functional that identifies a query $Q$ from inputs $\Pi$ in a source ADMG $G$ over $V$, and let $G'$ be a target ADMG over a set $V'\supseteq V$. The functional $f$ is \emph{valid} in $G'$ if it also identifies $Q$ from $\Pi$ in $G'$. \emph{Validation} asks whether $f$ is valid in $G'$.
\end{definition}

Functionals are defined on the inputs of all positive models, not only those of $\Mod(G)$, because validation evaluates them on the inputs of models of another diagram, possibly with more variables; a formula provides such an extension automatically. We keep functionals general because the value of a formula is a rational function of the \emph{input entries}, that is, the values of the input distributions, and some identifiable queries are identified by no rational function (Section~\ref{sec:limits}). If $V'=V$ and $G'\subseteq G$, then $\Mod(G')\subseteq\Mod(G)$, so a functional valid in $G$ is valid in $G'$; validation is needed when the target adds or reverses edges or adds vertices. Added vertices are variables of the target that appear in no input. They can represent a variable that the source omits, such as a mediator that was not measured, or a common cause that the source represents by a bidirected edge.

\section{Derivation DAGs}
\label{sec:dg}

\begin{table*}[t]
\caption{Rules that label the edges of a derivation DAG, following Table~2 of \citet{tikka2021dosearch}. In the last column, $\phi(u)$ is the formula of the parent ($\phi(u_1),\phi(u_2)$ for $\rP$), and the entry is the formula of the child. All sets are pairwise disjoint and $Z\neq\emptyset$; for $\rM$ and $\rC$, $Z\subsetneq A$. The do-calculus rules ($\mathsf{R}$) carry a side condition and leave the formula unchanged, except that the deletion steps $\Rr{1}{-}$ and $\Rr{3}{-}$ substitute the reference values $z^\circ$ for the deleted variables. The probability rules (marginalization $\rM$, conditioning $\rC$, and product $\rP$) carry none.}
\label{tab:rules}
\centering
\footnotesize
\setlength{\tabcolsep}{4pt}
\begin{tabular}{@{}lllll@{}}
\toprule
Rule & Parent(s) & Child & Side condition $\sigma$ (in $\aug{G}{B}$) & Formula of the child \\
\midrule
$\Rr{1}{+}$ & $P(A\given\doo{B},C)$ & $P(A\given\doo{B},C,Z)$ & $(A\indep Z\given B,C)$ & $\phi(u)$\\
$\Rr{1}{-}$ & $P(A\given\doo{B},C,Z)$ & $P(A\given\doo{B},C)$ & $(A\indep Z\given B,C)$ & $\phi(u)[Z{:=}z^\circ]$\\
$\Rr{2}{+}$ & $P(A\given\doo{B},C,Z)$ & $P(A\given\doo{B,Z},C)$ & $(A\indep I_Z\given B,C,Z)$ & $\phi(u)$\\
$\Rr{2}{-}$ & $P(A\given\doo{B,Z},C)$ & $P(A\given\doo{B},C,Z)$ & $(A\indep I_Z\given B,C,Z)$ & $\phi(u)$\\
$\Rr{3}{+}$ & $P(A\given\doo{B},C)$ & $P(A\given\doo{B,Z},C)$ & $(A\indep I_Z\given B,C)$ & $\phi(u)$\\
$\Rr{3}{-}$ & $P(A\given\doo{B,Z},C)$ & $P(A\given\doo{B},C)$ & $(A\indep I_Z\given B,C)$ & $\phi(u)[Z{:=}z^\circ]$\\
$\rM$ & $P(A\given\doo{B},C)$ & $P(A\setminus Z\given\doo{B},C)$ & none & $\sum_Z\phi(u)$\\
$\rC$ & $P(A\given\doo{B},C)$ & $P(A\setminus Z\given\doo{B},C,Z)$ & none & $\phi(u)\,/\sum_{A\setminus Z}\phi(u)$\\
$\rP$ & $P(A\given\doo{B},C,Z)$, $P(Z\given\doo{B},C)$ & $P(A,Z\given\doo{B},C)$ & none & $\phi(u_1)\cdot\phi(u_2)$\\
\bottomrule
\end{tabular}
\end{table*}

Table~\ref{tab:rules} lists the rules by which a query is derived from inputs, adapted from do-search~\citep{tikka2021dosearch}: the six directions of the three do-calculus rules and the three probability rules. Each rule has a pattern relating its parent term(s) to its child term, a \emph{side condition} (for do-calculus rules only), and a symbolic operation that builds the formula of the child from those of its parents. These are baseline rules, from which other rules can be derived to abbreviate several steps by one, such as those of Definition~\ref{def:iddag:derived}. A derived step has the side conditions of the steps that it abbreviates, so all results below still apply.

\begin{definition}[Derivation DAG]\label{def:dg}
A \emph{derivation DAG} for $Q$ from $\Pi$ is a finite directed acyclic graph $\D$ whose vertices $v$ carry terms $\tau(v)$ such that
\begin{enumerate}[label=(\roman*),leftmargin=*,itemsep=0pt,topsep=2pt]
\item every vertex without parents (a \emph{leaf}) is labeled by an input term of $\Pi$;
\item exactly one vertex has no children (the \emph{root}), and it is labeled by $Q$;
\item every vertex $v$ that is not a leaf carries a rule $r(v)$ from Table~\ref{tab:rules}, has two ordered parents if $r(v)=\rP$ and one parent otherwise, and the terms of its parents and $\tau(v)$ match the pattern of $r(v)$.
\end{enumerate}
\end{definition}

Each edge into $v$ is labeled by $r(v)$. A derivation DAG, or \emph{derivation} for short, need not be a tree, because an intermediate term may be reused. If $r(v)$ is a do-calculus rule, we call $v$ a \emph{do-vertex} and the application of $r(v)$ a \emph{do-step}; every other vertex that is not a leaf is a \emph{probability vertex}. For a vertex $v$, the subgraph $\D_v$ induced by $v$ and its ancestors is a derivation DAG for $\tau(v)$ from $\Pi$; we use the same symbol for its vertex set.

\begin{definition}[Formula and functional]\label{def:functional}
The \emph{formula} $\phi(v)$ of a vertex $v$ is defined recursively: $\phi(v)=\pi_i$ if $v$ is a leaf labeled $\pi_i$, and otherwise $\phi(v)$ is built from the formulas of the parents of $v$ as in the last column of Table~\ref{tab:rules}. For inputs $h$, we write $\sem{v}_h=\phi(v)(h)$ for the distribution \emph{computed at} $v$. The formula \emph{induced} by $\D$ is $\phi_\D=\phi(\rho)$, where $\rho$ is the root, and the functional induced by $\D$ is $f_\D: h\mapsto\sem{\rho}_h$ for compatible $h$.
\end{definition}

\begin{definition}[Certificate and admissibility]\label{def:certificate}
The \emph{certificate} $\cert(\D)$ is the set of side conditions $\sigma(v)$ of the do-vertices of $\D$, instantiated with their terms. For an ADMG $H$ whose vertices include the variables of $\D$, a side condition \emph{holds in} $H$ if the separation holds in $\aug{H}{B}$, with $B$ as in Table~\ref{tab:rules}. A do-step is \emph{admissible in} $H$ if its side condition holds in $H$, and $\D$ is \emph{$H$-admissible} if all of its do-steps are; we then also say that $\cert(\D)$ holds in $H$.
\end{definition}

For a rule $r$ and functions $g$ ($g_1,g_2$ for $\rP$), we write $r[g]$ for the operation of the last column of Table~\ref{tab:rules} applied to $g$ in place of the formula $\phi(u)$, and call it the \emph{evaluation map} of $r$; thus $\sem{v}_h=r(v)[\sem{u}_h]$ for a vertex with the single parent $u$, and $\sem{v}_h=\rP[\sem{u_1}_h,\sem{u_2}_h]$ for a product vertex. A formula that does not mention $z$ is read as a constant function of $z$, which is how $\Rr{1}{+}$ and $\Rr{3}{+}$ act. Vertices that are reused share their formulas, so $\phi_\D$ is represented by $\D$ itself; written out as a tree, it can be exponentially larger.

Definition~\ref{def:functional} defines $\phi_\D$ and $f_\D$ without reference to any graph. All causal content of $\D$ thus resides in $\cert(\D)$.

\begin{toappendix}
\section{Proofs}
\label{app:proofs}
This appendix contains the proofs of all results of the main text, in the order in which the results appear there; each result is restated before its proof. Corollary~\ref{cor:core} is Theorem~\ref{thm:validation} applied to $\D_v$ and needs no separate proof. The proofs of the results of Appendix~\ref{app:iddag} are given in that appendix.
\end{toappendix}

\begin{lemmarep}\label{lem:welldefined}
For every derivation DAG $\D$ and every vertex $v$, the free variables of $\phi(v)$ lie in $\Var(\tau(v))$, and for all input distributions $h$, compatible or not, $\sem{v}_h$, read as a function on $\dom(\Var(\tau(v)))$, is a distribution for $\tau(v)$. In particular, $f_\D$ is a functional for $(\Pi,Q)$.
\end{lemmarep}
\begin{proof}
By induction along a topological order of $\D$. A leaf labeled $\pi_i$ has the formula $\pi_i$, whose free variables are $\Var(\pi_i)$, and computes the given distribution $h_i$. For a non-leaf vertex, let $g=\sem{u}_h$ be the distribution computed at the parent, which is a distribution for $\tau(u)$ by the induction hypothesis, and let $A$ be the response set of $\tau(u)$.

\emph{$\Rr{2}{\pm}$.} The formula and the variables are unchanged, and so is the response set, so $g$ is a distribution for the child.

\emph{$\Rr{1}{+}$, $\Rr{3}{+}$.} The formula is unchanged, and its free variables lie in $\Var(\tau(u))\subseteq\Var(\tau(v))$. Read as a function of $\Var(\tau(v))$, it is constant in $z$, so it sums to one over $A$ for every value of the other variables.

\emph{$\Rr{1}{-}$, $\Rr{3}{-}$.} Substitution removes $Z$ from the free variables and yields $g(\cdot,b,c,z^\circ)$, which is positive and sums to one over $A$.

\emph{$\rM$.} $\sum_Z g$ has the free variables of $g$ other than $Z$, is positive, and $\sum_{A\setminus Z}\sum_Z g=\sum_A g=1$.

\emph{$\rC$.} The denominator $\sum_{A\setminus Z}g$ is a sum of positive values and hence positive, so the quotient is defined and positive, and it sums to one over $A\setminus Z$ for every value of $Z$ and the other variables.

\emph{$\rP$.} Let $g_1$ and $g_2$ be distributions for $P(A\given\doo{B},C,Z)$ and $P(Z\given\doo{B},C)$. The free variables of $g_1g_2$ lie in $A\cup Z\cup B\cup C$, the product is positive, and $\sum_{A,Z}g_1g_2=\sum_Z g_2\sum_A g_1=\sum_Z g_2=1$.
\end{proof}

\begin{remark}[Deletion steps]\label{rem:reference}
Deletion steps ($\Rr{1}{-}$, $\Rr{3}{-}$) substitute the reference value $z^\circ$ for the deleted variables. The choice of $z^\circ$ is immaterial whenever the step is admissible (Lemma~\ref{lem:local}), but fixing it is what turns ``the same functional'' into a well-defined notion across diagrams: in a target in which the step is not admissible, the value of the formula may depend on $z^\circ$. Keeping $z$ as a free variable instead would make the functional a family indexed by $z$, and a later sum over $z$ elsewhere in the derivation would capture it. For continuous variables, deletion steps instead average over a fixed reference distribution (Appendix~\ref{app:densities}).
\end{remark}

\begin{figure*}[t]
\centering
\begin{tikzpicture}[x=1cm,y=1cm,
  term/.append style={font=\fontsize{8}{9.5}\selectfont},
  dl/.append style={inner sep=0.5pt, font=\footnotesize},
  rl/.append style={font=\footnotesize\sffamily}]
  \node[inp] (p2) at (0.975,-2.15) {$P(A,B,X)$};
  \node[inp] (p1) at (0.975,-0.35) {$P(Y,B,E,X)$};
  \node[term] (pa) at (3.615,-1.80) {$P(A)$};
  \node[term] (pbxa) at (3.615,-2.5) {$P(B\given X,A)$};
  \node[term] (pe) at (3.615,0.0) {$P(E)$};
  \node[term] (pyxbe) at (4.5,-0.7) {$P(Y\given X,B,E)$};
  \node[term] (padx) at (6.5,-1.80) {$P(A\given\doo{X})$};
  \node[term] (pbdxa) at (6.5,-2.5) {$P(B\given\doo{X},A)$};
  \node[term] (pedx) at (6.15,0) {$P(E\given\doo{X})$};
  \node[term] (pydxbe) at (8.0,-0.7) {$P(Y\given\doo{X},B,E)$};
  \node[term] (pabdx) at (10.0,-2.15) {$P(A,B\given\doo{X})$};
  \node[term] (pedxb) at (9.35,0) {$P(E\given\doo{X},B)$};
  \node[term] (pbdx) at (13.0,-2.15) {$P(B\given\doo{X})$};
  \node[term] (pyedxb) at (12.66,-0.35) {$P(Y,E\given\doo{X},B)$};
  \node[term] (pydxb) at (16.0,-0.35) {$P(Y\given\doo{X},B)$};
  \node[term] (pybdx) at (16.0,-1.25) {$P(Y,B\given\doo{X})$};
  \node[qry, font=\fontsize{8}{9.5}\selectfont] (q) at (16.0,-2.15) {$P(Y\given\doo{X})$};
  \draw[->] (p2) -- node[rl]{M} (pa.west);
  \draw[->] (p2) -- node[rl]{C} (pbxa.west);
  \draw[->] (p1) -- node[rl]{M} (pe.west);
  \draw[->] (p1) -- node[rl]{C} (pyxbe.west);
  \draw[->,] (pa.east) -- node[dl, above]{$\Rr{3}{+}_1$} (padx.west);
  \draw[->,] (pbxa.east) -- node[dl, above]{$\Rr{2}{+}_2$} (pbdxa.west);
  \draw[->,] (pe.east) -- node[dl, above]{$\Rr{3}{+}_3$} (pedx.west);
  \draw[->,] (pyxbe.east) -- node[dl, below]{$\Rr{2}{+}_5$} (pydxbe.west);
  \draw[->] (padx.east) -- node[rl]{P} (pabdx);
  \draw[->] (pbdxa.east) -- node[rl]{P} (pabdx);
  \draw[->] (pedx.east) -- node[dl, above]{$\Rr{1}{+}_4$} (pedxb);
  \draw[->] (pabdx.east) -- node[rl]{M} (pbdx);
  \draw[->] (pydxbe.east) -- node[rl]{P} (pyedxb);
  \draw[->] (pedxb.east) -- node[rl]{P} (pyedxb);
  \draw[->] (pyedxb.east) -- node[rl]{M} (pydxb.west);
  \draw[->] (pydxb.south) -- node[rl, right=1pt]{P} (pybdx.north);
  \draw[->] (pbdx.north east) -- node[rl]{P} (pybdx.south west);
  \draw[->] (pybdx) -- node[rl, right=1pt]{M} (q.north);
  \node[draw, rounded corners=2pt, font=\fontsize{8}{9.5}\selectfont, inner sep=3pt, anchor=north] at (8.5725,-2.95) {%
    $\sigma_1$: $(A\indep I_X)$ in $G^+$\quad
    $\sigma_2$: $(B\indep I_X\given A,X)$ in $G^+$\quad
    $\sigma_3$: $(E\indep I_X)$ in $G^+$\quad
    $\sigma_4$: $(E\indep B\given X)$ in $\aug{G}{X}$\quad
    $\sigma_5$: $(Y\indep I_X\given B,E,X)$ in $G^+$};
\end{tikzpicture}
\caption{Derivation DAG $\D_\HR$ of the running example and its certificate $\sigma_1,\dots,\sigma_5$. The induced formula is~\eqref{eq:hr}. Edge labels name the rules of Table~\ref{tab:rules}, with subscript $i$ for side condition $\sigma_i$. Shaded nodes are inputs, and the query has a thick border.}
\label{fig:dg}
\end{figure*}
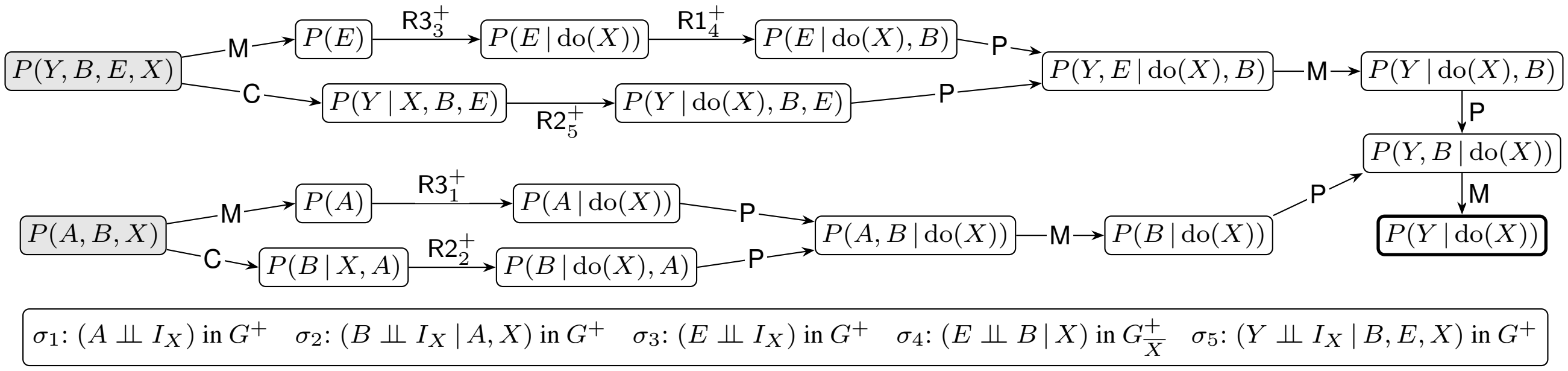

\begin{example}[Running example]\label{ex:hr1}
Figure~\ref{fig:dg} shows a derivation DAG $\D_\HR$ for $P(Y\given\doo{X})$ from $\Pi=(P(Y,B,E,X),P(A,B,X))$. On the survey side, $P(A)$ and $P(B\given X,A)$ become interventional by $\Rr{3}{+}$ and $\Rr{2}{+}$ and are multiplied and marginalized into $P(B\given\doo{X})$. On the registry side, $P(E)$ becomes $P(E\given\doo{X})$ by $\Rr{3}{+}$, gains the observation $B$ by $\Rr{1}{+}$, and is combined with $P(Y\given\doo{X},B,E)$ into $P(Y\given\doo{X},B)$. All five statements $\sigma_1,\dots,\sigma_5$ hold in $G_\HR$. None of the do-steps deletes a variable, so they leave the formulas unchanged: for instance, the vertices $P(A)$ and $P(A\given\doo{X})$ both carry $\sum_{B,X}P(A,B,X)$. The induced formula $\phi_{\D_\HR}$ is therefore~\eqref{eq:hr} with marginals and conditionals written out.
\end{example}

\section{Validating Functionals}
\label{sec:validation}

In diagrams where its side condition holds, a step computes the distribution of its child term from those of its parents.

\begin{toappendix}
We use two standard facts about m-separation.

\begin{lemma}\label{lem:edgeremoval}
Let $H'\subseteq H$ be ADMGs, let $B$ be a set of vertices of $H'$, and let $X$, $Y$, and $S$ be sets of vertices of the augmented graph $H'^+$. If $(X\indep Y\given S)$ holds in $\aug{H}{B}$, then it holds in $\aug{H'}{B}$.
\end{lemma}
\begin{proof}
$\aug{H'}{B}$ is a subgraph of $\aug{H}{B}$: every vertex $v$ of $H'$, and with it $I_v$, is a vertex of $\aug{H}{B}$, and every edge of $\aug{H'}{B}$ is an edge of $\aug{H}{B}$, because an edge of $H'$ or an edge $I_v\to v$ that is kept in $\aug{H'}{B}$ has no arrowhead at a vertex of $B$. Hence every path of $\aug{H'}{B}$ is a path of $\aug{H}{B}$ with the same colliders and non-colliders, and ancestor sets in $\aug{H'}{B}$ are contained in those of $\aug{H}{B}$. Hence an m-connecting path given $S$ in $\aug{H'}{B}$ is m-connecting given $S$ in $\aug{H}{B}$.
\end{proof}

\begin{lemma}\label{lem:graphoid}
m-separation in any ADMG $H$ satisfies, for $Z\subseteq A$: \emph{decomposition}, $(A\indep Y\given S)_H\Rightarrow (A\setminus Z\indep Y\given S)_H$; and \emph{weak union}, $(A\indep Y\given S)_H\Rightarrow (A\setminus Z\indep Y\given S\cup Z)_H$.
\end{lemma}
\begin{proof}
m-separation in $H$ is d-separation in the canonical DAG of $H$ restricted to statements about vertices of $H$~\citep{richardson2003markov}, and d-separation satisfies the graphoid axioms, including decomposition and weak union~\citep{pearl1988probabilistic,lauritzen1990independence}.
\end{proof}
\end{toappendix}
\begin{lemmarep}[Local soundness]\label{lem:local}
Let $H$ be an ADMG whose vertices include the variables of a derivation DAG $\D$, let $M\in\Mod(H)$, and let $v$ be a non-leaf vertex of $\D$. If $v$ is a probability vertex, or a do-vertex whose condition $\sigma(v)$ holds in $H$, then $\tau(v)^M=r(v)[\tau(u)^M]$ if $v$ has the single parent $u$, and $\tau(v)^M=\rP[\tau(u_1)^M,\tau(u_2)^M]$ if $v$ is a product vertex with parents $(u_1,u_2)$. Here $\tau(u)^M$ is the $M$-interpretation of $\tau(u)$.
\end{lemmarep}
\begin{proof}
\emph{Probability vertices.} Let $\tau(u)=P(A\given\doo{B},C)$ and $A=A'\cup Z$. Under $\doo{B{=}b}$, the conditional distributions of $M$ satisfy the identities of probability calculus, and by positivity no denominator vanishes: the distribution of $A'$ given $C$ is $\sum_Z\tau(u)^M$; the distribution of $A'$ given $C\cup Z$ is $\tau(u)^M/\sum_{A'}\tau(u)^M$; and the distribution of $A\cup Z$ given $C$ is the product of the distribution of $A$ given $C\cup Z$ and that of $Z$ given $C$. These identities are exactly $\rM[\cdot]$, $\rC[\cdot]$, and $\rP[\cdot,\cdot]$.

\emph{Do-vertices.} By assumption, $\sigma(v)$ holds in $H$, that is, a statement $(X\indep Y\given S)$ holds in $\aug{H}{B}$. Since $G_M\subseteq H$, it also holds in $\aug{(G_M)}{B}$ by Lemma~\ref{lem:edgeremoval}. Do-calculus applied to $M$ then yields the equality of the corresponding rule between the parent term $\tau(u)$ and the child term $\tau(v)$, for all values of their arguments. For $\Rr{2}{\pm}$, both terms have the same variable set and $\tau(v)^M=\tau(u)^M$. For $\Rr{1}{+}$ and $\Rr{3}{+}$, $\tau(v)^M(a,b,c,z)=\tau(u)^M(a,b,c)$, so $\tau(v)^M$ is $\tau(u)^M$ read as a constant function of $z$. For $\Rr{1}{-}$ and $\Rr{3}{-}$, $\tau(u)^M(a,b,c,z)=\tau(v)^M(a,b,c)$ for all $z$, in particular for $z=z^\circ$, so $\tau(v)^M=\tau(u)^M[Z{:=}z^\circ]$.
\end{proof}

Applying it along the derivation gives our main result.

\begin{theoremrep}[Validation]\label{thm:validation}
Let $\D$ be a derivation DAG for $Q$ from $\Pi$, obtained in a source diagram $G$ over $V$, and let $G'$ be a target diagram over $V'\supseteq V$. If $\cert(\D)$ holds in $G'$, that is, if $\D$ is $G'$-admissible, then the identifying formula $\phi_\D$, and with it the functional $f_\D$, is valid in $G'$: it identifies $Q$ from $\Pi$ in $G'$. Moreover, $\phi(v)$ identifies $\tau(v)$ from $\Pi$ in $G'$ for every vertex $v$ of $\D$.
\end{theoremrep}
\begin{proof}
Let $M\in\Mod(G')$ and $h=(\pi_1^M,\dots,\pi_k^M)$, which is compatible because $M$ is positive and its variables $V'$ contain those of $\Pi$ and $Q$. We show $\sem{v}_h=\tau(v)^M$ for every vertex $v$ by induction along a topological order of $\D$. If $v$ is a leaf labeled $\pi_i$, then $\sem{v}_h=h_i=\pi_i^M=\tau(v)^M$. Otherwise, the parents of $v$ satisfy the claim by the induction hypothesis, and $v$ is either a probability vertex or a do-vertex with $\sigma(v)\in\cert(\D)$, which holds in $G'$ by admissibility. Lemma~\ref{lem:local} with $H=G'$ gives $\tau(v)^M=r(v)[\tau(u)^M]=r(v)[\sem{u}_h]=\sem{v}_h$ for a vertex with a single parent $u$, and likewise for a product vertex. For the root, $f_\D(h)=\sem{\rho}_h=Q^M$. Since $M\in\Mod(G')$ was arbitrary, $f_\D$ identifies $Q$ from $\Pi$ in $G'$, and the same argument applies to every vertex.
\end{proof}

With $G'=G$, Theorem~\ref{thm:validation} recovers the soundness of derivations found in the source~\citep[Theorem~2]{tikka2021dosearch}. The theorem does not depend on how $\D$ was obtained: by search, by hand, or by translating the steps of an identification algorithm into rule applications. For a single observational input, Appendix~\ref{app:iddag} turns every successful run of ID into a $G$-admissible derivation DAG that induces the formula returned by ID (Theorem~\ref{thm:iddag:main}). A derivation thus serves as a witness in the sense of certifying algorithms~\citep{necula1997proof,mcconnell2011certifying}: a checker can test it in any diagram without trusting, or rerunning, the procedure that produced it. Algorithm~\ref{alg:validate} is such a checker. We say that it \emph{certifies} $\phi_\D$ and $f_\D$ in $G'$ if it returns \textup{\textsc{valid}}, which happens exactly if $\cert(\D)$ holds in $G'$, that is, if $\D$ is $G'$-admissible. A certified functional is valid, but a valid one need not be certified (Section~\ref{sec:incompleteness}). Vertices that the target adds appear in no statement of the certificate; they matter only on the paths of $\aug{G'}{B}$ that contain them.

\begin{algorithm}[t]
\caption{\textup{\textsc{Validate}}$(\D, G')$}
\label{alg:validate}
\begin{algorithmic}[1]
\STATE $F\gets\emptyset$
\FOR{each do-vertex $v$ of $\D$}
  \STATE let $\sigma(v)$ be $(X\indep Y\given S)$ in $\aug{G'}{B}$
  \IF{$X$ and $Y$ are not m-separated given $S$ in $\aug{G'}{B}$}
    \STATE $F\gets F\cup\{v\}$
  \ENDIF
\ENDFOR
\IF{$F=\emptyset$}
  \RETURN \textsc{valid} (Theorem~\ref{thm:validation})
\ENDIF
\STATE $K\gets\{v : \D_v\cap F=\emptyset\}$ \COMMENT{valid core}
\RETURN (\textsc{inconclusive}, $F$, $K$)
\end{algorithmic}
\end{algorithm}

\begin{corollaryrep}\label{cor:complexity}
\textup{\textsc{Validate}} runs in $O(|\cert(\D)|\cdot(|V'|+|E'|))$ time, where $V'$ and $E'$ are the vertex and edge sets of $G'$.
\end{corollaryrep}
\begin{proof}
For each do-vertex, $\aug{G'}{B}$ and its canonical DAG have $O(|V'|+|E'|)$ vertices and edges and can be built in that time, and an m-separation (d-separation) query on it is answered in linear time by a reachability procedure~\citep{geiger1990identifying,shachter1998bayes}. Computing the valid core is a traversal of $\D$, whose size is independent of $G'$.
\end{proof}

\subsection{Partial Validation and Local Repair}
\label{sec:repair}
When \textup{\textsc{Validate}} is inconclusive, $F$ contains the do-vertices whose side conditions do not hold in $G'$; we call these vertices and their do-steps \emph{failing}. The \emph{valid core} $K$ contains every vertex $v$ such that no vertex of $F$ lies in $\D_v$. Because $\D_v$ is itself a derivation DAG, Theorem~\ref{thm:validation} applies to it.

\begin{corollary}[Valid core]\label{cor:core}
For every vertex $v$ of the valid core, $f_{\D_v}$ identifies $\tau(v)$ from $\Pi$ in $G'$.
\end{corollary}

The valid core can be reused: only the terms of failing do-vertices need new derivations, and these may start from any of its terms.

\begin{propositionrep}[Local repair]\label{prop:repair}
Let $v$ be a vertex of $\D$ and $\D^\circ$ a $G'$-admissible derivation DAG for $\tau(v)$ whose leaves are labeled by inputs in $\Pi$ or by terms $\tau(u)$ of vertices $u\notin\De_\D(\{v\})$ of $\D$. Replace the incoming edges of $v$ by $\D^\circ$, identifying the root of $\D^\circ$ with $v$ and each leaf labeled $\tau(u)$ with $u$, and delete all vertices other than the root that are no longer ancestors of the root. The result $\D'$ is a derivation DAG for $Q$ from $\Pi$ whose certificate consists of the statements of $\D^\circ$ and of a subset of the statements of $\D$ other than $\sigma(v)$. Every vertex $w\notin\De_\D(\{v\})$ of $\D$ that remains in $\D'$ keeps its formula, as $\D'_w=\D_w$.
\end{propositionrep}
\begin{proof}
\emph{Acyclicity.} The new edges are those of $\D^\circ$, those from identified vertices $u$ into $\D^\circ$, and those entering $v$ from $\D^\circ$. A directed cycle must use a new edge and therefore pass through a vertex of $\D^\circ$. The only way out of $\D^\circ$ is through $v$, and the only way into $\D^\circ$ is from a vertex $u\notin\De_\D(\{v\})$ of $\D$. Edges leaving the vertices of $\De_\D(\{v\})$ are unchanged, so no path leads from $v$ to such a $u$, and no cycle exists.

\emph{Leaves and root.} After the deletion, every other vertex is an ancestor of the original root $\rho$, which keeps no children and is still labeled $Q$, so $\rho$ is the unique root. A leaf of $\D'$ is a leaf of $\D$, or a leaf of $\D^\circ$ labeled by an input; leaves of $\D^\circ$ labeled $\tau(u)$ were identified with $u$, which is either an input leaf of $\D$ or has parents. Thus every leaf is labeled by an input.

\emph{Patterns and certificate.} Every non-leaf vertex other than $v$ keeps its rule and parents from $\D$ or from $\D^\circ$, and $v$ receives the rule and parents of the root of $\D^\circ$, whose pattern produced $\tau(v)$. Hence $\D'$ satisfies Definition~\ref{def:dg}. Its do-vertices are those of $\D^\circ$ other than identified leaves, and those do-vertices of $\D$ other than $v$ that remain, which gives the claim on the certificate. Finally, a vertex $w\notin\De_\D(\{v\})$ of $\D$ that remains in $\D'$ has the same ancestors, rules, and parents as in $\D$, so $\D'_w=\D_w$ and $\phi(w)$ is unchanged.
\end{proof}

We repair the failing vertices in topological order. If the term of a vertex has no derivation in $G'$, we derive the terms of its children instead, down to the root if necessary, so this yields a $G'$-admissible derivation whenever $Q$ has one. By Theorem~\ref{thm:validation}, the new functional is valid in $G'$, and it keeps the formulas of the valid core that remain in use.

\subsection{Families of Diagrams and Robustness Profiles}
\label{sec:envelopes}
Separation, and hence admissibility, survives edge deletion.

\begin{propositionrep}[Edge deletion]\label{prop:envelope}
Let $G''\subseteq G'$ be ADMGs whose vertices include the variables of $\D$. If $\D$ is $G'$-admissible, then $\D$ is $G''$-admissible. Consequently, for a set $V'\supseteq V$ and a set $E_c$ of candidate edges between vertices of $V'$ such that the graph $G\cup E_c$ over $V'$ with the edges of $G$ and $E_c$ is an ADMG, if $\D$ is $(G\cup E_c)$-admissible, then $f_\D$ is valid in all $2^{|E_c|}$ diagrams $G\cup S$ over $V'$ with $S\subseteq E_c$.
\end{propositionrep}
\begin{proof}
Each statement of $\cert(\D)$ holds in $G'$ and therefore in $G''$ by Lemma~\ref{lem:edgeremoval}, which applies because the statement mentions only variables of $\D$ and their intervention vertices. For the second claim, $G\cup S\subseteq G\cup E_c$ for every $S\subseteq E_c$, so $\D$ is $(G\cup S)$-admissible, and Theorem~\ref{thm:validation} applies.
\end{proof}

A single test thus certifies a functional for every combination of suspected unobserved confounders or extra arrows in $E_c$. The converse fails: edges that are each certified alone need not be certified together, as the following example shows.

\begin{example}[Running example, continued]\label{ex:hr2}
Of the 18 diagrams obtained from $G_\HR$ by adding or reversing one edge, \textup{\textsc{Validate}} certifies exactly four: $A\leftrightarrow B$, $A\leftrightarrow X$, $E\leftrightarrow X$, and $E\leftrightarrow Y$. Thus~\eqref{eq:hr} remains valid under unobserved confounding between attitude and performance. In contrast, $\sigma_4$ fails whenever $A$ and $E$ become connected ($A\to E$, $E\to A$, $A\leftrightarrow E$), and $\sigma_5$ fails for any new link between $Y$ and one of $A$, $B$, $X$; in particular~\eqref{eq:hr} is not certified if attitude affects salary directly. The target may also add a variable $N$ that appears in no input. If $N$ is a common cause of attitude and performance ($N\to A$, $N\to X$), \eqref{eq:hr} is certified, as for $A\leftrightarrow X$; if it mediates an effect of attitude on salary ($A\to N\to Y$), $\sigma_5$ fails, as for $A\to Y$. The edges $A\leftrightarrow B$ and $A\leftrightarrow X$ are each certified alone, but together they open the path $I_X\to X\leftrightarrow A\leftrightarrow B$, on which $A$ is a conditioned collider, and $\sigma_2$ fails; \eqref{eq:hr} then differs from the query in random models, so it is not valid under both (Figure~\ref{fig:hr}c). By Proposition~\ref{prop:envelope}, one test on $G_\HR\cup\{A\leftrightarrow X, E\leftrightarrow Y\}$ certifies~\eqref{eq:hr} under both confounders and each of them alone (Figure~\ref{fig:hr}b). If $A\to X$ is reversed, only $\sigma_1$ fails, and Appendix~\ref{app:local-repair} demonstrates local repair for this target. Of the ten edge additions that are not certified, a Jacobian rank test (Appendix~\ref{app:experiments}) shows that seven make the query non-identifiable, so no repair exists.
\end{example}

Because checks are fast (Section~\ref{sec:experiments}), a derivation can be screened against every candidate edge, which yields a \emph{robustness profile}: the edges with which the functional is certified and the statements that each other edge violates. Sets of edges must be checked as sets, each by a single run of \textup{\textsc{Validate}} (Proposition~\ref{prop:envelope}). Published with a formula, a certificate lets readers check it in their own diagram. Appendix~\ref{app:profile} gives an applied example: the robustness profile of a published formula for the effect of salt-adding behavior on blood pressure.

\section{Normalization and Limits}
\label{sec:limits}

\subsection{Normalization}
\label{sec:normalization}
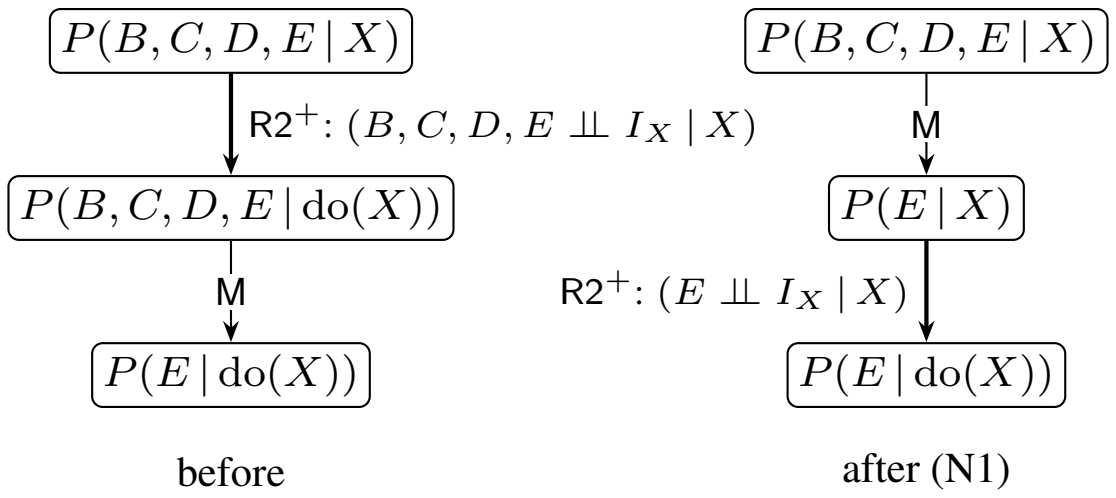
\begin{figure}[t]
\centering
\begin{tikzpicture}[x=1cm,y=0.85cm]
  \node[term] (a1) at (0,0) {$P(B,C,D,E\given X)$};
  \node[term] (a2) at (0,-1.3) {$P(B,C,D,E\given\doo{X})$};
  \node[term] (a3) at (0,-2.6) {$P(E\given\doo{X})$};
  \draw[->, thick] (a1) -- node[dl, right=2pt, align=left]{$\Rr{2}{+}$: $(B,C,D,E\indep I_X\given X)$} (a2);
  \draw[->] (a2) -- node[rl]{M} (a3);
  \node[font=\footnotesize] at (0,-3.35) {before};
  \node[term] (b1) at (4.6,0) {$P(B,C,D,E\given X)$};
  \node[term] (b2) at (4.6,-1.3) {$P(E\given X)$};
  \node[term] (b3) at (4.6,-2.6) {$P(E\given\doo{X})$};
  \draw[->] (b1) -- node[rl]{M} (b2);
  \draw[->, thick] (b2) -- node[dl, left=2pt, align=left]{$\Rr{2}{+}$: $(E\indep I_X\given X)$} (b3);
  \node[font=\footnotesize] at (4.6,-3.35) {after (N1)};
\end{tikzpicture}
\caption{Rewrite (N1) moves a marginalization ahead of a do-step. The new side condition follows from the old one by decomposition.}
\label{fig:norm}
\end{figure}

The certificate belongs to the derivation, not to the functional. Search procedures often marginalize only after a do-step, as on the left of Figure~\ref{fig:norm}. This requires the whole set $\{B,C,D,E\}$ to be separated from $I_X$, although only $E$ matters. Three rewrites remove such detours.

\begin{enumerate}[label=(N\arabic*),leftmargin=*,itemsep=1pt,topsep=2pt]
\item\label{rw:n1} If a marginalization or conditioning vertex $w$ is the only child of a do-vertex $v$ with parent $u$, apply the operation of $w$ to $\tau(u)$ first and the rule of $v$ afterwards.
\item\label{rw:n2} If a marginalization vertex $w$ is the only child of a product vertex $v$ with parents $(u_1,u_2)$ and removes some but not all response variables of $\tau(u_1)$, marginalize them out of $\tau(u_1)$ before the product.
\item\label{rw:n3} If a do-vertex $w$ is the only child of a do-vertex $v$, both apply the same rule, Rule~2 or Rule~3, and $w$ removes interventions that $v$ adds, omit them in both steps.
\end{enumerate}

\begin{propositionrep}[Normalization]\label{prop:normalization}
Each rewrite turns $\D$ into a derivation DAG $\D'$ for $Q$ from $\Pi$ with $f_{\D'}=f_\D$, and for every ADMG $H$, $\D'$ is $H$-admissible if $\D$ is. Exhaustive rewriting terminates.
\end{propositionrep}
\begin{proof}
\emph{(N1), structure.} Let $\tau(u)=P(A\given\doo{B_u},C_u)$ and let $w$ remove $Z'\subsetneq A$ from the response set of $\tau(v)$, which equals $A$ because do-calculus rules preserve the response set. The new vertex $x$ carries $P(A\setminus Z'\given\doo{B_u},C_u)$ for $\rM$ or $P(A\setminus Z'\given\doo{B_u},C_u\cup Z')$ for $\rC$; this is a term because $Z'\subseteq A$ is disjoint from $B_u\cup C_u$. The rule $r(v)$ moves the same set between conditioning, intervention, and absence as before, never touching response variables, so applying it to $\tau(x)$ produces exactly $\tau(w)$; for example, for $\rC$ after $\Rr{2}{+}$ with $Z$ moved from conditioning to intervention, $P(A\setminus Z'\given\doo{B},C\cup Z\cup Z')$ becomes $P(A\setminus Z'\given\doo{B\cup Z},C\cup Z')=\tau(w)$. The old $v$ had $w$ as its only child, so deleting it affects no other vertex.

\emph{(N1), formula.} Let $\phi=\phi(u)$. The do-step either leaves the formula unchanged or, for $\Rr{1}{-}$ and $\Rr{3}{-}$, substitutes $z^\circ$ for $Z$, which is disjoint from the response set $A$. The operation of $w$ sums over $Z'$ or normalizes over $A\setminus Z'$, both subsets of $A$. Before the rewrite, $\phi(w)$ is $\sum_{Z'}(\phi[Z{:=}z^\circ])$ or $\phi[Z{:=}z^\circ]/\sum_{A\setminus Z'}(\phi[Z{:=}z^\circ])$, and after it, $(\sum_{Z'}\phi)[Z{:=}z^\circ]$ or $(\phi/\sum_{A\setminus Z'}\phi)[Z{:=}z^\circ]$, with the substitution omitted for the other do-calculus rules. Substituting constants for the variables in $Z$ commutes with summing over variables outside $Z$ and with forming quotients, so the two formulas define the same function. Hence $\sem{w}_h$ is unchanged for all inputs $h$, and so is the distribution computed at every other vertex.

\emph{(N1), certificate.} For an ADMG $H$, let $\sigma(v)$ be the statement $(A\indep Y\given S)$ in $\aug{H}{B}$, where $Y\in\{Z,I_Z\}$. The new do-vertex has the statement $(A\setminus Z'\indep Y\given S)$ in the same graph after $\rM$, and $(A\setminus Z'\indep Y\given S\cup Z')$ after $\rC$, because $Z'$ has moved into the conditioning set of the term. These follow from $\sigma(v)$ by decomposition and weak union (Lemma~\ref{lem:graphoid}), for every $H$. All other statements are unchanged.

\emph{(N2).} Let $\tau(u_1)=P(A\given\doo{B},C\cup D)$ and $\tau(u_2)=P(D\given\doo{B},C)$, and let $w$ remove $Z_1\cup Z_2$ with $\emptyset\ne Z_1\subsetneq A$ and $Z_2\subseteq D$. The new vertex $x$ carries $P(A\setminus Z_1\given\doo{B},C\cup D)$, and $(x,u_2)$ match the product pattern with child $P((A\setminus Z_1)\cup D\given\doo{B},C)$. This term is $\tau(w)$ if $Z_2=\emptyset$; otherwise, $w$ removes $Z_2$ from it. By Lemma~\ref{lem:welldefined}, $Z_1$ is not free in $\phi(u_2)$, so $\sum_{Z_1\cup Z_2}\phi(u_1)\phi(u_2)=\sum_{Z_2}(\sum_{Z_1}\phi(u_1))\,\phi(u_2)$, and the functional is unchanged. No do-vertex is affected, so the certificate is unchanged.

\emph{(N3).} Let $u$ be the parent of $v$, let $v$ add interventions on $Z_v$ and $w$ remove interventions on $Z_w$, and let $Z=Z_v\cap Z_w\ne\emptyset$. After the rewrite, $v$ adds interventions on $Z_v\setminus Z$ and $w$ removes interventions on $Z_w\setminus Z$. For Rule~2, the variables in $Z$ stay in the conditioning set of all three terms, and for Rule~3, they appear in none of them, so the patterns match and $w$ keeps its term. A step whose set becomes empty is omitted; if both are, $u$ takes the place of $w$. The side conditions of $v$ and $w$ are $(A\indep I_{Z_v}\given S_v)$ in $\aug{H}{B_v}$ and $(A\indep I_{Z_w}\given S_w)$ in $\aug{H}{B_w}$. The rewrite replaces $Z_v$ by $Z_v\setminus Z$ and $Z_w$ by $Z_w\setminus Z$ in $I_{Z_v}$ and $I_{Z_w}$ but changes neither the sets $S_v$, $S_w$, $B_v$, and $B_w$ nor the response set $A$: for Rule~2, $S_v$ and $S_w$ contain $Z$ before and after the rewrite. The new statements follow by decomposition (Lemma~\ref{lem:graphoid}). The formula is unchanged by $\Rr{2}{+}$, $\Rr{2}{-}$, and $\Rr{3}{+}$. For $\Rr{3}{-}$, the substitution for $Z$ is omitted, and it had no effect, because $Z$ is disjoint from $\Var(\tau(u))$ and hence not free in $\phi(v)=\phi(u)$ by Lemma~\ref{lem:welldefined}.

\emph{Termination.} (N3) decreases the total number of variables that the do-steps of $\D$ add, delete, or move, and (N1) and (N2) do not change it. For (N1) and (N2), consider the number of triples $(y,w,z)$ in which $w$ is a marginalization or conditioning vertex that removes $z$ from the response set of its parent and $y$ is a do-vertex or product vertex that is an ancestor of $w$. For the variables that it takes over from $w$, the new $\rM$ or $\rC$ vertex $x$ has fewer such ancestors than $w$ had, namely only those of $u$ or $u_1$; the other variables of $w$, if any, and all descendants of $w$ see one new do-vertex or product vertex in place of $v$. Hence this number strictly decreases, and rewriting terminates.
\end{proof}

\begin{toappendix}
Rule~1 can be simulated by Rules~2 and~3~\citep[Lemma~4]{huang2006pearl}, with equivalent side conditions~\citep[Theorem~2]{yvernes2026unveiling}, and do-search omits it for efficiency~\citep{tikka2021dosearch}. Validation can do the same.
\begin{proposition}[Rule 1 can be omitted]\label{prop:rule1}
For every ADMG $H$ and pairwise disjoint sets $A,B,C,Z$ of its vertices with $A,Z\ne\emptyset$, $(A\indep Z\given B,C)$ holds in $\aug{H}{B}$ if and only if both $(A\indep I_Z\given B,C)$ and $(A\indep I_Z\given B,C,Z)$ hold in $\aug{H}{B}$. Hence replacing every $\Rr{1}{+}$ step by $\Rr{3}{+}$ followed by $\Rr{2}{-}$, and every $\Rr{1}{-}$ step by $\Rr{2}{+}$ followed by $\Rr{3}{-}$, preserves both the functional and the set of diagrams in which the derivation is admissible.
\end{proposition}
\begin{proof}
All separation statements in this proof are statements in $\aug{H}{B}$, and $S=B\cup C$. Since $Z\cap B=\emptyset$, every $z\in Z$ keeps the edge $I_z\to z$ in $\aug{H}{B}$, and $I_z$ has no other edges.

($\Rightarrow$, first statement.) Suppose a path from some $I_z$ to $A$ is m-connecting given $S$. It starts with $I_z\to z$, and $z\notin S$. The interior vertices of its subpath from $z$ to $A$ have the same edges on both paths, so the subpath is m-connecting given $S$, contradicting $(A\indep Z\given S)$.

($\Rightarrow$, second statement.) The \emph{moral graph} of a DAG joins any two vertices that have a common child and drops the directions of all edges. We use the moralization criterion: $(X\indep Y\given T)$ holds in a DAG if and only if $T$ separates $X$ from $Y$ in the moral graph of the subgraph induced by $\An(X\cup Y\cup T)$~\citep{lauritzen1990independence}, applied to the canonical DAG of $\aug{H}{B}$. Since $I_z$ is a parent of $z$, $\An(A\cup I_Z\cup S\cup Z)=\An(A\cup Z\cup S)$, so both statements are evaluated in the same moral graph $\mathcal{M}$. Suppose a path in $\mathcal{M}$ from $I_z$ to $a\in A$ avoids $S\cup Z$. The vertex $w$ that follows $I_z$ on the path is not $z$, so $w$ and $I_z$ have a common child. The only child of $I_z$ is $z$; hence $w$ is a parent of $z$ and $w$--$z$ is an edge of $\mathcal{M}$. Then $z$--$w$ followed by the rest of the path connects $z$ to $a$ in $\mathcal{M}$ while avoiding $S$, contradicting $(A\indep Z\given S)$.

($\Leftarrow$) Suppose a path $p$ from some $z\in Z$ to $A$ is m-connecting given $S$; replacing $z$ by the last vertex of $Z$ on $p$, we may assume that no interior vertex of $p$ lies in $Z$. If the first edge of $p$ leaves $z$ as a tail ($z\to\cdots$), then prepending $I_z\to z$ makes $z$ a non-collider outside $S$, and the result is m-connecting given $S$, contradicting $(A\indep I_Z\given S)$. Otherwise the first edge has an arrowhead at $z$, and prepending $I_z\to z$ makes $z$ a collider, which is in $S\cup Z$. Non-colliders of $p$ lie outside $S$ and outside $Z$, and its colliders lie in $\An(S)\subseteq\An(S\cup Z)$, so the path is m-connecting given $S\cup Z$, contradicting $(A\indep I_Z\given S\cup Z)$.

For the second claim, the side conditions of $\Rr{3}{+}$ and $\Rr{2}{-}$ (and of $\Rr{2}{+}$ and $\Rr{3}{-}$) in the simulation are exactly the two statements above, both in $\aug{H}{B}$. The formulas agree: $\Rr{3}{+}$ and $\Rr{2}{-}$ leave the formula unchanged, as $\Rr{1}{+}$ does, and $\Rr{2}{+}$ followed by $\Rr{3}{-}$ substitutes $z^\circ$ for $Z$, as $\Rr{1}{-}$ does.
\end{proof}
\end{toappendix}

\subsection{Limits of Validation by Derivation DAGs}
\label{sec:incompleteness}
Even after normalization, the test is sufficient but not necessary, because validity is a property of the functional, whereas admissibility is a property of one derivation. Another derivation of $f_\D$ may be admissible in $G'$ when $\D$ is not (Proposition~\ref{prop:nonnecessity}), or there may be none.

\begin{toappendix}
\begin{proposition}\label{prop:nonnecessity}
There exist $G$, $G'$, $\Pi$, $Q$, and a $G$-admissible derivation DAG $\D$ such that $f_\D$ is valid in $G'$ but $\D$ is not $G'$-admissible. Moreover, some other derivation DAG $\tilde\D$ with $f_{\tilde\D}=f_\D$ is $G'$-admissible.
\end{proposition}
\begin{proof}
Let $G$ have edges $X\to W$ and $X\to Y$, and $G'$ have edges $X\to Y$ and $X\leftrightarrow W$; let $\Pi=(P(W,X,Y))$ and $Q=P(Y\given\doo{X})$. Let $\D$ derive $P(Y\given X,W)$ and $P(W,Y\given X)$ from the input by $\rC$, then $P(W\given X)$ by $\rM$, then $P(Y\given\doo{X},W)$ and $P(W\given\doo{X})$ by $\Rr{2}{+}$, multiply them by $\rP$, and marginalize out $W$ by $\rM$. Its certificate is $(Y\indep I_X\given W,X)$ and $(W\indep I_X\given X)$ in $G^+$. Both hold in $G$, because every path from $I_X$ passes through the conditioned non-collider $X$. In $G'$, the path $I_X\to X\leftrightarrow W$ has the conditioned collider $X$, so $(W\indep I_X\given X)$ fails and $\D$ is not $G'$-admissible. However, for every distribution $h$ for $P(W,X,Y)$, $f_\D(h)(x,y)=\sum_w h(y\given x,w)\,h(w\given x)=h(y\given x)$, where $h(\cdot\given\cdot)$ denotes conditional distributions computed from $h$. Let $\tilde\D$ derive $P(X,Y)$ by $\rM$, $P(Y\given X)$ by $\rC$, and $Q$ by $\Rr{2}{+}$ with certificate $(Y\indep I_X\given X)$ in $G'^+$. This holds: the paths from $I_X$ are $I_X\to X\to Y$, blocked by the conditioned non-collider $X$, and $I_X\to X\leftrightarrow W$, which ends at $W$. Hence $f_{\tilde\D}(h)=h(y\given x)=f_\D(h)$, and by Theorem~\ref{thm:validation}, $f_\D$ is valid in $G'$.
\end{proof}
\end{toappendix}

\begin{propositionrep}[No admissible derivation]\label{prop:noderivation}
There exist $G$, $G'$, $\Pi=(P(V))$, $Q$, and a $G$-admissible derivation DAG $\D$ such that $f_\D$ is valid in $G'$ but no derivation DAG that induces $f_\D$ is $G'$-admissible.
\end{propositionrep}
\begin{proof}
Let $G$ have edges $W\to X$, $W\to Y$, and $X\to Y$, and $G'$ have edges $X\to W$ and $X\to Y$; let $\Pi=(P(W,X,Y))$ and $Q=P(Y\given\doo{X})$, and let all variables be binary with reference value $0$. Let $\D$ derive $P(Y\given X,W)$ from the input by $\rC$ and $P(W)$ by $\rM$, then $P(Y\given\doo{X},W)$ by $\Rr{2}{+}$ and $P(W\given\doo{X})$ by $\Rr{3}{+}$, multiply them by $\rP$, and marginalize out $W$ by $\rM$, so that $\phi_\D=\sum_WP(Y\given X,W)P(W)$ with marginals and conditionals written out. Its certificate is $(Y\indep I_X\given W,X)$ and $(W\indep I_X)$ in $G^+$. Both hold in $G$: every path from $I_X$ to $Y$ contains $W$ or $X$ as a conditioned non-collider, and every path from $I_X$ to $W$ contains $X$ or $Y$ as a collider.

The derivation DAG $\D$ is also admissible in the diagram over $\{W,X,Y\}$ in which $X\to Y$ is the only edge (Proposition~\ref{prop:envelope}), so a target that adds one edge to its source suffices.

\emph{Validity in $G'$.} Let $M\in\Mod(G')$. In $G'^+$, $(Y\indep W\given X)$ and $(Y\indep I_X\given X)$ hold, because $X$ is a conditioned non-collider on every path from $W$ or $I_X$ to $Y$. By Rules~1 and~2, $P^M(y\given x,w)=P^M(y\given x)=P^M(y\given\doo{x})$ for all values. Hence $f_\D$ computes $\sum_wP^M(y\given x,w)P^M(w)=P^M(y\given\doo{x})$ from the input of $M$, and $f_\D$ is valid in $G'$.

\emph{Inputs that distinguish $f_\D$.} It remains to show that no $G'$-admissible derivation DAG induces $f_\D$. For $0<t<1$, let $h_t$ be the distribution for $P(W,X,Y)$ that is proportional to $1$ at the four values with $x=0$ and at $(w,x,y)=(0,1,0)$, and to $t$ at the three other values with $x=1$; the normalizing constant is $5+3t$. Since $h_t$ is positive, it is the observational distribution of a positive model with edges $X\to W$, $X\to Y$, and $W\to Y$, and hence compatible. With conditional and marginal distributions computed from $h_t$,
\begin{equation}\label{eq:noderivation}
f_\D(h_t)(x{=}1,y{=}1)\ \ge\ h_t(y{=}1\given x{=}1,w{=}1)\,h_t(w{=}1)=\frac12\cdot\frac{2+2t}{5+3t}\ \ge\ \frac15 .
\end{equation}
Let $\tilde\D$ be a $G'$-admissible derivation DAG for $Q$ from $\Pi$. We show that $f_{\tilde\D}(h_t)(x{=}1,y{=}1)\le t/c$ for a constant $c>0$ that does not depend on $t$. If $f_{\tilde\D}=f_\D$, this contradicts~\eqref{eq:noderivation} for $t<c/5$.

\emph{Do-steps in $G'$.} Consider a do-step that is admissible in $G'$, and let $A$ be the response set of its two terms.
\begin{enumerate}[label=(\alph*),leftmargin=*,itemsep=1pt,topsep=2pt]
\item\label{it:nod:x} The step does not add or delete $X$. Otherwise, it applies Rule~1 or~3 to a set that contains $X$, and $A$ contains $W$ or $Y$. The edge from $X$ to this variable for Rule~1, and $I_X\to X$ followed by this edge for Rule~3, is a path to $A$. Neither $X$ nor a variable in $A$ is in the intervention set $B$ of the side condition, so the path is present. It is m-connecting, because for Rule~3, its only interior vertex $X$ is a non-collider that is not in the conditioning set. Hence the side condition fails.
\item\label{it:nod:a} If $X\in A$, the step is $\Rr{3}{+}$ or $\Rr{3}{-}$. Otherwise, it applies Rule~1 or~2 to a set that contains some $u\in\{W,Y\}$. The edge $X\to u$ for Rule~1, and the path $I_u\to u\leftarrow X$ with the conditioned collider $u$ for Rule~2, is m-connecting, and the side condition fails.
\end{enumerate}

\emph{Claim.} For a term $\tau=P(A\given\doo{B},C)$ with $X\in\Var(\tau)$, let $T(\tau)=(A\cup C)\setminus\{X\}$ if $X\in A$, and $T(\tau)=A$ otherwise. We claim that for every vertex $v$ of $\tilde\D$ there is a constant $c\in(0,1]$, which does not depend on $t$, such that the distribution $g=\sem{v}_{h_t}$ satisfies the following for all $t\in(0,1)$.
\begin{enumerate}[label=(\roman*),leftmargin=*,itemsep=1pt,topsep=2pt]
\item\label{it:nod:i} If $X\notin\Var(\tau(v))$, then $g\ge c$ at all values; otherwise, $g\ge c$ at all values with $x=0$.
\item\label{it:nod:ii} If $X\in\Var(\tau(v))$, then $g\ge c$ at the value at which $x=1$ and all other variables are $0$.
\item\label{it:nod:iii} If $X\in\Var(\tau(v))$, then $g\le t/c$ at every value at which $x=1$, some variable in $T(\tau(v))$ is $1$, and all variables other than $X$ outside $T(\tau(v))$ are $0$.
\end{enumerate}
The root has the term $P(Y\given\doo{X})$ with $T(Q)=\{Y\}$, so~\ref{it:nod:iii} gives the required bound. We prove the claim by induction along a topological order of $\tilde\D$, where $c$ is a constant for which the parents of $v$ satisfy the claim. By Lemma~\ref{lem:welldefined}, all computed values lie in $(0,1]$.

\emph{Leaf.} The term is $P(W,X,Y)$ with $T=\{W,Y\}$, and the claim holds with constant $1/8$, because $1/(5+3t)\ge1/8$ and $t/(5+3t)\le t$.

\emph{Do-steps.} By~\ref{it:nod:x}, $X$ belongs to both terms or to neither. The distribution of the child is that of the parent, read as constant in added variables, or with $0$ substituted for deleted variables other than $X$. Hence~\ref{it:nod:i} and~\ref{it:nod:ii} carry over with the same constant. Both terms have the same set $T$: if $X\in A$, only $B$ changes by~\ref{it:nod:a}, and otherwise, $T=A$. Therefore, all variables other than $X$ that the step moves, adds, or deletes lie outside $T$, where~\ref{it:nod:iii} sets them to $0$, and~\ref{it:nod:iii} carries over as well.

\emph{$\rM$.} Every value of the child is a sum of at most four values of the parent. If $X\in Z$, the child does not contain $X$, and each sum includes a value with $x=0$, which gives~\ref{it:nod:i}. If $X\notin Z$, \ref{it:nod:i} carries over, and the sum in~\ref{it:nod:ii} includes the value at which the variables in $Z$ are $0$ as well. For~\ref{it:nod:iii}, $T$ of the parent is the disjoint union of $T$ of the child and $Z$, so~\ref{it:nod:iii} for the parent applies to every value in the sum, which is at most $4t/c$.

\emph{$\rC$.} The distribution of the child is $g/m$, where $g$ is that of the parent and $m=\sum_{A\setminus Z}g\le1$. Both terms have the same variables and $g/m\ge g$, so~\ref{it:nod:i} and~\ref{it:nod:ii} carry over. For~\ref{it:nod:iii}, $T$ of the child is a subset of $T$ of the parent, so $g\le t/c$ at the values in question. Moreover, $m\ge c$ there: if $X\in A\setminus Z$, the sum $m$ includes a value with $x=0$; otherwise, $T$ of the child is $A\setminus Z$, all other variables except $X$ are $0$, and $m$ includes the value in~\ref{it:nod:ii} for the parent. Hence $g/m\le t/c^2$.

\emph{$\rP$.} Let $g_1$ and $g_2$ be the distributions of the parents with terms $\tau_1=P(A\given\doo{B},C,Z)$ and $\tau_2=P(Z\given\doo{B},C)$. In~\ref{it:nod:i} and~\ref{it:nod:ii}, both factors are at least $c$ by~\ref{it:nod:i} or~\ref{it:nod:ii} for the parents, so $g_1g_2\ge c^2$. For~\ref{it:nod:iii}, it suffices that one factor is at most $t/c$, because the other is at most $1$. If $X\in A$, then $T(\tau_1)$ is $T$ of the child, and $g_1\le t/c$. If $X\in Z\cup B\cup C$, then $T(\tau_1)=A$, and $T$ of the child is the disjoint union of $A$ and $T(\tau_2)$. If some variable in $T(\tau_2)$ is $1$, then $g_2\le t/c$, because the variables of $\tau_2$ outside $T(\tau_2)$ are outside $T$ of the child. Otherwise, all variables in $T(\tau_2)$ are $0$ and some variable in $A$ is $1$, so all variables of $\tau_1$ outside $A$ except $X$ are $0$, and $g_1\le t/c$.
\end{proof}

In the proof, $\D$ induces $\sum_WP(Y\given X,W)P(W)$ in $G$ with edges $W\to X$, $W\to Y$, and $X\to Y$, and $G'$ has $X\to W$ and $X\to Y$. In $G'$, $Y$ and $W$ are separated given $X$, so $f_\D$ is valid: it agrees with $P(Y\given X)$ on the inputs of all models in $\Mod(G')$, but not on all compatible inputs. \citet{yvernes2026causal} study the same formula in $G'$ (Appendix~\ref{app:related}). Thus no search over derivations certifies every valid functional, even for a single observational input, where do-calculus is complete~\citep{huang2006pearl}. However, the separation of $Y$ and $W$ can be tested in $G'$.

\begin{propositionrep}[Dropping variables]\label{prop:drop}
Let $w$ be a marginalization vertex of $\D$ that is the only child of a product vertex with parents $(u_1,u_2)$ labeled $P(A\given\doo{B},C,Z)$ and $P(Z\given\doo{B},C)$ and that removes a set $Z'\subseteq Z$. Suppose that $\D_{u_1}$ is $G'$-admissible and that $(A\indep Z_1\given B,C,Z\setminus Z_1)$ holds in $\aug{G'}{B}$ for a nonempty set $Z_1\subseteq Z'$. Let $\D'$ result from $\D$ by removing $Z_1$ before the product, from $\tau(u_1)$ by $\Rr{1}{-}$ and from $\tau(u_2)$ by $\rM$; if $Z_1=Z$, the product is omitted. Then $f_{\D'}$ agrees with $f_\D$ on the inputs of every model in $\Mod(G')$, and $\D'$ is $G'$-admissible if $\D$ is. Hence, if $\D'$ is $G'$-admissible, then $f_\D$ is valid in $G'$.
\end{propositionrep}
\begin{proof}
\emph{Structure.} If $Z_1=Z$, then $Z'=Z$, and $\Rr{1}{-}$ applied to $\tau(u_1)$ gives $P(A\given\doo{B},C)=\tau(w)$, so the new vertex takes the place of $w$. Otherwise, $\Rr{1}{-}$ and $\rM$ give $P(A\given\doo{B},C,Z\setminus Z_1)$ and $P(Z\setminus Z_1\given\doo{B},C)$. These match the product pattern with child $P(A\cup(Z\setminus Z_1)\given\doo{B},C)$, from which $w$ removes $Z'\setminus Z_1$; if $Z_1=Z'$, the product takes the place of $w$. The product vertex of $\D$ has no other child, so $\D'$, restricted to the ancestors of its root, is a derivation DAG for $Q$ from $\Pi$.

\emph{Functional.} Let $M\in\Mod(G')$, let $h$ be its inputs, and let $g_1=\sem{u_1}_h$ and $g_2=\sem{u_2}_h$. By Theorem~\ref{thm:validation} applied to $\D_{u_1}$, $g_1=\tau(u_1)^M$. By Rule~1, $g_1$ does not depend on the values of $Z_1$, so $g_1=g_1[Z_1{:=}z_1^\circ]$. Hence
\[
\sum_{Z'}g_1g_2=\sum_{Z'\setminus Z_1}g_1[Z_1{:=}z_1^\circ]\sum_{Z_1}g_2 .
\]
If $Z_1\ne Z$, the right side is the distribution that $\D'$ computes in place of $\sem{w}_h$. If $Z_1=Z$, then $\sum_Zg_2=1$, because $g_2$ is a distribution for $\tau(u_2)$ by Lemma~\ref{lem:welldefined}, whether or not it equals $\tau(u_2)^M$, and the right side is $g_1[Z{:=}z^\circ]$, as computed by $\D'$. All other vertices of $\D'$ that belong to $\D$ keep their rules and parents, so $f_{\D'}(h)=f_\D(h)$.

\emph{Admissibility.} The certificate of $\D'$ consists of statements of $\cert(\D)$ and of $(A\indep Z_1\given B,C,Z\setminus Z_1)$ in $\aug{G'}{B}$, which holds by assumption. If $\D'$ is $G'$-admissible, then $f_{\D'}$ is valid in $G'$ by Theorem~\ref{thm:validation}, and since $f_\D$ agrees with it on the inputs of all models in $\Mod(G')$, so is $f_\D$.
\end{proof}

In the example, dropping $W$ replaces $\D$ by a derivation of $P(Y\given X)$ whose certificate, $(Y\indep I_X\given W,X)$ and $(Y\indep W\given X)$, holds in $G'$. Failing steps that serve only to derive the factor of $Z_1$ disappear. When \textup{\textsc{Validate}} is inconclusive, we therefore drop variables wherever Proposition~\ref{prop:drop} applies, normalize, and repeat while it applies.

For some identifiable queries, no functional can be certified: every derivation DAG induces a rational function of the input entries (Proposition~\ref{prop:rational}), but \citet{kivva2026incompleteness} give an instance with inputs $P(X,Z)$, $P(X,T)$, and $P(Z,W)$ in which $P(W,T)$ is identifiable and agrees with no such function on binary models.

\begin{toappendix}
\begin{proposition}[Derivations induce rational functionals]\label{prop:rational}
For every derivation DAG $\D$, each value of $f_\D(h)$ is a rational function of the input entries. Consequently, if no such function agrees with $Q$ on all models in $\Mod(G')$, then no derivation DAG for $Q$ is $G'$-admissible.
\end{proposition}
\begin{proof}
The formula $\phi_\D$ is built from the input symbols by finite sums, products, quotients, and substitutions of constants, and each of these operations takes rational functions of the input entries to rational functions. Hence every value of $f_\D(h)=\phi_\D(h)$ is a rational function of the input entries. For the second claim, a $G'$-admissible derivation DAG $\D$ for $Q$ from $\Pi$ would, by Theorem~\ref{thm:validation}, satisfy $Q^M=f_\D(\pi_1^M,\dots,\pi_k^M)$ for all $M\in\Mod(G')$, so the rational function $f_\D$ would agree with $Q$ on $\Mod(G')$, a contradiction.
\end{proof}
\end{toappendix}

\begin{table*}[t]
\caption{Random diagrams with five and six vertices: mean number of vertices, do-steps, and inputs of the search derivation; targets except deletions; share of valid ones certified (recall) with the search derivation (raw), normalized, and after dropping variables; valid ones missed (with another admissible derivation of $f_\D$); median times, re-identifying by ID (\textsc{obs}) or search (\textsc{fus}), and for one random model.}
\label{tab:random}
\centering
\small
\setlength{\tabcolsep}{4.4pt}
\begin{tabular}{@{}lrrrrrrrrrrr@{}}
\toprule
& & & & & \multicolumn{3}{c}{recall} & & \multicolumn{3}{c}{time per target}\\
\cmidrule(lr){6-8}\cmidrule(l){10-12}
Setting & $|\D|$ & do & $|\Pi|$ & targets / valid & raw & normalized & dropping & missed (alt.) & \textup{\textsc{Validate}} & re-identify & model\\
\midrule
\textsc{obs}, $n=5$ & 5.5 & 1.5 & 1.0 & 20\,812 / 15\,002 & 98.6\% & 98.8\% & 99.9\% & 12 (0) & 19\,$\mu$s & 27\,$\mu$s & 1.1\,ms\\
\textsc{obs}, $n=6$ & 6.0 & 1.6 & 1.0 & 30\,118 / 22\,636 & 98.8\% & 98.9\% & 99.9\% & 18 (6) & 17\,$\mu$s & 26\,$\mu$s & 1.3\,ms\\
\textsc{fus}, $n=5$ & 7.0 & 2.2 & 3.4 & 20\,514 / 14\,147 & 93.8\% & 97.8\% & 98.4\% & 228 (91) & 16\,$\mu$s & 451\,$\mu$s & 1.5\,ms\\
\textsc{fus}, $n=6$ & 7.9 & 2.5 & 3.7 & 30\,206 / 21\,831 & 93.9\% & 97.7\% & 98.4\% & 360 (89) & 19\,$\mu$s & 1.8\,ms & 2.3\,ms\\
\bottomrule
\end{tabular}
\end{table*}

\section{Experiments}
\label{sec:experiments}

\subsection{Experimental Design}
\label{sec:design}
We implemented derivation DAGs, \textup{\textsc{Validate}}, normalization, dropping of variables (Proposition~\ref{prop:drop}), and a search that applies the rules $\Rr{2}{\pm}$, $\Rr{3}{\pm}$, $\rM$, $\rC$, $\rP$ for every set $Z$ that fits their pattern, starting from the inputs and expanding terms in the order in which they were derived. It omits Rule~1, which is not needed (Proposition~\ref{prop:rule1}). Appendix~\ref{app:experiments} gives details. Code is provided as supplementary material and will be released publicly.

We validate four benchmark derivations, including the running example and one with three interventional inputs, and derivations found by the search in random diagrams. For the latter, we generate ADMGs with $n\in\{5,6\}$ vertices by drawing a random order, adding each directed edge that agrees with it with probability $0.45$ and each bidirected edge with probability $0.25$, and choosing a query $P(Y\given\doo{X})$ for a random pair with a directed path from $X$ to $Y$. An \emph{instance} consists of a source diagram, a query, inputs, and the derivation that the search finds, the \emph{search derivation}. In setting \textsc{obs}, the input is $P(V)$ and we keep identifiable instances. In the data fusion setting \textsc{fus}, random inputs $P(A\given\doo{B},C)$ are added until the search identifies the query, up to eight inputs. We discard instances whose derivation has no do-step, since its functional is valid in every diagram, and keep 1\,000 instances per setting and $n$.

The targets are all ADMGs obtained from the source by adding an edge, reversing a directed edge, or deleting an edge. We call a target \emph{certified} if \textup{\textsc{Validate}} certifies the functional in it, and \emph{valid} if the functional is valid in it. Deletions are always both (Proposition~\ref{prop:envelope}), and we report them separately. For each random instance, four more targets add a vertex, joined to two random vertices by random edges, and nine more add or reverse two to four edges.

To determine whether the functional is valid in a target $H$, we draw three random binary models in $\Mod(H)$, with one binary unobserved variable per bidirected edge, and compare $f_\D$ on their inputs with the query computed from the model. As the \emph{ground truth}, we take the functional to be valid if the maximum absolute error is below $10^{-12}$ in all three. Both sides are rational functions of the model parameters, so a functional that fails for some model of this form fails on random parameters with probability one, the principle behind the falsifier of \citet{freni2026verifying}. A functional that fails only for models with more values counts as valid, so the recall below can only be too low.

\subsection{Results}
\label{sec:results}
On the four benchmark derivations, the verdict of \textup{\textsc{Validate}} matches the ground truth on all 57 targets (Table~\ref{tab:bench} in Appendix~\ref{app:experiments}). Table~\ref{tab:random} summarizes the results for random diagrams, and Appendix~\ref{app:large} repeats the experiment with up to ten vertices. Across 101\,650 targets other than deletions, no invalid functional was certified, as Theorem~\ref{thm:validation} guarantees; all 34\,917 deletions were certified.

The share of valid targets that are certified, the \emph{recall}, depends on the derivation. In \textsc{obs}, the search derives marginals and conditionals of $P(V)$ before applying do-steps, and normalization changes little. In \textsc{fus}, where derivations take detours, it raises recall from 94\% to 98\%. After dropping variables, recall is 99.9\% in \textsc{obs}, 98.4\% in \textsc{fus}, and 99.2\% overall. Short derivations contribute much to this number: 53\% of the valid targets have a search derivation with a single do-step, and all but one of them are certified. With two, three, and four or more do-steps, recall is 99.7\%, 96.8\%, and 93.3\% (Figure~\ref{fig:recall}). With two to four changed edges, it is at least 99.8\% in \textsc{obs} and 95.5--97.3\% in \textsc{fus}, and with an added vertex 99.8\%.

Of the 618 valid targets that are missed, 186 have another admissible derivation of the same functional; for the others, which may have none (Proposition~\ref{prop:noderivation}), the search there derives another functional. In targets that are not certified, 65--68\% of the vertices remain in the valid core on average. Where the search finds a new derivation, local repair succeeds too and keeps 35\% of the vertices (Appendix~\ref{app:experiments}).

\textup{\textsc{Validate}} takes a median of 16--19\,$\mu$s per target, and dropping variables 0.1\,ms where the certificate fails. In \textsc{obs}, re-identification by the ID algorithm is similarly fast (26--27\,$\mu$s), but it decides whether $Q$ is identifiable, not whether $f_\D$ is valid. In \textsc{fus}, re-identification requires the search, which takes 0.5--1.8\,ms and, with ten vertices, 0.5\,s (Appendix~\ref{app:large}). Evaluating $f_\D$ in one random model takes 1--2\,ms and can only refute validity.

\section{Conclusion}
\label{sec:conclusion}

A derivation DAG separates an identifying formula from the causal assumptions that justify it, which yields a simple, sound, and fast test of whether the formula remains valid when the diagram changes: check the certificate.

Our approach has several limitations. First, the test is sufficient but not necessary: the target may admit no derivation of a valid functional (Proposition~\ref{prop:noderivation}), and dropping variables covers only some of these cases. Recall is 93\% with four or more do-steps and 96--97\% for derivations from the lazy variant of ID (Appendix~\ref{app:iddag:explore}).

Second, the test needs a derivation. A formula that was not obtained by search or by one of the algorithms in Appendix~\ref{app:iddag} must be derived again, possibly by a slow search, and the functional may then differ. Third, the verdict is qualitative and relative to the target diagram: it reveals neither whether the target is correct nor, if a certificate fails, how far the functional is from the query. Fourth, the guarantee concerns identification in positive models, not the efficiency of estimators (Appendix~\ref{app:related}); without positivity, even the rules of do-calculus can fail~\citep{kivva2022revisiting}. Finally, our experiments cover mostly random diagrams with at most ten vertices and few changes, and recall may be lower in larger diagrams or in applications. How to find the derivation of a functional whose certificate holds in the most diagrams remains open.


\section*{Use of Generative AI}

We used generative AI tools to copyedit the paper, to review our arguments and results, and to write code for the experiments and algorithms. We take full responsibility for all content presented in this work, including text, claims, or artifacts produced with the aid of generative AI.

\bibliography{references}
\bibliographystyle{abbrvnat}


\begin{toappendix}
\section{Local Repair: Running Example}
\label{app:local-repair}
\begin{figure}[t]
  \begin{tikzpicture}[x=1cm,y=1cm,
  term/.append style={font=\fontsize{8}{9.5}\selectfont},
  dl/.append style={inner sep=0.5pt, font=\footnotesize},
  rl/.append style={font=\footnotesize\sffamily},
  core/.style={term, fill=certc!14},                 
  desc/.style={term, fill=normc!18},                 
  fresh/.style={term, draw=certc, line width=0.9pt}, 
  gone/.style={term, draw=black!40, dashed, fill=certc!5, text=black!45}, 
  newe/.style={->, certc},
  gonee/.style={->, black!35, dashed},
  faile/.style={->, thick, failc, dashed},
  stepn/.style={circle, fill=black!75, text=white, font=\fontsize{6.5}{6.5}\selectfont\bfseries\sffamily,
    inner sep=0pt, minimum size=9pt},
  note/.style={font=\scriptsize, inner sep=1pt},
  box/.style={draw, rounded corners=2pt, font=\fontsize{8}{9.5}\selectfont, inner sep=3pt},
]
  \def\ca{0.975}\def\cb{3.615}\def\cc{6.345}\def\cd{9.35}\def\ce{12.66}\def\cf{16.02}
  \def\rY{0}\def\rEY{-0.35}\def\rE{-0.70}\def\rM{-1.25}
  \def\rB{-1.80}\def\rAB{-2.15}\def\rA{-2.50}\def\rN{-3.70}

  \node[core] (p1) at (\ca,\rEY) {$P(Y,B,E,X)$};
  \node[core] (pyxbe) at (4.2,\rY) {$P(Y\given X,B,E)$};
  \node[core] (pe) at (\cb,\rE) {$P(E)$};
  \node[core] (pydxbe) at (9.18,\rY) {$P(Y\given\doo{X},B,E)$};
  \node[core] (pedx) at (\cc,\rE) {$P(E\given\doo{X})$};
  \node[core] (pedxb) at (\cd,\rE) {$P(E\given\doo{X},B)$};
  \node[core] (pyedxb) at (\ce,\rEY) {$P(Y,E\given\doo{X},B)$};
  \node[core] (pydxb) at (\cf,\rEY) {$P(Y\given\doo{X},B)$};
  \node[desc] (pybdx) at (\cf,\rM) {$P(Y,B\given\doo{X})$};
  \node[desc, line width=1pt] (q) at (\cf,\rAB) {$P(Y\given\doo{X})$};
  \node[core] (p2) at (\ca,\rAB) {$P(A,B,X)$};
  \node[core] (pbxa) at (\cb,\rB) {$P(B\given X,A)$};
  \node[gone] (pa) at (\cb,\rA) {$P(A)$};
  \node[core] (pbdxa) at (\cc,\rB) {$P(B\given\doo{X},A)$};
  \node[desc, draw=failc, line width=1pt] (padx) at (\cc,\rA) {$P(A\given\doo{X})$};
  \node[desc] (pabdx) at (\cd,\rAB) {$P(A,B\given\doo{X})$};
  \node[desc] (pbdx) at (\ce,\rAB) {$P(B\given\doo{X})$};
  \node[fresh] (pax) at (\cb,\rN) {$P(A,X)$};
  \node[fresh] (pagx) at (\cc,\rN) {$P(A\given X)$};

  \draw[gonee] (p2) -- node[rl, text=black!40]{M} (pa.west);
  \draw[faile] (pa) -- node[pos=0.55, cross out, draw=failc, line width=1.3pt,
      minimum size=6pt, inner sep=0pt] (x) {}
    node[pos=0.55, dl, below=4pt, text=failc]{$\Rr{3}{+}_1$} (padx.west);
  \draw[newe] (p2) -- node[rl, text=certc, pos=0.45]{M} (pax.north west);
  \draw[newe] (pax.east) -- node[rl, text=certc]{C} (pagx.west);
  \draw[newe, thick] (pagx.north) -- node[dl, right=1pt, text=certc]{$\Rr{2}{+}_6$} (padx.south);
  \draw[->] (p1) -- node[rl]{C} (pyxbe.west);
  \draw[->] (p1) -- node[rl]{M} (pe.west);
  \draw[->] (pyxbe.east) -- node[dl, above]{$\Rr{2}{+}_5$} (pydxbe.west);
  \draw[->] (pe.east) -- node[dl, below]{$\Rr{3}{+}_3$} (pedx.west);
  \draw[->] (pedx.east) -- node[dl, below]{$\Rr{1}{+}_4$} (pedxb.west);
  \draw[->] (pydxbe.east) -- node[rl]{P} (pyedxb);
  \draw[->] (pedxb.east) -- node[rl]{P} (pyedxb);
  \draw[->] (pyedxb.east) -- node[rl]{M} (pydxb);
  \draw[->] (p2.east) -- node[rl]{C} (pbxa.west);
  \draw[->] (pbxa.east) -- node[dl, above]{$\Rr{2}{+}_2$} (pbdxa.west);
  \draw[->] (padx.east) -- node[rl]{P} (pabdx);
  \draw[->] (pbdxa.east) -- node[rl]{P} (pabdx);
  \draw[->] (pabdx.east) -- node[rl]{M} (pbdx);
  \draw[->] (pydxb.south) -- node[rl, right=1pt]{P} (pybdx.north);
  \draw[->] (pbdx.north east) -- node[rl]{P} (pybdx.south west);
  \draw[->] (pybdx) -- node[rl, right=1pt]{M} (q);

  \begin{scope}[on background layer]
    \node[draw=certc, dashed, rounded corners=3pt, fill=certc!4, inner sep=4pt,
      fit=(pax)(pagx)] (dcirc) {};
  \end{scope}
  \node[stepn] (s1) at ($(x)+(-0.33,0.34)$) {1};
  \node[note, text=failc, anchor=west] at ($(s1.east)+(0.02,0)$) {$\sigma_1$ fails};
  \node[stepn, anchor=north west] (s2) at ($(dcirc.south west)+(0,-0.06)$) {2};
  \node[note, text=certc, anchor=west] at ($(s2.east)+(0.03,0)$)
    {insert $\D^\circ$ ($G'$-admissible)};
  \node[stepn] (s3) at ($(pa.south west)+(0.0,-0.22)$) {3};
  \node[note, text=black!50, anchor=west] at ($(s3.east)+(0.02,0)$) {delete};
  \node[note, text=failc, anchor=north west] at ($(padx.south east)+(-0.02,0)$) {$v$};

  \begin{scope}[every node/.append style={font=\scriptsize},
      ls/.style={minimum width=5mm, minimum height=2.6mm, inner sep=0pt},
      lt/.style={anchor=west, inner sep=1.5pt}]
    \node[core, ls] (l1) at (8.15,-3.50) {};
    \node[lt] (t1) at (l1.east) {valid core $K$: formula kept};
    \node[desc, ls, right=9pt of t1] (l2) {};
    \node[lt] (t2) at (l2.east) {descendant of $v$: new formula};
    \node[fresh, ls] (l3) at (8.15,-3.95) {};
    \node[lt] (t3) at (l3.east) {vertex of $\D^\circ$};
    \node[gone, ls, right=9pt of t3] (l4) {};
    \node[lt] (t4) at (l4.east) {deleted};
    \draw[faile] ($(t4.east)+(0.32,0)$) -- ++(0.55,0) coordinate (e5);
    \node[lt] (t5) at (e5) {failing do-step};
    \draw[->, thick] ($(t5.east)+(0.32,0)$) -- ++(0.55,0) coordinate (e6);
    \node[lt] (t6) at (e6) {do-step};
  \end{scope}

  \begin{scope}[shift={(0.2,-5.45)}, scale=0.62, every node/.style={transform shape}]
    \node[vtx] (A) at (0,0) {$A$};
    \node[vtx] (X) at (1.2,0) {$X$};
    \node[vtx] (Y) at (2.4,0) {$Y$};
    \node[vtx] (E) at (1.8,1.0) {$E$};
    \node[vtx] (B) at (1.8,-1.0) {$B$};
    \node[vtx, draw=failc, text=failc, font=\scriptsize] (IX) at (0.55,1.0) {$I_X$};
    \draw[->, failc] (IX) -- (X);
    \draw[->, failc, thick] (X) -- (A);
    \draw[->] (X) -- (Y); \draw[->] (E) -- (X); \draw[->] (E) -- (Y);
    \draw[->] (X) -- (B); \draw[->] (B) -- (Y); \draw[->] (A) to[bend right=25] (B);
  \end{scope}
  \node[note, anchor=north, align=center] at (1.05,-6.25)
    {target $G'$:\\[-1pt]$A\to X$ reversed;\\[-1pt]\textcolor{failc}{red path breaks $\sigma_1$}};

  \node[box, anchor=north west] (cert) at (2.55,-4.62) {%
    \renewcommand{\arraystretch}{1.2}%
    \begin{tabular}{@{}l@{\ \ }l@{\ \ }l@{}}
      $\sigma_1$: & $(A\indep I_X)$ in $G'^{+}$ & \textcolor{failc}{$\times$}\\
      $\sigma_6$: & $(A\indep I_X\given X)$ in $G'^{+}$ & \textcolor{certc}{\checkmark}\\
      $\sigma_2,\dots,\sigma_5$: & unchanged & \textcolor{certc}{\checkmark}\\
      \multicolumn{3}{@{}l@{}}{$\cert(\D')=\{\sigma_2,\dots,\sigma_6\}$}
    \end{tabular}};

  \node[box, anchor=north east] (func) at (17.145,-4.62) {%
    \renewcommand{\arraystretch}{1.45}%
    \begin{tabular}{@{}r@{${}={}$}l@{\quad}l@{}}
      $f_{\D}$ & $\sum_{B,A}\textcolor{failc}{P(A)}\,P(B\given X,A)\sum_E P(E)\,P(Y\given X,B,E)$ & \textcolor{failc}{not certified}\\
      $f_{\D'}$ & $\sum_{B,A}\textcolor{certc}{P(A\given X)}\,P(B\given X,A)\sum_E P(E)\,P(Y\given X,B,E)$ & \textcolor{certc}{valid in $G'$}
    \end{tabular}};
\end{tikzpicture}
\caption{Local repair of $\D_\HR$ (Figure~\ref{fig:dg}) in the target $G'$ that
   reverses $A\to X$. (1) \textsc{Validate} finds that only $\sigma_1$ fails,
   so $F=\{v\}$ with $\tau(v)=P(A\given\doo{X})$; the valid core $K$ contains 12
   of the 17 vertices, all except $v$ and its descendants.
   (2) A $G'$-admissible derivation $\D^\circ$ of $\tau(v)$ from the input
   $P(A,B,X)$ replaces the incoming edge of $v$, with its root identified with
   $v$ and its leaf with the existing input vertex. (3) $P(A)$ no longer
   reaches the root and is deleted. The repaired derivation $\D'$ is
   $G'$-admissible with certificate $\{\sigma_2,\dots,\sigma_6\}$; vertices of
   $K$ keep their formulas, and the descendants of $v$ keep their terms but
   compute new formulas, which changes the functional only in the factor
   $P(A)\mapsto P(A\given X)$.}
\label{fig:repair}
\end{figure}
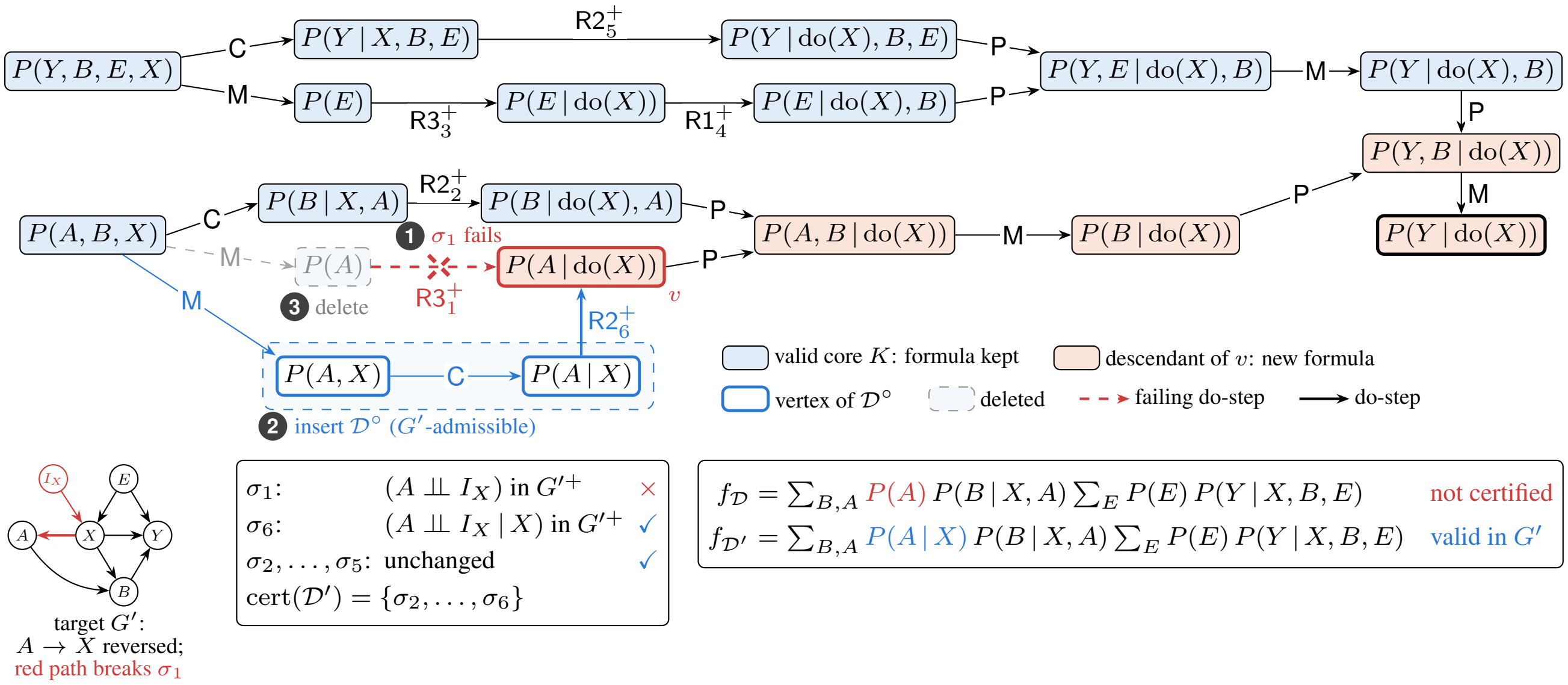
Figure~\ref{fig:repair} illustrates local repair on the running example. Let the target $G'$ reverse the edge $A\to X$ of $G_\HR$. Then $I_X\to X\to A$ is a path in $G'^{+}$ that contains no conditioned vertex, so $\sigma_1$ fails, whereas $\sigma_2,\dots,\sigma_5$ still hold, and \textup{\textsc{Validate}} returns $F=\{v\}$ for the vertex $v$ labeled $P(A\given\doo{X})$. The valid core consists of the 12 vertices of $\D_\HR$ other than $v$ and its descendants, including the entire derivation of $P(Y\given\doo{X},B)$ from the registry. In $G'$, the term $P(A\given\doo{X})$ can instead be derived from the survey $P(A,B,X)$ by marginalizing $B$, conditioning on $X$, and applying $\Rr{2}{+}$, whose side condition $\sigma_6$: $(A\indep I_X\given X)$ in $G'^{+}$ holds. Replacing the incoming edge of $v$ by this derivation $\D^\circ$ leaves $P(A)$ without a path to the root, and deleting it yields a derivation DAG $\D'$ with 18 vertices and certificate $\{\sigma_2,\dots,\sigma_6\}$. Since $\D'$ is $G'$-admissible, Theorem~\ref{thm:validation} shows that its functional $\sum_{B,A}P(A\given X)\,P(B\given X,A)\sum_E P(E)\,P(Y\given X,B,E)$ is valid in $G'$. It differs from~\eqref{eq:hr} only in the factor contributed by $v$: the vertices of the valid core keep their formulas, and only the formulas of $v$ and its four descendants change.
\end{toappendix}

\begin{toappendix}
\section{Experimental Details}
\label{app:experiments}

\subsection{Search and Separation Tests}
The search expands derived terms in the order in which they were derived (first in, first out), as do-search does without its heuristic~\citep{tikka2021dosearch}. Expanding a term applies $\Rr{2}{+}$, $\Rr{2}{-}$, $\Rr{3}{+}$, $\Rr{3}{-}$, $\rM$, $\rC$, and the product with the term as the first and as the second factor, in this order, which is the order of Table~2 of \citet{tikka2021dosearch}; Rule~1 is omitted (Proposition~\ref{prop:rule1}). Each rule is applied for every set $Z$ that fits its pattern~\citep[Table~3]{tikka2021dosearch}, and side conditions are checked in the source diagram. The search stops as soon as the query is derived; if a response variable of the query belongs to no response set of the inputs, the query is reported as not derivable without search~\citep[Theorem~1]{tikka2021dosearch}. The derivation DAG consists of the query and the terms from which it was derived; an intermediate term is derived once and may be reused.

The search and \textup{\textsc{Validate}} decide $(A\indep I_Z\given S)$ in $\aug{H}{B}$ by a reachability procedure similar to Bayes-ball~\citep{shachter1998bayes}: starting from each $z\in Z$, which is entered through the edge $I_z\to z$, it propagates over pairs of a vertex and whether the vertex was entered through an arrowhead, passing non-colliders outside $S$ and colliders in $\An(S)$, and reports a connection if it reaches $A$.

\subsection{Dropping Variables}
We apply Proposition~\ref{prop:drop} at the first marginalization vertex in topological order at which it applies, then \ref{rw:n1}--\ref{rw:n3}, and repeat both until the proposition applies nowhere. m-separation satisfies the \emph{intersection property}~\citep{pearl1988probabilistic}: $(A\indep S_1\given S\cup S_2)$ and $(A\indep S_2\given S\cup S_1)$ together imply $(A\indep S_1\cup S_2\given S)$. The largest possible set $Z_1$ therefore consists of all $z\in Z'$ for which $(A\indep z\given B,C,Z\setminus\{z\})$ holds in $\aug{G'}{B}$, so one test per variable of $Z'$ suffices. Every application removes variables from the response set of the second parent of a product vertex, and normalization never enlarges these sets, so the procedure ends.

\subsection{Random Diagrams}
In setting \textsc{fus}, an input $P(A\given\doo{B},C)$ is drawn by placing each variable in $A$, $B$, $C$, or none with probabilities $0.5$, $0.15$, $0.15$, and $0.2$, conditioned on $A\ne\emptyset$. The query is computed from a random model by truncated factorization, that is, by fixing $X$ in the product of the conditional probabilities of the model and summing out the other variables. These conditional probabilities are drawn from a Dirichlet distribution with all parameters equal to one and shrunk toward uniform so that all probabilities are at least $0.05$. Over all settings with five to ten vertices, the error was at most $2.5\times10^{-15}$ or at least $10^{-10}$, so the threshold of $10^{-12}$ clearly separates valid from invalid functionals. A target that adds a vertex $N$ joins it to two random vertices $a$ and $b$ by edges whose type ($N\to a$, $a\to N$, or $a\leftrightarrow N$) is chosen uniformly, if the result is acyclic.

In setting \textsc{obs}, we decide identifiability with the ID algorithm~\citep{shpitser2006identification}, which is complete for this setting~\citep{huang2006identifiability,shpitser2006identification}.

To find new derivations, we run the search on up to ten targets per instance that are not certified; in \textsc{obs}, only where the query is identifiable.

For each valid target that is missed, we also test whether the derivation returned by the search in the target induces the same functional. Two derivation DAGs are declared to do so if their functionals agree up to $10^{-9}$ on random strictly positive conditional tables for the inputs. These tables are drawn independently and need not be compatible, so the test is stricter than equality on compatible inputs and can only undercount the alternative derivations reported in Table~\ref{tab:random}.

The times in Tables~\ref{tab:random} and~\ref{tab:large} and in Figure~\ref{fig:large}b were measured separately, on 100 new instances for each setting and $n$ with up to 20 random targets each, where all methods are applied to the same targets. Re-identification is timed on up to five targets per instance that are not certified. It runs the ID algorithm in \textsc{obs} and the search in \textsc{fus}, where the ID algorithm does not apply, and its median time is over the targets in which the query is identified; in the others, the times are similar. The time of a random model covers the computation of its inputs, of $f_\D$, and of the query.

All times are wall-clock times of single calls of the Python functions, measured with \texttt{time.perf\_counter} on a four-core cloud machine with four processes, one per core. \textup{\textsc{Validate}} is timed on the normalized derivation. \textup{\textsc{Validate}}, the ID algorithm, and the search use compiled code, whereas the random models and dropping variables are implemented in Python. The times of \textup{\textsc{Validate}} and the ID algorithm include encoding the target, which takes 10--28\,$\mu$s. That of the ID algorithm also includes building the formula, and that of the search includes building the derivation DAG. If \textup{\textsc{Validate}} and the ID algorithm are both implemented in Python, their median times in \textsc{obs} are 0.06--0.13\,ms and 0.10--0.19\,ms.

After dropping variables, recall over the settings of Table~\ref{tab:random} is 99.3\% for added directed edges, 99.3\% for added bidirected edges, and 98.1\% for reversals. Of the 16\,000 targets that add a vertex, 14\,460 are valid, and 14\,426 of these are certified. In targets that are not certified, the query is still identifiable in 57--59\% of the cases in \textsc{obs}; in \textsc{fus}, the search finds a new derivation in 41--42\% of the cases in which it was run.

Figure~\ref{fig:recall} pools the settings of Table~\ref{tab:random} by the number of do-steps in the search derivation. With a single do-step, only one of 38\,872 valid targets is missed after dropping variables; misses concentrate in derivations with three or more do-steps. With four or more, normalization raises recall from 83.4\% to 91.4\%, and dropping variables to 93.3\%.

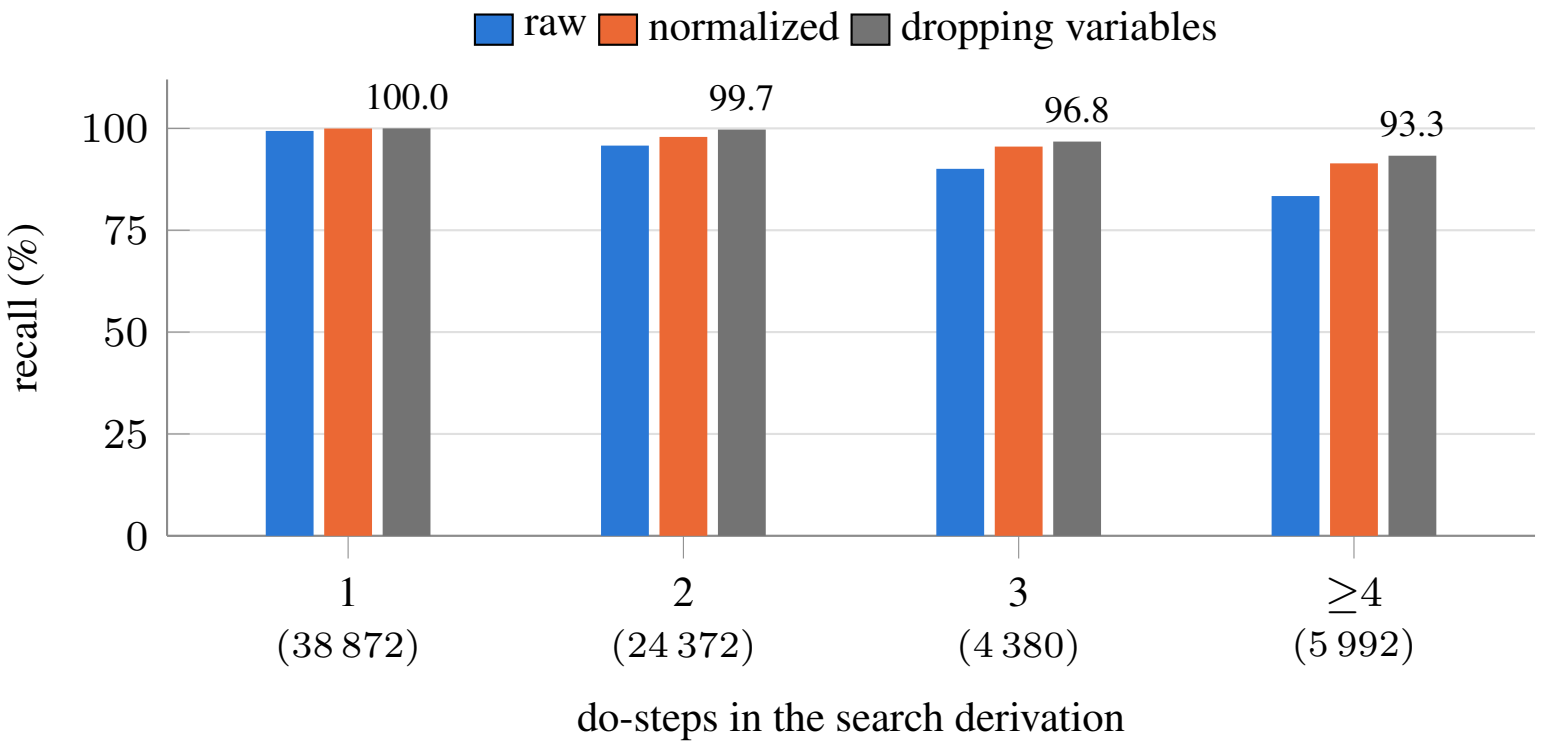
\begin{figure}[t]
\centering
\begin{tikzpicture}
\begin{axis}[
  width=0.62\textwidth, height=4.6cm,
  ybar, bar width=9pt, ymin=0, ymax=112,
  ytick={0,25,50,75,100}, ylabel={recall (\%)}, ylabel style={font=\footnotesize},
  symbolic x coords={1,2,3,4+},
  xtick=data, xticklabels={{1\\\scriptsize $(38\,872)$},{2\\\scriptsize $(24\,372)$},{3\\\scriptsize $(4\,380)$},{${\geq}4$\\\scriptsize $(5\,992)$}},
  xticklabel style={align=center, font=\footnotesize}, yticklabel style={font=\footnotesize},
  xlabel={do-steps in the search derivation}, xlabel style={font=\footnotesize},
  enlarge x limits=0.18,
  ymajorgrids, grid style={black!12}, axis line style={black!45}, tick style={black!45},
  axis x line*=bottom, axis y line*=left,
  legend style={font=\footnotesize, draw=none, legend columns=3, at={(0.5,1.02)}, anchor=south},
  legend image code/.code={\draw[#1] (0cm,-0.1cm) rectangle (0.25cm,0.1cm);},
]
\addplot[fill=rawc, draw=none] coordinates {(1,99.37) (2,95.77) (3,90.07) (4+,83.39)};
\addplot[fill=normc, draw=none] coordinates {(1,99.96) (2,97.90) (3,95.53) (4+,91.41)};
\addplot[fill=black!55, draw=none, nodes near coords, nodes near coords style={font=\scriptsize, text=black}, point meta=explicit symbolic]
  coordinates {(1,100.00)[100.0] (2,99.70)[99.7] (3,96.76)[96.8] (4+,93.29)[93.3]};
\legend{raw, normalized, dropping variables}
\end{axis}
\end{tikzpicture}
\caption{Share of valid targets certified, pooled over the four settings of Table~\ref{tab:random} and grouped by the number of do-steps in the search derivation, with the number of valid targets per group in parentheses. The numbers above the bars give the recall after dropping variables.}
\label{fig:recall}
\end{figure}

\subsection{Several Changed Edges}
For each instance and each number $k\in\{2,3,4\}$, three targets result from random additions of edges and reversals of directed edges and differ from the source by exactly $k$ edges. Table~\ref{tab:several} shows that fewer functionals remain valid as $k$ grows. After dropping variables, recall in \textsc{obs} is as high as with one changed edge (Table~\ref{tab:random}), and in \textsc{fus} it is one to three percentage points lower.

\begin{table}[ht]
\caption{Targets that differ from the source by $k$ added or reversed edges, 6\,000 for each setting and $k$, with $n=5$ and $n=6$ pooled: share of the targets that are valid, and share of the valid targets that are certified after normalization and after dropping variables.}
\label{tab:several}
\centering
\small
\begin{tabular}{@{}lrrrrrr@{}}
\toprule
& \multicolumn{3}{c}{\textsc{obs}} & \multicolumn{3}{c}{\textsc{fus}}\\
\cmidrule(lr){2-4}\cmidrule(l){5-7}
$k$ & valid & normalized & dropping & valid & normalized & dropping\\
\midrule
2 & 52.8\% & 98.6\% & 99.8\% & 50.1\% & 96.4\% & 97.3\%\\
3 & 39.7\% & 98.7\% & 99.9\% & 38.1\% & 94.7\% & 95.5\%\\
4 & 28.6\% & 99.0\% & 100.0\% & 28.7\% & 94.6\% & 95.8\%\\
\bottomrule
\end{tabular}
\end{table}

\subsection{Local Repair}
Whenever the search finds a derivation in a target that is not certified, we also repair $\D$ by Proposition~\ref{prop:repair}: in topological order, we search for a derivation of the term of each failing vertex from the inputs and the terms of the valid core, and pass on to the children if there is none. This succeeds in all 13\,230 cases, in 92\% of them without passing on to children. On average, 35\% of the vertices of $\D$ remain in use and keep their formulas. Repair takes about as long as the search for a new derivation of the query, because both search the same space of terms; its advantage is that these formulas need not be derived or estimated again.

\subsection{Benchmark Derivations}
Table~\ref{tab:bench} covers the four benchmark derivations: the back-door derivation of \citet[Fig.~2]{tikka2021dosearch}; the front-door derivation; the running example; and an example of \citet[Fig.~7a]{tikka2021dosearch} that identifies $P(Y_1,Y_2\given\doo{X_1,X_2})$ from three interventional inputs. On all 57 targets, the verdict of \textup{\textsc{Validate}} matches the ground truth: no invalid functional is certified and no valid one is missed. The front-door functional is invalid after every addition or reversal of one edge, whereas the functional with interventional inputs remains valid after 19 of 29 such changes, because its inputs supply much of its causal content directly.

\begin{table}[t]
\caption{Benchmark derivations: number of vertices, do-steps, and inputs; number of targets obtained by adding or reversing one edge of the source; and how many of these targets are certified by \textup{\textsc{Validate}} and how many are valid by ground truth. On all 57 targets, the two verdicts coincide.}
\label{tab:bench}
\centering
\small
\setlength{\tabcolsep}{3.5pt}
\begin{tabular}{@{}lrrrrrr@{}}
\toprule
Derivation & $|\D|$ & do & $|\Pi|$ & targets & certified & valid\\
\midrule
Back-door & 7 & 2 & 1 & 5 & 2 & 2\\
Front-door & 14 & 5 & 1 & 5 & 0 & 0\\
Running example (Fig.~\ref{fig:dg}) & 17 & 5 & 2 & 18 & 4 & 4\\
Interventional inputs & 9 & 3 & 3 & 29 & 19 & 19\\
\bottomrule
\end{tabular}
\end{table}

The example with interventional inputs identifies $P(Y_1,Y_2\given\doo{X_1,X_2})$ from $P(Y_1,Y_2\given\doo{X_1},Z,W,X_2)$, $P(W\given\doo{X_1,X_2})$, and $P(Z\given\doo{X_2})$ as $\sum_{Z,W}P(Y_1,Y_2\given\doo{X_1},Z,W,X_2)\,\allowbreak P(Z\given\doo{X_2})\,\allowbreak P(W\given\doo{X_1,X_2})$.

In the running example, the statements that do not hold in the 14 targets that are not certified are: $\sigma_4$ for $A\to E$, $E\to A$, $A\leftrightarrow E$; $\sigma_5$ for $A\to Y$, $A\leftrightarrow Y$, $B\leftrightarrow Y$, $X\leftrightarrow Y$; $\sigma_2$ and $\sigma_4$ for $E\to B$ and $B\leftrightarrow E$; $\sigma_2$ for $B\leftrightarrow X$ and for reversing $X\to B$; $\sigma_1$ for reversing $A\to X$; $\sigma_3$ for reversing $E\to X$; and $\sigma_2$, $\sigma_4$, $\sigma_5$ for reversing $B\to Y$. Of the pairs of the four bidirected edges that are certified alone, exactly four are certified together: $\{A\leftrightarrow X, E\leftrightarrow X\}$, $\{A\leftrightarrow X, E\leftrightarrow Y\}$, $\{A\leftrightarrow B, E\leftrightarrow X\}$, and $\{A\leftrightarrow B, E\leftrightarrow Y\}$; no triple is. Under each of the other two pairs, $\{A\leftrightarrow B, A\leftrightarrow X\}$ and $\{E\leftrightarrow X, E\leftrightarrow Y\}$, \eqref{eq:hr} differs from the query in random binary models. It is therefore valid neither under these pairs nor under any triple, because every triple contains one of them.

\subsection{Identifiability in Targets That Are Not Certified}
A Jacobian rank test examines, without relying on do-calculus, whether a query $Q$ is identifiable from inputs $\Pi$ in a diagram $H$. We parametrize binary models in $\Mod(H)$ by $\theta$: one parameter $P(u{=}1)$ per unobserved variable $u$ and one parameter $P(v{=}1\given\mathrm{pa})$ per vertex $v$ and value $\mathrm{pa}$ of its parents. At a random $\theta$ with all parameters strictly between zero and one, we compute the Jacobian $J_\Pi$ of all input entries and the Jacobian $J_Q$ of the values of the query by complex-step differentiation, which is exact to machine precision, and compare $\operatorname{rank}(J_\Pi)$ with $\operatorname{rank}[J_\Pi; J_Q]$, using singular values relative to the largest one with threshold $10^{-8}$. In all reported cases the gap between the retained and the discarded singular values spans at least ten orders of magnitude.

For almost every $\theta$, the rank of $J_\Pi$ is constant near $\theta$, so the models that agree with $\theta$ on all inputs form, near $\theta$, a manifold whose tangent space is the kernel of $J_\Pi$. If the rank increases, some direction in this kernel changes the query, so two models in $\Mod(H)$ agree on all inputs but not on $Q$, and $Q$ is not identifiable from $\Pi$ in $H$. If the ranks agree, then for almost every $\theta$, all models near $\theta$ that agree with it on the inputs also agree with it on $Q$. This is consistent with but does not prove identifiability (Definition~\ref{def:ident}).

We apply this test to the running example. For the ten edge additions of Example~\ref{ex:hr2} that are not certified, exhaustive search finds no derivation. The rank test shows a strict increase, and hence non-identifiability, for $A\to Y$, $A\leftrightarrow Y$, $B\leftrightarrow Y$, $X\leftrightarrow Y$ (ranks 18 and 20), and for $E\to B$, $B\leftrightarrow E$, $B\leftrightarrow X$ (ranks 19 and 21). For $A\to E$, $E\to A$, and $A\leftrightarrow E$ the ranks agree (19 and 19); for $A\to E$ and $E\to A$, $J_\Pi$ even has full column rank, so near $\theta$, no two parameter values give the same inputs. For the four reversals that are not certified, the search finds a derivation in the target.

\subsection{Supplementary Code}
All numbers in this paper are produced by the supplementary code, the Python package \texttt{iddag}. Its README lists the script that reproduces each table, figure, and example. Timings depend on the machine; all other numbers are determined by the random seeds.

\end{toappendix}

\begin{toappendix}
\section{Experiments with up to Ten Vertices}
\label{app:large}

We repeat the experiment with random diagrams of Section~\ref{sec:experiments} with $n\in\{7,8,9,10\}$ vertices and 1\,000 instances for each setting and $n$. Diagrams, queries, inputs, targets, the ground truth, and the search are as described there; in particular, the search expands terms in the order in which they were derived. Table~\ref{tab:large} reports the same quantities as Table~\ref{tab:random}, and Figure~\ref{fig:large} shows recall and cost as functions of $n$, together with the settings of Table~\ref{tab:random}.

\begin{table}[ht]
\caption{Random diagrams with seven to ten vertices, 1\,000 instances for each setting and $n$. The columns are those of Table~\ref{tab:random}. No invalid target was certified.}
\label{tab:large}
\centering
\small
\setlength{\tabcolsep}{4pt}
\begin{tabular}{@{}lrrrrrrrrrrr@{}}
\toprule
& & & & & \multicolumn{3}{c}{recall} & & \multicolumn{3}{c}{time per target}\\
\cmidrule(lr){6-8}\cmidrule(l){10-12}
Setting & $|\D|$ & do & $|\Pi|$ & targets / valid & raw & normalized & dropping & missed (alt.) & \textup{\textsc{Validate}} & re-identify & model\\
\midrule
\textsc{obs}, $n=7$ & 6.6 & 1.8 & 1.0 & 41\,477 / 32\,069 & 98.6\% & 98.8\% & 99.8\% & 60 (8) & 19\,$\mu$s & 27\,$\mu$s & 1.8\,ms\\
\textsc{obs}, $n=8$ & 7.0 & 1.9 & 1.0 & 54\,379 / 43\,003 & 98.6\% & 98.8\% & 99.8\% & 91 (32) & 23\,$\mu$s & 33\,$\mu$s & 2.7\,ms\\
\textsc{obs}, $n=9$ & 7.3 & 2.0 & 1.0 & 68\,742 / 55\,553 & 98.7\% & 98.9\% & 99.8\% & 109 (34) & 25\,$\mu$s & 35\,$\mu$s & 3.5\,ms\\
\textsc{obs}, $n=10$ & 7.4 & 2.0 & 1.0 & 84\,274 / 69\,572 & 98.7\% & 99.1\% & 99.8\% & 169 (79) & 30\,$\mu$s & 40\,$\mu$s & 4.9\,ms\\
\textsc{fus}, $n=7$ & 8.8 & 2.8 & 4.1 & 41\,760 / 31\,152 & 94.5\% & 98.0\% & 98.5\% & 457 (130) & 22\,$\mu$s & 8.1\,ms & 3.7\,ms\\
\textsc{fus}, $n=8$ & 10.1 & 3.3 & 4.5 & 54\,354 / 41\,616 & 94.3\% & 97.7\% & 98.2\% & 743 (271) & 26\,$\mu$s & 36\,ms & 5.2\,ms\\
\textsc{fus}, $n=9$ & 10.5 & 3.4 & 4.6 & 69\,158 / 54\,308 & 95.3\% & 98.3\% & 98.7\% & 718 (241) & 32\,$\mu$s & 121\,ms & 8.3\,ms\\
\textsc{fus}, $n=10$ & 10.7 & 3.5 & 4.7 & 84\,406 / 68\,280 & 96.2\% & 98.6\% & 98.9\% & 734 (271) & 36\,$\mu$s & 503\,ms & 11\,ms\\
\bottomrule
\end{tabular}
\end{table}

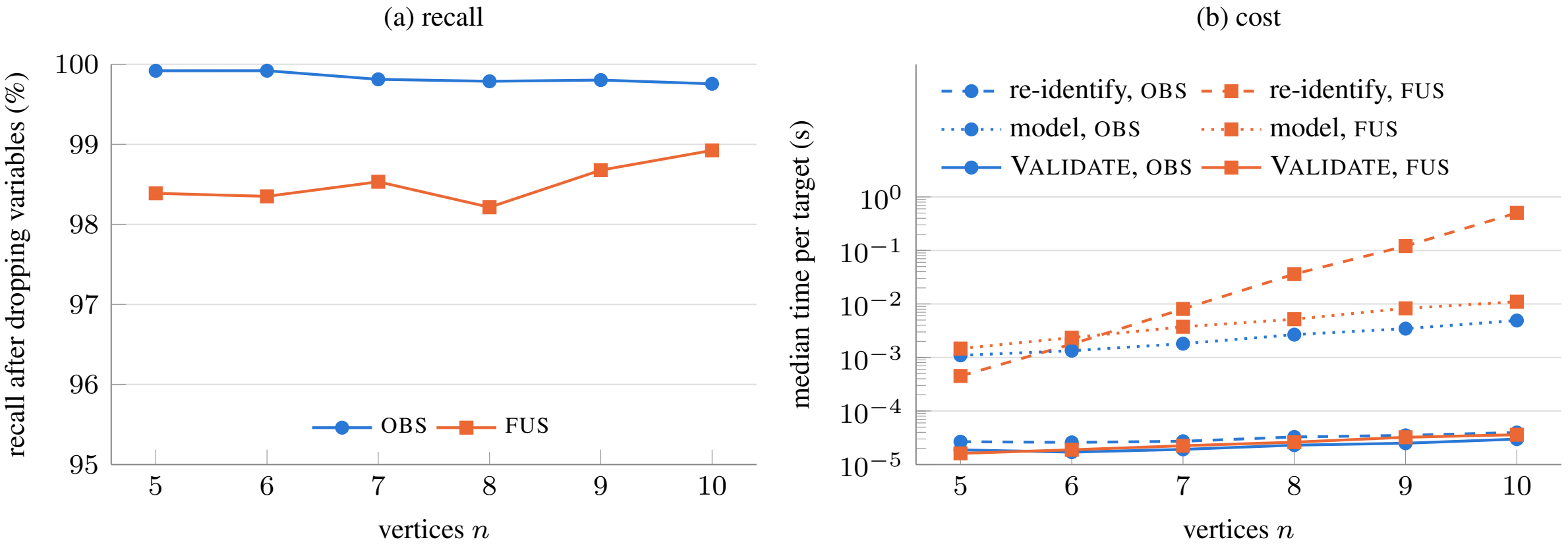
\begin{figure}[ht]
\centering
\begin{tikzpicture}
\begin{axis}[
  name=left, width=0.47\textwidth, height=5.6cm,
  xmin=4.6, xmax=10.4, xtick={5,6,7,8,9,10}, ymin=95, ymax=100, ytick={95,96,97,98,99,100},
  xlabel={vertices $n$}, ylabel={recall after dropping variables (\%)},
  label style={font=\footnotesize}, tick label style={font=\footnotesize},
  ymajorgrids, grid style={black!12}, axis line style={black!45}, tick style={black!45},
  axis x line*=bottom, axis y line*=left,
  legend style={font=\footnotesize, draw=none, at={(0.5,0.03)}, anchor=south, legend columns=2},
  title={(a) recall}, title style={font=\footnotesize},
]
\addplot[rawc, thick, mark=*, mark size=1.6pt] coordinates {(5,99.92) (6,99.9205) (7,99.8129) (8,99.7884) (9,99.8038) (10,99.7571)};
\addplot[normc, thick, mark=square*, mark size=1.6pt] coordinates {(5,98.3884) (6,98.351) (7,98.533) (8,98.2146) (9,98.6779) (10,98.925)};
\legend{\textsc{obs}, \textsc{fus}}
\end{axis}
\begin{axis}[
  at={(left.east)}, anchor=west, xshift=1.6cm,
  width=0.47\textwidth, height=5.6cm, ymode=log,
  xmin=4.6, xmax=10.4, xtick={5,6,7,8,9,10}, ymin=1e-5, ymax=300, ytick={1e-5,1e-4,1e-3,1e-2,1e-1,1},
  xlabel={vertices $n$}, ylabel={median time per target (s)},
  label style={font=\footnotesize}, tick label style={font=\footnotesize},
  ymajorgrids, grid style={black!12}, axis line style={black!45}, tick style={black!45},
  axis x line*=bottom, axis y line*=left,
  legend style={font=\footnotesize, draw=none, at={(0.02,1.0)}, anchor=north west, legend columns=2, fill=none, cells={anchor=west}},
  title={(b) cost}, title style={font=\footnotesize},
]
\addplot[rawc, thick, dashed, mark=*, mark size=1.6pt, mark options=solid] coordinates {(5,2.6683e-05) (6,2.5889e-05) (7,2.71775e-05) (8,3.2734e-05) (9,3.50245e-05) (10,3.9632e-05)};
\addplot[normc, thick, dashed, mark=square*, mark size=1.6pt, mark options=solid] coordinates {(5,0.000451204) (6,0.0017767) (7,0.00807464) (8,0.0361345) (9,0.120909) (10,0.503185)};
\addplot[rawc, thick, dotted, mark=*, mark size=1.6pt, mark options=solid] coordinates {(5,0.00109558) (6,0.00133822) (7,0.00180884) (8,0.00267267) (9,0.00346117) (10,0.0049057)};
\addplot[normc, thick, dotted, mark=square*, mark size=1.6pt, mark options=solid] coordinates {(5,0.00146664) (6,0.00234912) (7,0.00374834) (8,0.00518998) (9,0.00828172) (10,0.011013)};
\addplot[rawc, thick, mark=*, mark size=1.6pt] coordinates {(5,1.8757e-05) (6,1.7043e-05) (7,1.91875e-05) (8,2.2986e-05) (9,2.49835e-05) (10,2.9811e-05)};
\addplot[normc, thick, mark=square*, mark size=1.6pt] coordinates {(5,1.6144e-05) (6,1.8845e-05) (7,2.24195e-05) (8,2.61495e-05) (9,3.22975e-05) (10,3.6011e-05)};
\legend{{re-identify, \textsc{obs}}, {re-identify, \textsc{fus}}, {model, \textsc{obs}}, {model, \textsc{fus}}, {\textup{\textsc{Validate}}, \textsc{obs}}, {\textup{\textsc{Validate}}, \textsc{fus}}}
\end{axis}
\end{tikzpicture}
\caption{(a) Share of valid targets certified after dropping variables and (b) median time per target of \textup{\textsc{Validate}}, of re-identification (by the ID algorithm in \textsc{obs} and by the search in \textsc{fus}), and of one random model, by number of vertices; panel (b) has a logarithmic scale. Values for $n\le6$ are those of Table~\ref{tab:random}.}
\label{fig:large}
\end{figure}

Across the 498\,550 targets other than deletions, no invalid functional was certified, and all 177\,978 deletions were certified. After dropping variables, 99.8\% of the valid functionals are certified in \textsc{obs} and 98.2--98.9\% in \textsc{fus}, close to the values for five and six vertices. As there, normalization changes little in \textsc{obs}, and in \textsc{fus} it raises recall from 94.3--96.2\% to 97.7--98.6\%. Pooled over the eight settings, recall after dropping variables is 99.3\% for added directed edges, 99.4\% for added bidirected edges, and 98.2\% for reversals. It decreases with the number of do-steps in the search derivation, from 99.99\% with one do-step to 96.7\% with four or more. With two to four changed edges, it is 99.6--99.7\% in \textsc{obs} and 96.5--97.6\% in \textsc{fus}. Of the 32\,000 targets that add a vertex, 29\,810 are valid; 29\,729 of these (99.7\%) and none of the invalid ones are certified.

Of the 3\,081 valid targets that are missed, 1\,066 have another derivation of the same functional that is admissible in the target. In targets that are not certified, 64--68\% of the vertices remain in the valid core on average. In \textsc{obs}, the query is still identifiable in 54--57\% of these targets; in \textsc{fus}, the search finds a new derivation in 38--42\% of those on which it was run.

The median time of \textup{\textsc{Validate}} per target is 19--36\,$\mu$s with seven to ten vertices. In \textsc{obs}, re-identification by the ID algorithm takes 27--40\,$\mu$s and also grows slowly with $n$, but it decides whether $Q$ is identifiable, not whether $f_\D$ is valid. In \textsc{fus}, re-identification requires the search, whose median time grows from 8.1\,ms with seven vertices to 503\,ms with ten, by a factor of about four per additional vertex. This time follows the number of terms that the search derives: in the source, a median of 49\,578 terms with ten vertices, against 335 with five. The space of terms has about $4^n$ elements~\citep{tikka2021dosearch}, so a search that expands terms in the order in which they were derived becomes slow. With ten vertices, re-identification in \textsc{fus} thus takes about 14\,000 times as long as \textup{\textsc{Validate}}, and its result may moreover be a different functional. The median time of one random model with ten vertices is 4.9\,ms in \textsc{obs} and 11\,ms in \textsc{fus}.
\end{toappendix}

\begin{toappendix}
\section{Derivation DAGs from Identification Algorithms}
\label{app:iddag}

Identification algorithms that do not search, such as \ID{}~\citep{shpitser2006identification}, return an identifying formula but no derivation. Their soundness proofs, however, consist of do-calculus and probability steps, which is how \citet{shpitser2006identification} and \citet{huang2006pearl} show that do-calculus is complete for the classical identification problem. This appendix makes that observation constructive for \ID. We give a variant, \IDDAG, that follows the recursion of \ID{} and returns a derivation DAG (Definition~\ref{def:dg}) if \ID{} succeeds and nothing ($\bott$) if \ID{} fails. Each line of \ID{} becomes a fixed pattern of rules from Table~\ref{tab:rules}. Rule~1 is never needed, and no new baseline rules are needed either. Two \emph{derived} rules, c-component decomposition and c-component factorization, abbreviate recurring sequences of steps; Remark~\ref{rem:iddag:ccomp} defines c-components. The main result, Theorem~\ref{thm:iddag:main}, states that the derivation DAG is admissible in the input diagram by construction and that its functional equals the formula returned by \ID{} on every positive input distribution, not only on the models of the diagram. Hence an \ID{} formula can be validated in any target diagram by Algorithm~\ref{alg:validate}, without search. All algorithms of this appendix run in the source diagram $G$, and their recursive calls work in induced subgraphs of $G$; a target diagram $G'$ enters only afterwards, when Algorithm~\ref{alg:validate} checks the certificate of the output. We further give a variant that certifies more targets in our experiments (Section~\ref{app:iddag:lazy}), the analogous translations of \IDC~\citep{shpitser2006conditional} (Section~\ref{app:iddag:idc}) and of the algorithms gID and c-gID of \citet{kivva2022revisiting,kivva2023conditional}, whose inputs are interventional distributions (Section~\ref{app:iddag:gid}), and experiments on the size of the derivation DAGs (Section~\ref{app:iddag:size}) and on the share of valid targets that they certify (Section~\ref{app:iddag:explore}).

\begin{remark}[Maximal c-components]\label{rem:iddag:ccomp}
A \emph{c-component} is a set of vertices in which any two are connected by a path of bidirected edges within the set~\citep{shpitser2006identification}. It is \emph{maximal} if no larger c-component contains it; the maximal c-components of an ADMG partition its vertices~\citep{tian2002general}. The algorithms and rules of this appendix, in particular c-component decomposition and c-component factorization, use only maximal c-components. For brevity, we therefore write c-component to mean maximal c-component.
\end{remark}

\subsection{Setting and the ID Algorithm}
\label{app:iddag:setting}

As in the main text, all variables have finite domains; Appendix~\ref{app:densities} explains how the results extend to continuous and mixed variables. Throughout, the only input is the observational distribution, $\Pi=(P(V))$, and the query is $Q=P(Y\given\doo{X})$ for disjoint $X,Y\subseteq V$ with $Y\neq\emptyset$. Every positive distribution $h$ on $V$ is the observational distribution of a positive model, for example one whose diagram is a complete DAG, so every such $h$ is compatible. Two functionals for $(\Pi,Q)$ are therefore equal exactly when they agree on every positive distribution on $V$.

We use the following notation. We fix a topological order $\pi$ of $G$; the symbol $\pi$ without a subscript always denotes this order, whereas $\pi_i$ denotes an input. For $S\subseteq V$ and $v\in V$, we write $S^{<v}$, $S^{\le v}$, and $S^{>v}$ for the elements of $S$ that precede $v$, precede or equal $v$, and follow $v$ in $\pi$. For $R\subseteq V$, $G_R$ is the induced subgraph and $\Cc(G_R)$ the set of its c-components, and a set $A\subseteq R$ is \emph{ancestral} in $G_R$ if it contains all of its ancestors in $G_R$. For $B\subseteq V$ and $z\in V\setminus B$, $G_{\overline{B}}$ is obtained from $G$ by removing every edge with an arrowhead at a vertex of $B$, and $G_{\overline{B}\underline{z}}$ by also removing every directed edge out of $z$. Following \citet{tian2002general}, $Q[S]$, with a set in brackets, denotes the term $P(S\given\doo{V\setminus S})$. For a distribution $h$ for a term with response set $A$, we write $h_{\le u}=\sum_{A^{>u}}h$ and $h_{<u}=\sum_{A^{\ge u}}h$, where $A^{\ge u}=A^{>u}\cup(A\cap\{u\})$.

\begin{algorithm}[!ht]
\caption{\ID$(y,x,P,G)$ \citep{shpitser2006identification}}
\label{alg:iddag:id}
\begin{algorithmic}[1]
\STATE \textbf{if} $x=\emptyset$ \textbf{then return} $\sum_{r\setminus y}P(r)$
\STATE \textbf{if} $R\neq\An_{G}(Y)$ \textbf{then return} \ID$(y,\,x\cap\An_{G}(Y),\,\sum_{r\setminus\An_{G}(Y)}P,\,G_{\An_{G}(Y)})$
\STATE $W\gets(R\setminus X)\setminus\An_{G_{\overline{X}}}(Y)$; \textbf{if} $W\neq\emptyset$ \textbf{then return} \ID$(y,\,x\cup w,\,P,\,G)$
\STATE \textbf{if} $\Cc(G_{R\setminus X})=\{S_1,\dots,S_k\}$ with $k\ge2$ \textbf{then return} $\sum_{r\setminus(y\cup x)}\prod_{i}$\ID$(s_i,\,r\setminus s_i,\,P,\,G)$
\STATE let $\Cc(G_{R\setminus X})=\{S\}$; \textbf{if} $\Cc(G)=\{R\}$ \textbf{then} FAIL
\STATE \textbf{if} $S\in\Cc(G)$ \textbf{then return} $\sum_{s\setminus y}\prod_{V_i\in S}P(v_i\given v_\pi^{(i-1)})$
\STATE let $S\subsetneq S'\in\Cc(G)$; \textbf{return} \ID$(y,\,x\cap S',\,\prod_{V_i\in S'}P(V_i\given V_\pi^{(i-1)}\cap S',\,v_\pi^{(i-1)}\setminus S'),\,G_{S'})$
\end{algorithmic}
\end{algorithm}

Algorithm~\ref{alg:iddag:id} restates \ID. As in the original formulation, its argument $G$ denotes the graph of the current recursive call. This graph is the induced subgraph $G_R$ of the source diagram for its vertex set $R\subseteq V$: the first call receives the source diagram, with $R=V$, and lines~2 and~7 pass the smaller induced subgraphs $G_{\An_G(Y)}$ and $G_{S'}$. Outside the algorithms, $G$ always denotes the source diagram, and we write $G_R$ for the graph of a call; $V$ is always the vertex set of the source diagram. Lowercase letters denote values, and $v_\pi^{(i-1)}$ denotes the values of the variables of $R$ that precede $V_i$ in $\pi$. The argument $P$ of a call is a distribution over $R$ that also depends on the fixed values of $J=V\setminus R$. In every model of $G$ it is a distribution for the term $P(R\given\doo{J})=Q[R]$: this is how the proofs of Lemmas~5 and~8 of \citet{shpitser2006identification} use it. \IDDAG{} makes this reading explicit by carrying a vertex labeled $P(R\given\doo{J})$.

The expression returned by \ID{} can have free variables. Line~3 adds $W$ to $x$, after which the returned expression may depend on the values $w$, which the user must then choose. By Lemma~6 of \citet{shpitser2006identification}, the value does not depend on $w$ in the models of $G$, but as a function of an arbitrary positive distribution it can. For example, if $G$ is $W\to X\to Y$, then line~3 adds $W$, line~6 applies, and \ID{} returns $P(y\given x,w)$. We write $\fID$ for the functional that evaluates the expression returned by \ID{} at $h$ with the reference values $w^\circ$ substituted for its free variables. This is the convention of deletion steps (Remark~\ref{rem:reference}).

\subsection{Translating the Lines of ID}
\label{app:iddag:translation}

Lines~1, 2, and~3 of \ID{} translate into one to three rule applications each. Lines~4, 6, and~7 manipulate c-component factors, which we express with two derived rules.

\begin{definition}[Derived rules]\label{def:iddag:derived}
Let $R\subseteq V$ and $J=V\setminus R$.
\begin{enumerate}[label=(\roman*),leftmargin=*,itemsep=1pt,topsep=2pt]
\item \emph{c-component decomposition}. For $S\in\Cc(G_R)$, the step $\CD_S$ has parent $P(R\given\doo{J})$ and child $Q[S]$. It abbreviates the following sequence of steps. For each $v\in S$ in the order $\pi$, derive $P(R^{\le v}\given\doo{J})$ by $\rM$ (removing $R^{>v}$), then $P(v\given\doo{J},R^{<v})$ by $\rC$, then $P(v\given\doo{J\cup(R^{<v}\setminus S)},S^{<v})$ by $\Rr{2}{+}$, then $P(v\given\doo{V\setminus S},S^{<v})$ by $\Rr{3}{+}$ (adding $R^{>v}\setminus S$). Finally, multiply the factors in the order $\pi$ by $\rP$: $P(S^{\le v}\given\doo{V\setminus S})$ is the product of $P(v\given\doo{V\setminus S},S^{<v})$ and $P(S^{<v}\given\doo{V\setminus S})$.
\item \emph{c-component factorization}. For $H\subseteq V$ with $\Cc(G_H)=\{S_1,\dots,S_k\}$, the step $\CF$ has parents $Q[S_1],\dots,Q[S_k]$ and child $Q[H]$. It abbreviates the following sequence of steps. For each $v\in H$ in the order $\pi$, with $v\in S_j$, derive $P(S_j^{\le v}\given\doo{V\setminus S_j})$ by $\rM$, then $P(v\given\doo{V\setminus S_j},S_j^{<v})$ by $\rC$, then $P(v\given\doo{(V\setminus H)\cup(H^{<v}\setminus S_j)},S_j^{<v})$ by $\Rr{3}{-}$ (removing $H^{>v}\setminus S_j$), then $P(v\given\doo{V\setminus H},H^{<v})$ by $\Rr{2}{-}$. Finally, multiply the factors in the order $\pi$ by $\rP$.
\end{enumerate}
Steps whose set $Z$ is empty are omitted, and identical vertices are shared. We call the steps that a derived step abbreviates its \emph{expansion}. The certificate of a derived step is the set of side conditions of its expansion, and its formula and evaluation map are those of its expansion.
\end{definition}

A derivation DAG with derived steps is thus a derivation DAG over Table~\ref{tab:rules} after expansion, and Theorem~\ref{thm:validation} and Algorithm~\ref{alg:validate} apply to it unchanged. The evaluation map of $\CD_S$ is $h\mapsto\prod_{v\in S}h_{\le v}/h_{<v}$, the product of the conditionals $P(v_i\given v_\pi^{(i-1)})$ of the current distribution that lines~6 and~7 of \ID{} compute. The evaluation map of $\CF$ is
\begin{equation}\label{eq:iddag:cf}
(h_1,\dots,h_k)\mapsto\prod_{v\in H}\Big(\frac{(h_{j(v)})_{\le v}}{(h_{j(v)})_{<v}}\Big)\big[Z_v{:=}z_v^\circ\big],
\end{equation}
where $j(v)$ is the index of the c-component that contains $v$, and $Z_v=H^{>v}\setminus S_{j(v)}$ is the set that the $\Rr{3}{-}$ step for $v$ deletes. Lemma~\ref{lem:iddag:causal} shows that~\eqref{eq:iddag:cf} equals $\prod_jh_j$, the product that line~4 of \ID{} computes, for every tuple of distributions that \IDDAG{} passes to $\CF$.

\begin{remark}[Why the c-component rules are derived]\label{rem:iddag:primitive}
A baseline rule with parents $Q[S_1],\dots,Q[S_k]$, child $Q[H]$, and evaluation map $\prod_jh_j$ would also satisfy Lemma~\ref{lem:local}, with the side condition that no bidirected edge joins two different $S_j$~\citep{tian2002general}. That condition is not an m-separation statement in an augmented graph, so adding the rule would require extending Definition~\ref{def:certificate}, Theorem~\ref{thm:validation}, and Algorithm~\ref{alg:validate}. Defining $\CF$ as a derived rule keeps every certificate a set of separation statements and, by Lemma~\ref{lem:iddag:causal}, loses nothing for \ID. The side conditions of its expansion are the steps of the proof of Lemma~4 of \citet{shpitser2006identification}: Rule~2 for the earlier variables of other c-components and Rule~3 for the later ones.
\end{remark}

\begin{table}[t]
\caption{Translation of the lines of \ID{} into rules of Table~\ref{tab:rules}. The current term is $\tau(t)=P(R\given\doo{J})$ with $J=V\setminus R$, $A=\An_{G_R}(Y)$, $W=(R\setminus X)\setminus\An_{(G_R)_{\overline{X}}}(Y)$, and $H=R\setminus X$. ``Rec.'' denotes the recursive call(s). On line~4, $S_1,\dots,S_k$ are the c-components of $G_H$, and $S_j$ is the one that contains $v$. On lines~6 and~7, $S=H$ is the only c-component of $G_H$, and $S'$ is the c-component of $G_R$ that contains $S$. The last column gives the side conditions; Lemmas~\ref{lem:iddag:rule3} and~\ref{lem:iddag:rule2} show that they hold in $G$. Line~2$'$ is the lazy variant of Section~\ref{app:iddag:lazy}.}
\label{tab:iddag:lines}
\centering
\footnotesize
\setlength{\tabcolsep}{3pt}
\renewcommand{\arraystretch}{1.15}
\begin{tabular}{@{}l p{2.75cm} p{2.35cm} p{3.6cm} p{6.6cm}@{}}
\toprule
Line & \raggedright \ID{} operation & \raggedright Justification in \citet{shpitser2006identification} & \raggedright \IDDAG{} steps & \raggedright Side conditions (in $\aug{G}{B}$ for the stated $B$) \tabularnewline
\midrule
1 & \raggedright $\sum_{v\setminus y}P$ & \raggedright marginalization (Thm.~5) & \raggedright $\rM$ & \raggedright none \tabularnewline
2 & \raggedright restrict to $A$ & \raggedright Lemma~5 (Rule~3) & \raggedright $\rM$; $\Rr{3}{+}$ on $R\setminus A$; rec.; $\Rr{3}{-}$ on $(R\setminus A)\setminus X$ & \raggedright $(A\indep I_{R\setminus A}\given J)$, $B=J$;\quad $(Y\indep I_{(R\setminus A)\setminus X}\given X,J)$, $B=X\cup J$ \tabularnewline
2$'$ & \raggedright restrict to $A$ & \raggedright Lemma~5 (Rule~3) & \raggedright $\rM$; rec.; $\Rr{3}{+}$ on $X\setminus A$ & \raggedright $(Y\indep I_{X\setminus A}\given X\cap A,J)$, $B=(X\cap A)\cup J$ \tabularnewline
3 & \raggedright add $W$ to $x$ & \raggedright Lemma~6 (Rule~3) & \raggedright rec.; $\Rr{3}{-}$ on $W$ & \raggedright $(Y\indep I_W\given X,J)$, $B=X\cup J$ \tabularnewline
4 & \raggedright $\sum_{v\setminus(y\cup x)}\prod_i Q[S_i]$ & \raggedright Lemma~4 (Rules~2,~3) & \raggedright rec.\ ($k$ calls); $\CF$; $\rM$ & \raggedright for each $v\in H$: $(v\indep I_{H^{>v}\setminus S_j}\given X,J,H^{<v})$, $B=X\cup J\cup(H^{<v}\setminus S_j)$;\quad $(v\indep I_{H^{<v}\setminus S_j}\given X,J,H^{<v})$, $B=X\cup J$ \tabularnewline
5 & \raggedright FAIL & \raggedright not identifiable (completeness of \ID{}) & \raggedright return $\bott$ & \raggedright -- \tabularnewline
6 & \raggedright $\sum_{s\setminus y}\prod_{V_i\in S}$ $P(v_i\given v_\pi^{(i-1)})$ & \raggedright Lemma~7 (Rules~2,~3) & \raggedright $\CD_S$; $\rM$ & \raggedright for each $v\in S$: $(v\indep I_{R^{<v}\setminus S}\given J,R^{<v})$, $B=J$;\quad $(v\indep I_{R^{>v}\setminus S}\given J,R^{<v})$, $B=J\cup(R^{<v}\setminus S)$ \tabularnewline
7 & \raggedright recurse on $S'$ with $Q[S']$ & \raggedright Lemma~8 (Rules~2,~3) & \raggedright $\CD_{S'}$; rec. & \raggedright as line~6 with $S'$ in place of $S$ \tabularnewline
\bottomrule
\end{tabular}
\end{table}

Table~\ref{tab:iddag:lines} lists the translation of every line. The justifications are the lemmas by which the proof of Theorem~7 of \citet{shpitser2006identification} translates lines~2, 3, 4, 6, and~7 into do-calculus. As in the proof of their Lemma~5, line~2 becomes a pair of Rule~3 steps, intervening on the non-ancestors on entry and removing the intervention on exit; the lazy variant of Section~\ref{app:iddag:lazy} needs at most one Rule~3 step. On lines~6 and~7, $\CD$ needs Rule~3 in addition to Rule~2 to add the later variables to the intervention set, because the product rule $\rP$ multiplies only terms with equal intervention sets.

\subsection{The Algorithm}
\label{app:iddag:alg}

In Algorithm~\ref{alg:iddag:iddag}, $\mathsf{r}(u;Z)$ adds to the derivation DAG under construction a vertex with rule $\mathsf{r}$, parent $u$, and child term determined by $Z$ (Table~\ref{tab:rules}) and returns it; if $Z=\emptyset$, it returns $u$. $\CD$ and $\CF$ add their expansions (Definition~\ref{def:iddag:derived}). As in Algorithm~\ref{alg:iddag:id}, $G$ denotes the graph of the current call. The algorithm is called as \IDDAG$(Y,X,\ell,G)$ with the source diagram $G$, where $\ell$ is the leaf labeled $P(V)$; if the call returns a vertex $r$, the output is the subgraph induced by $r$ and its ancestors, and otherwise the output is $\bott$.

\begin{algorithm}[!ht]
\caption{\IDDAG$(Y,X,t,G)$}
\label{alg:iddag:iddag}
\begin{algorithmic}[1]
\STATE \COMMENT{$\tau(t)=P(R\given\doo{J})$ with $R$ the vertex set of $G$ and $J=V\setminus R$; returns a vertex labeled $P(Y\given\doo{X\cup J})$ or $\bott$}
\IF{$X=\emptyset$}
  \RETURN $\rM(t;\,R\setminus Y)$
\ENDIF
\STATE $A\gets\An_{G}(Y)$
\IF{$A\neq R$}
  \STATE $r\gets$ \IDDAG$(Y,\,X\cap A,\,\Rr{3}{+}(\rM(t;R\setminus A);\,R\setminus A),\,G_A)$
  \RETURN $\Rr{3}{-}(r;\,(R\setminus A)\setminus X)$ \COMMENT{lazy: see line 2$'$ in the text}
\ENDIF
\STATE $W\gets(R\setminus X)\setminus\An_{G_{\overline{X}}}(Y)$
\IF{$W\neq\emptyset$}
  \RETURN $\Rr{3}{-}(\IDDAG(Y,\,X\cup W,\,t,\,G);\,W)$
\ENDIF
\STATE $H\gets R\setminus X$
\IF{$\Cc(G_H)=\{S_1,\dots,S_k\}$ with $k\ge2$}
  \STATE $q_i\gets$ \IDDAG$(S_i,\,R\setminus S_i,\,t,\,G)$ for $i=1,\dots,k$
  \RETURN $\rM(\CF(q_1,\dots,q_k);\,H\setminus Y)$
\ENDIF
\STATE let $\Cc(G_H)=\{S\}$
\IF{$\Cc(G)=\{R\}$}
  \RETURN $\bott$
\ENDIF
\IF{$S\in\Cc(G)$}
  \RETURN $\rM(\CD_S(t);\,S\setminus Y)$
\ENDIF
\STATE let $S'\in\Cc(G)$ with $S\subsetneq S'$
\RETURN \IDDAG$(Y,\,X\cap S',\,\CD_{S'}(t),\,G_{S'})$
\end{algorithmic}
\end{algorithm}

A $\bott$ returned by a recursive call is passed on unchanged. The returned vertices carry the required terms. On line~2, the recursive call returns $P(Y\given\doo{(X\cap A)\cup J\cup(R\setminus A)})$, whose intervention set is $X\cup J\cup((R\setminus A)\setminus X)$. On line~7, $R\setminus S'\subseteq X$, because $R\setminus X=S\subseteq S'$, so the call returns $P(Y\given\doo{X\cup J})$.

\subsection{Correctness}
\label{app:iddag:correctness}

Two lemmas establish the side conditions of Table~\ref{tab:iddag:lines}. In $\aug{G}{B}$, the vertices of $B$ have no parents and no incident bidirected edges, so $\An(B\cup C)=B\cup\An_{G_{\overline{B}}}(C)$ for every $C\subseteq V$, and no vertex of $B$ is a collider on any path.

\begin{lemma}[Rule~3 for non-ancestors]\label{lem:iddag:rule3}
Let $B\subseteq V$, and let $A,C,Z\subseteq V\setminus B$ be pairwise disjoint with $A\neq\emptyset$. If no vertex of $Z$ is an ancestor of $A\cup C$ in $G_{\overline{B}}$, then $(A\indep I_Z\given B\cup C)$ holds in $\aug{G}{B}$.
\end{lemma}
\begin{proof}
Let $p$ be a path from $I_z$, $z\in Z$, to $A$ in $\aug{G}{B}$, and let $T=B\cup C$. The path begins with $I_z\to z$, and $z\notin T$. If the second edge of $p$ has an arrowhead at $z$, then $z$ is a collider with $z\notin\An(T)$, so $p$ is blocked. Otherwise, follow $p$ from $z$ along edges directed away from $z$, $z\to w_1\to\dots\to w_m$, as long as they last. Every $w_i$ is a descendant of $z$ in $G_{\overline{B}}$, so it is neither in $\An(A\cup C)$ nor in $B$; in particular, $p$ does not end on this segment. Hence the next edge has an arrowhead at $w_m$, so $w_m$ is a collider with $w_m\notin\An(T)$, and $p$ is blocked.
\end{proof}

\begin{lemma}[Rule~2 within c-components]\label{lem:iddag:rule2}
Let $B\subseteq V$, $H=V\setminus B$, $v\in H$, let $S$ be the c-component of $G_H$ that contains $v$, and let $Z=H^{<v}\setminus S$. Then $(v\indep I_Z\given B\cup H^{<v})$ holds in $\aug{G}{B}$.
\end{lemma}
\begin{proof}
Let $T=B\cup H^{<v}$; then $\An(T)\subseteq B\cup V^{<v}$. Suppose that $p=(I_z,w_0,w_1,\dots,w_m)$, with $w_0=z\in Z$ and $w_m=v$, is m-connecting given $T$. We show by induction that, for $k<m$, $w_k\in H^{<v}$ is a collider on $p$ and the edge between $w_k$ and $w_{k+1}$ is bidirected. For $k=0$, $z\in T$, so $z$ is a collider. Let $w_k\in H^{<v}$ be a collider. If the edge is $w_k\leftarrow w_{k+1}$, then $w_{k+1}$ precedes $w_k$ and hence $v$, so $w_{k+1}\in T$ and $w_{k+1}\neq v$, and $w_{k+1}$ is a non-collider because the edge has a tail at $w_{k+1}$; then $p$ is blocked. Hence $w_k\leftrightarrow w_{k+1}$, and $w_{k+1}\in H$, because no bidirected edge meets $B$. If $w_{k+1}=v$, we are done. If $w_{k+1}\in H^{<v}\subseteq T$, it has an arrowhead from $w_k$ and must be a collider, which continues the induction. Otherwise, $w_{k+1}$ follows $v$, so $w_{k+1}\notin\An(T)$ and $w_{k+1}$ is a non-collider; the next edge is $w_{k+1}\to w_{k+2}$. The rest of $p$ cannot be a directed path to $v$, since $v$ precedes $w_{k+1}$, so it contains a collider that is a descendant of $w_{k+1}$. This collider follows $v$ and is not in $B$, so it is not in $\An(T)$, and $p$ is blocked. Hence $z\leftrightarrow w_1\leftrightarrow\dots\leftrightarrow v$ is a bidirected path in $G_H$, so $z\in S$, which contradicts $z\in Z$.
\end{proof}

The functional statement needs a property of the distributions that \IDDAG{} computes. A distribution $h$ for a term $P(A\given\doo{B})$ is \emph{$\pi$-causal} if, for every $u\in V$, $h_{\le u}$ does not depend on the variables in $B^{>u}$. Equivalently, earlier response variables do not depend on later intervention variables.

\begin{lemma}[$\pi$-causality]\label{lem:iddag:causal}
For every positive distribution $h$ on $V$, every call of \IDDAG{} receives a $\pi$-causal distribution $\sem{t}_h$ and, unless it returns $\bott$, returns a vertex with a $\pi$-causal distribution. On line~4, every $\Rr{3}{-}$ step of $\CF$ deletes variables on which its parent distribution does not depend, and the distribution computed by $\CF$ equals $\prod_j\sem{q_j}_h$.
\end{lemma}
\begin{proof}
We use three facts. (a) $\pi$-causality is preserved by marginalizing response variables, since $\sum_{(A\setminus Z)^{>u}}\sum_Z g=\sum_{Z^{\le u}}g_{\le u}$, and also by \emph{constant extension}, that is, by reading a distribution as constant in additional variables, and by substituting reference values for intervention variables. (b) If $c_v$, for $v$ in a set $S$, are distributions for $P(v\given\cdot)$ that depend only on variables that precede or equal $v$, then $g=\prod_{v\in S}c_v$ satisfies $g_{\le u}=\prod_{v\in S^{\le u}}c_v$. To see this, sum out the factors in reverse order: the last element of $S$ occurs only in its own factor, which sums to one. In particular, $g$ is $\pi$-causal. (c) A distribution for $P(S\given\cdot)$ sums to one over $S$ (Lemma~\ref{lem:welldefined}).

We argue by induction on the recursion; the leaf $P(V)$ has no intervention variables. Line~1 marginalizes, which preserves $\pi$-causality by (a). On line~2, the distribution passed on is a marginal followed by a constant extension, and the returned distribution has reference values substituted, so (a) applies. Line~3 substitutes reference values, so (a) applies. On lines~6 and~7, the factors of $\CD$ are the conditionals $c_v=\sem{t}_{\le v}/\sem{t}_{<v}$, which depend only on variables that precede or equal $v$ by the induction hypothesis on $t$. By (b), $\CD$ returns a $\pi$-causal distribution, which line~6 marginalizes and line~7 passes to the next call. On line~4, each $q_j$ is $\pi$-causal by induction. Hence $(\sem{q_j})_{\le v}$ and $(\sem{q_j})_{<v}$ do not depend on the variables in $H^{>v}\setminus S_j$, which follow $v$, so the $\Rr{3}{-}$ steps of $\CF$ are \emph{vacuous}, that is, they substitute reference values only for variables on which the distribution does not depend. Every factor in~\eqref{eq:iddag:cf} then depends only on variables that precede or equal $v$. By (b), the result is $\pi$-causal. For fixed $j$, the factors with $v\in S_j$ telescope to $\sem{q_j}/\sum_{S_j}\sem{q_j}=\sem{q_j}$ by (c), so the product equals $\prod_j\sem{q_j}$.
\end{proof}

\begin{theorem}\label{thm:iddag:main}
Let $G$ be an ADMG over $V$, let $X,Y\subseteq V$ be disjoint with $Y\neq\emptyset$, and fix a topological order $\pi$.
\begin{enumerate}[label=(\roman*),leftmargin=*,itemsep=1pt,topsep=2pt]
\item \IDDAG{} returns $\bott$ if and only if \ID{} returns FAIL, and the two algorithms make the same sequence of recursive calls.
\item Otherwise, the output $\D$ is a derivation DAG for $P(Y\given\doo{X})$ from $(P(V))$ that uses only the rules $\rM$, $\rC$, $\rP$, $\Rr{2}{\pm}$, and $\Rr{3}{\pm}$.
\item $\D$ is $G$-admissible.
\item $f_\D=\fID$: for every positive distribution $h$ on $V$, $f_\D(h)=\fID(h)$. In particular, $f_\D$ identifies $P(Y\given\doo{X})$ in $G$, and whenever \textup{\textsc{Validate}}$(\D,G')$ returns \textup{\textsc{valid}}, the formula returned by \ID{} identifies the query in $G'$.
\item $\D$ has $O(|V|^3)$ vertices and is computed in polynomial time.
\end{enumerate}
\end{theorem}
\begin{proof}
(i) The tests on lines~1--7 depend only on $Y$, $X$, and $G_R$, which the two algorithms share.

(ii) By induction on the recursion, a call that receives $t$ with $\tau(t)=P(R\given\doo{J})$ and $J=V\setminus R$ returns a vertex labeled $P(Y\given\doo{X\cup J})$; Section~\ref{app:iddag:alg} gives the terms for lines~2 and~7, and the other lines follow from Definition~\ref{def:iddag:derived}. Every vertex is created by applying its rule to the terms of its parents, so it matches the pattern of Table~\ref{tab:rules}. The only leaf is $P(V)$, and the returned vertex is the unique root of the output and is labeled $P(Y\given\doo{X})$.

(iii) The side conditions are those of Table~\ref{tab:iddag:lines}. Since the vertices of $J$ have no parents in $G_{\overline{J}}$, a directed path in $G_{\overline{B}}$, $B\supseteq J$, that ends in $R$ lies in $G_R$. Line~2, entry: $A$ is ancestral in $G_R$, so Lemma~\ref{lem:iddag:rule3} applies with $B=J$, $Z=R\setminus A$, and $C=\emptyset$. Line~2, exit, and line~3: $(R\setminus A)\setminus X$ and $W$ contain no ancestor of $Y$ in $(G_R)_{\overline{X}}$, so Lemma~\ref{lem:iddag:rule3} applies with $B=X\cup J$. The $\Rr{3}{\pm}$ steps of $\CD$ and $\CF$ act on variables that follow $v$, and these are not ancestors of $\{v\}\cup S^{<v}$, so Lemma~\ref{lem:iddag:rule3} applies. The $\Rr{2}{+}$ steps of $\CD$ are Lemma~\ref{lem:iddag:rule2} with $B=J$ and $H=R$, because $S\in\Cc(G_R)$ (or $S'\in\Cc(G_R)$) is a c-component of $G_H$. The $\Rr{2}{-}$ steps of $\CF$ are Lemma~\ref{lem:iddag:rule2} with $B=X\cup J$ and $H=R\setminus X$.

(iv) By induction on the recursion, the distribution $\sem{t}_h$ that a call receives equals the argument $P$ of the corresponding call of \ID, as a function of the variables in $R\cup J$. This holds at the leaf. On line~2, $\rM$ computes $\sum_{r\setminus\An(Y)}P$ and $\Rr{3}{+}$ extends it as a constant. Line~7 passes $\CD_{S'}$, which computes the product of line~7 of \ID. We compare the returned distributions with the returned expressions. The steps $\rM$, $\rC$, and $\rP$ compute the marginals, conditionals, and products that \ID{} computes on lines~1, 4, and~6 ($\CF$ by Lemma~\ref{lem:iddag:causal}). $\Rr{2}{\pm}$ leaves the distribution unchanged, and $\Rr{3}{+}$ is a constant extension. The $\Rr{3}{-}$ steps of $\CF$ are vacuous by Lemma~\ref{lem:iddag:causal}. The $\Rr{3}{-}$ step at the exit of line~2 is vacuous as well: no step created by a call or by the recursive calls below it sums over a variable of its intervention set $J$ or substitutes a reference value for it, so the distribution returned by the recursive call depends on the variables in $R\setminus A$ only through $\sem{t'}_h$, which is constant in them. The $\Rr{3}{-}$ step of line~3 substitutes $w^\circ$ for $W$. Line~3 is never executed below a recursive call of line~4: such a call has $Y=R\setminus X$, which lines~2 and~7 preserve (on line~2, $A\setminus X=Y$; on line~7, $S'\setminus X=Y$), so $W=Y\setminus\An(Y)=\emptyset$. Hence every call above a call that executes line~3 executes line~2, 3, or~7 and passes the expression of \ID{} on unchanged, so substituting $w^\circ$ where line~3 occurs and substituting the reference values for the free variables at the top give the same function, $\fID(h)$. The remaining claims follow from Theorem~\ref{thm:validation}.

(v) Call the first call and the calls reached from it through lines~2, 3, and~7 the main path. Lines~2 and~7 strictly decrease $|R|$. After line~3, the next call has the same $R$ and $\An(Y)$ and an empty $W$, so it executes line~4, 5, 6, or~7. Hence the main path has at most $2|V|+1$ calls, of which at most one executes line~4. A recursive call of line~4 has $Y=R\setminus X$, and $Y$ is a c-component of the graph $G_H$ of its parent, so $G_{R\setminus X}=G_Y$ has a single c-component; both properties are preserved by lines~2 and~7. Hence lines~3 and~4 (with $k\ge2$) never apply below it, and it starts a chain of at most $|V|+1$ calls. There are at most $|V|$ such chains, so there are $O(|V|^2)$ calls. Each call creates $O(|R|)$ vertices: $\CD$ and $\CF$ create at most five per variable, and the other lines at most three. Every step needs only set operations and ancestor and c-component computations.
\end{proof}

\subsection{A Lazy Variant}
\label{app:iddag:lazy}

The two Rule~3 steps of line~2 only adjust intervention sets: they make the current term $P(R\given\doo{V\setminus R})$ again, and they state that no vertex outside $\An(Y)$ is an ancestor of $\An(Y)$. The \emph{lazy} variant instead passes on the marginal that line~2 of \ID{} computes without changing its intervention set, and replaces line~2 by
\begin{quote}
2$'$: if $A\neq R$, then $r\gets$ \IDDAG$(Y,X\cap A,\rM(t;R\setminus A),G_A)$; return $\Rr{3}{+}(r;X\setminus A)$.
\end{quote}
The current term is then $P(R\given\doo{J})$ with $J\subseteq V\setminus R$, and the variables in $L=V\setminus(R\cup J)$ have been marginalized by enclosing calls; the derived rules are used with $R\cup J$ in place of $V$.

\begin{lemma}[Marginalized vertices]\label{lem:iddag:latent}
Let $B,L\subseteq V$ be disjoint, and suppose that no vertex of $L$ is an ancestor of a vertex of $V\setminus L$ in $G_{\overline{B}}$. If $(X'\indep Y'\given S)$ holds in $\aug{(G_{V\setminus L})}{B}$, for disjoint $X',Y'\subseteq(V\setminus L)\cup I_{V\setminus L}$ and $S\subseteq V\setminus L$, then it holds in $\aug{G}{B}$.
\end{lemma}
\begin{proof}
Let $p$ be m-connecting given $S$ in $\aug{G}{B}$. A vertex $l\in L$ on $p$ is not in $\An(S)$, so it is a non-collider and one of its edges on $p$ leaves $l$. Following $p$ in that direction gives a directed path of descendants of $l$, which lie in $L$. This path cannot end at an endpoint of $p$, because intervention vertices have no parents and $V\setminus L$ contains no descendant of $l$, and it cannot end at a collider, because colliders on $p$ are not in $L$. Hence $p$ avoids $L$. Directed paths from its colliders to $S$ avoid $L$ for the same reason, so $p$ is m-connecting given $S$ in $\aug{(G_{V\setminus L})}{B}$.
\end{proof}

\begin{proposition}\label{prop:iddag:lazy}
Theorem~\ref{thm:iddag:main} holds for the lazy variant.
\end{proposition}
\begin{proof}
A vertex marginalized on line~2$'$ is not an ancestor of $A$ in $G_{\overline{J}}$, and this persists as $J$ grows and $R$ shrinks. Since the vertices of $J$ have no parents in $G_{\overline{J}}$, no vertex of $L$ is an ancestor of $R\cup J=V\setminus L$ in $G_{\overline{B}}$ for any $B\supseteq J$. Hence Lemma~\ref{lem:iddag:latent} applies to every side condition, because its intervention set contains $J$. In $G_{R\cup J}$, the side conditions are those of Algorithm~\ref{alg:iddag:iddag} with $R\cup J$ in place of $V$, and they hold by Lemmas~\ref{lem:iddag:rule3} and~\ref{lem:iddag:rule2}. The new statement of line~2$'$, $(Y\indep I_{X\setminus A}\given (X\cap A)\cup J)$ in $\aug{G}{(X\cap A)\cup J}$, holds by Lemma~\ref{lem:iddag:rule3}, because $X\setminus A\subseteq R\setminus A$ contains no ancestor of $Y$. Its $\Rr{3}{+}$ step extends a distribution that does not involve $X\setminus A$, so the functional is unchanged, and the rest of the proof is as before.
\end{proof}

The lazy variant replaces the one or two do-steps of each call that executes line~2 by at most one; on random ADMGs, it has 2.4 instead of 3.4 do-steps on average (Table~\ref{tab:iddag:random}). In the experiment of Section~\ref{app:iddag:explore}, it also certifies more targets.

\subsection{Conditional Effects}
\label{app:iddag:idc}

\IDC~\citep{shpitser2006conditional} identifies $P(Y\given\doo{X},Z)$. Line~1 of \IDC{} moves some $z\in Z$ with $(Y\indep z\given X,Z\setminus\{z\})$ in $G_{\overline{X}\underline{z}}$ from conditioning into the intervention set and recurses. Line~2 returns $P'/\sum_yP'$ with $P'=$ \ID$(y\cup z,x,P,G)$. \IDCDAG{} translates line~1 into the recursive call followed by $\Rr{2}{-}(\cdot\,;\{z\})$, and line~2 into \IDDAG$(Y\cup Z,X,\ell,G)$ followed by $\rC(\cdot\,;Z)$. The side condition of $\Rr{2}{-}$ is the augmented form of the test of line~1.

\begin{lemma}\label{lem:iddag:rule2forms}
Let $X,Y,Z\subseteq V$ be pairwise disjoint and $W\subseteq Z$. If $(Y\indep w\given X\cup(Z\setminus\{w\}))$ holds in $G_{\overline{X}\underline{w}}$ for every $w\in W$, then $(Y\indep I_W\given X\cup Z)$ holds in $\aug{G}{X}$.
\end{lemma}
\begin{proof}
Let $p$ be an m-connecting path from some $I_w$, $w\in W$, to $y\in Y$ given $X\cup Z$ in $\aug{G}{X}$. Every vertex of $W$ on $p$ is conditioned on, so it is a collider; in particular, the first one has the edge $I_w\to w$. Let $z$ be the vertex of $W$ on $p$ that is closest to $y$, and let $S=X\cup(Z\setminus\{z\})$. The subpath $p'$ of $p$ from $z$ to $y$ starts with an edge into $z$ and uses no edge out of $z$, so it lies in $G_{\overline{X}\underline{z}}$. Its non-colliders are not in $S$, and its colliders are in $\An_{G_{\overline{X}}}(S\cup\{z\})$. Call a collider \emph{bad} if it is not in $\An_{G_{\overline{X}\underline{z}}}(S)$; if there is none, $p'$ is m-connecting given $S$ in $G_{\overline{X}\underline{z}}$, a contradiction. Otherwise, let $c$ be the bad collider closest to $y$. A shortest directed path $d$ from $c$ to $S\cup\{z\}$ in $G_{\overline{X}}$ must end at $z$ without meeting $S$, since otherwise $c$ would not be bad, and $d$ lies in $G_{\overline{X}\underline{z}}$. Let $q$ be the vertex of $d$ that is closest to $y$ on $p'$; then $q$ is $c$ or lies between $c$ and $y$. The path that follows $d$ backwards from $z$ to $q$ and then $p'$ from $q$ to $y$ is m-connecting given $S$ in $G_{\overline{X}\underline{z}}$. Its vertices from $d$, including $q$, are non-colliders outside $S$, and its colliders lie after $c$ and are not bad. This contradicts the hypothesis for $z$.
\end{proof}

\begin{proposition}\label{prop:iddag:idc}
\IDCDAG{} returns $\bott$ if and only if \IDC{} fails. Otherwise, it returns a $G$-admissible derivation DAG for $P(Y\given\doo{X},Z)$ from $(P(V))$, without Rule~1, whose functional equals the formula returned by \IDC{} with reference values substituted for its free variables.
\end{proposition}
\begin{proof}
Lemma~\ref{lem:iddag:rule2forms} with $W=\{z\}$ gives the side conditions of the $\Rr{2}{-}$ steps, each in the graph with the intervention set of its child, which is the graph of the test at that step. Theorem~\ref{thm:iddag:main} covers the call of \IDDAG. The evaluation map of $\rC$ is $h/\sum_Y h$, which is $P'/\sum_yP'$, and $\Rr{2}{-}$ is the identity.
\end{proof}

\subsection{Interventional Inputs: gID and c-gID}
\label{app:iddag:gid}

The general identifiability problem (gID) of \citet{lee2019general}, revisited by \citet{kivva2022revisiting} under positivity, replaces $P(V)$ by a collection of interventional distributions. Conditional generalized identifiability (c-gID) is the same problem for conditional queries~\citep{kivva2023conditional}. We use gID and c-gID also as the names of the algorithms that solve these problems. Following \citet{kivva2022revisiting}, the inputs are $\Pi=(Q[A_0],\dots,Q[A_m])$ for sets $A_i\subseteq V$, where $Q[A_i]=P(A_i\given\doo{V\setminus A_i})$; the observational distribution is $Q[V]$. Each input is a term with intervention set $V\setminus A_i$ and empty conditioning set, so derivation DAGs apply unchanged, and positivity is built into $\Mod(G)$. Algorithm~\ref{alg:iddag:gid} restates gID (Algorithms~1 and~2 of \citet{kivva2022revisiting}) together with the formula that its soundness proof uses: Propositions~3 and~4 of \citet{kivva2022revisiting} reduce the query to the factors $Q[S_j]$, and Tian's identification of $Q[S_j]$ from a single input $Q[A]$ computes each factor (we write $T$ for the variable that ID\_Single calls $Y$). The c-gID algorithm (Algorithm~1 of \citet{kivva2023conditional}) answers $P(Y\given\doo{X},Z)$. Its subroutine MaxBI computes a set $W\subseteq Z$ of variables that can be moved from conditioning into the intervention set, $P(Y\given\doo{X},Z)=P(Y\given\doo{X\cup W},Z\setminus W)$; Theorem~2 of \citet{kivva2023conditional}, which is due to \citet{shpitser2006conditional}, states that a unique maximal such set exists. We select $z\in Z$ by the Rule~2 test of \IDC, $(Y\indep z\given X,Z\setminus\{z\})$ in $G_{\overline{X}\underline{z}}$; Remark~\ref{rem:iddag:maxbi} compares it with the test as printed in Algorithm~1. c-gID then returns $P'/\sum_yP'$ with $P'=P(Y,Z\setminus W\given\doo{X\cup W})$ computed by gID (Equation~6 and Theorem~3 of \citet{kivva2023conditional}).

\begin{algorithm}[!ht]
\caption{gID$(Y,X,\Pi,G)$ \citep{kivva2022revisiting}, with the formula of its soundness proof}
\label{alg:iddag:gid}
\begin{algorithmic}[1]
\STATE $S\gets\An_{G_{V\setminus X}}(Y)$; let $\Cc(G_S)=\{S_1,\dots,S_l\}$
\FOR{$j=1,\dots,l$}
  \STATE let $i$ be the first index with $S_j\subseteq A_i$ for which \textup{\textsc{IDS}}$(S_j,A_i)$ succeeds; if there is none, \textbf{return} FAIL
  \STATE $q_j\gets$ \textup{\textsc{IDS}}$(S_j,A_i)$
\ENDFOR
\RETURN $\sum_{s\setminus y}\prod_jq_j$
\STATE \textbf{function} \textup{\textsc{IDS}}$(S,A)$ \COMMENT{ID\_Single in $G_A$, computing $Q[S]$ from $Q[A]$}
\STATE \quad $T\gets A$; $q\gets Q[A]$
\STATE \quad \textbf{while} $T\neq S$: $A'\gets\An_{G_T}(S)$; let $T'$ be the c-component of $G_{A'}$ that contains $S$
\STATE \quad\quad \textbf{if} $T'=T$ \textbf{then} FAIL
\STATE \quad\quad $q\gets\sum_{t\setminus a'}q$ \COMMENT{now $q=Q[A']$}
\STATE \quad\quad \textbf{if} $T'\neq A'$ \textbf{then} $q\gets\prod_{v\in T'}q_{\le v}/q_{<v}$ \COMMENT{now $q=Q[T']$}
\STATE \quad\quad $T\gets T'$
\STATE \quad \textbf{return} $q$
\end{algorithmic}
\end{algorithm}

\begin{table}[t]
\caption{Translation of gID and c-gID into rules of Table~\ref{tab:rules}. The inputs are $Q[A_0],\dots,Q[A_m]$ with $A_i\subseteq V$. The sets $S_1,\dots,S_l$ are the c-components of $G_S$, where $S=\An_{G_{V\setminus X}}(Y)$, and $q_j=Q[S_j]$ is the result of \textup{\textsc{IDS}}$(S_j,A_i)$, which starts from an input $Q[A_i]$ with $S_j\subseteq A_i$. In \textup{\textsc{IDS}}, the current term is $Q[T]$, where $T=A_i$ at the start; $A'=\An_{G_T}(S_j)$, and $T'$ is the c-component of $G_{A'}$ that contains $S_j$ and replaces $T$ in the next iteration. In the lazy variant, the current term is $P(T\given\doo{J})$ with $J\subseteq V\setminus T$, and $\Rr{3}{\pm}$ steps adjust intervention sets where a term with a larger one is needed. For c-gID, $W\subseteq Z$ is the set that MaxBI computes, and $P'=P(Y,Z\setminus W\given\doo{X\cup W})$ is computed by gID.}
\label{tab:iddag:gid}
\centering
\footnotesize
\setlength{\tabcolsep}{3pt}
\renewcommand{\arraystretch}{1.15}
\begin{tabular}{@{}p{3.4cm} p{3.6cm} p{3.4cm} p{5.9cm}@{}}
\toprule
\raggedright Operation & \raggedright Justification & \raggedright DAG steps & \raggedright Side conditions (in $\aug{G}{B}$ for the stated $B$) \tabularnewline
\midrule
\raggedright input $Q[A_i]$ & \raggedright -- & \raggedright leaf & \raggedright -- \tabularnewline
\raggedright \textup{\textsc{IDS}}: $Q[T]\to Q[A']$ & \raggedright Lemma~1 of \citet{huang2006pearl} (Tian and Pearl) & \raggedright $\rM$ on $T\setminus A'$; $\Rr{3}{+}$ on $T\setminus A'$ (lazy: $\rM$ only) & \raggedright $(A'\indep I_{T\setminus A'}\given V\setminus T)$, $B=V\setminus T$ \tabularnewline
\raggedright \textup{\textsc{IDS}}: $Q[A']\to Q[T']$ & \raggedright Lemma~2 of \citet{huang2006pearl} (Tian and Pearl) & \raggedright $\CD_{T'}$ & \raggedright as line~6 of Table~\ref{tab:iddag:lines} with $R=A'$, $J=V\setminus A'$ \tabularnewline
\raggedright $\prod_jq_j=Q[S]$ & \raggedright Proposition~4 of \citet{kivva2022revisiting} & \raggedright $\CF$ (if $l\ge2$) & \raggedright as line~4 of Table~\ref{tab:iddag:lines} with $H=S$, $X\cup J=V\setminus S$ \tabularnewline
\raggedright $\sum_{s\setminus y}Q[S]=P(Y\given\doo{X})$ & \raggedright Proposition~3 of \citet{kivva2022revisiting} & \raggedright $\rM$ on $S\setminus Y$; $\Rr{3}{-}$ on $(V\setminus S)\setminus X$ & \raggedright $(Y\indep I_{(V\setminus S)\setminus X}\given X)$, $B=X$ \tabularnewline
\raggedright c-gID: MaxBI & \raggedright Theorem~2 of \citet{kivva2023conditional} (Rule~2) & \raggedright $\Rr{2}{-}$ on $W$ & \raggedright $(Y\indep I_W\given X,Z)$, $B=X$ \tabularnewline
\raggedright c-gID: $P'/\sum_yP'$ & \raggedright Eq.~6 of \citet{kivva2023conditional} & \raggedright $\rC$ on $Z\setminus W$ & \raggedright none \tabularnewline
\bottomrule
\end{tabular}
\end{table}

Table~\ref{tab:iddag:gid} gives the translation, and gID-DAG and c-gID-DAG are gID and c-gID with each operation replaced by its steps. As before, the last step that sums over $S\setminus Y$ leaves the formula with free variables, here those of $(V\setminus S)\setminus X$, on which $P(Y\given\doo{X})$ does not depend in the models of $G$; $f_{\mathrm{gID}}$ and $f_{\mathrm{c\text{-}gID}}$ substitute their reference values, as the final $\Rr{3}{-}$ step does.

One property of Theorem~\ref{thm:iddag:main} does not carry over verbatim. With the single input $P(V)$, every distribution that \IDDAG{} computes is $\pi$-causal (Lemma~\ref{lem:iddag:causal}), because $P(V)$ has no intervention variables. An interventional input $Q[A_i]$ is $\pi$-causal for the models of $G$, and more generally for every model whose diagram has $\pi$ as a topological order, but not for every positive model. The $\Rr{3}{-}$ steps of $\CF$ are vacuous only on $\pi$-causal distributions, so the functional of gID-DAG equals that of gID on $\pi$-causal inputs and on the inputs of every model in which the certificate holds, which is what validation needs.

\begin{theorem}\label{thm:iddag:gid}
Let $\Pi=(Q[A_0],\dots,Q[A_m])$, let $X,Y\subseteq V$ be disjoint with $Y\neq\emptyset$, and fix $\pi$.
\begin{enumerate}[label=(\roman*),leftmargin=*,itemsep=1pt,topsep=2pt]
\item gID-DAG returns $\bott$ if and only if gID returns FAIL, and the two make the same choices of inputs and the same \textup{\textsc{IDS}} steps.
\item Otherwise, the output $\D$ is a derivation DAG for $P(Y\given\doo{X})$ from $\Pi$ that uses only $\rM$, $\rC$, $\rP$, $\Rr{2}{\pm}$, and $\Rr{3}{\pm}$, and whose leaves are the inputs chosen by gID.
\item $\D$ is $G$-admissible.
\item $f_\D(h)=f_{\mathrm{gID}}(h)$ for every tuple $h$ of positive $\pi$-causal distributions for the inputs. Moreover, if $\D$ is $G'$-admissible for a target diagram $G'$, then $f_\D$ and $f_{\mathrm{gID}}$ agree on the inputs of every model in $\Mod(G')$; in particular, whenever \textup{\textsc{Validate}}$(\D,G')$ returns \textup{\textsc{valid}}, the formula returned by gID identifies $P(Y\given\doo{X})$ in $G'$.
\item $\D$ has $O(|V|^3)$ vertices and is computed in time polynomial in $|V|$ and $m$.
\end{enumerate}
The same holds for the lazy variant, and, with $P(Y\given\doo{X},Z)$ in place of the query, for c-gID-DAG.
\end{theorem}
\begin{proof}
(i) The set $S$, its c-components, the choice of inputs, and the steps of \textup{\textsc{IDS}} depend only on $G$, $X$, $Y$, and the sets $A_i$.

(ii) In \textup{\textsc{IDS}}, the current term is $Q[T]$: $\rM$ gives $P(A'\given\doo{V\setminus T})$, and $\Rr{3}{+}$ gives $Q[A']$; since $T'\in\Cc(G_{A'})$, $\CD_{T'}$ gives $Q[T']$. $\CF$ with $H=S$ gives $Q[S]$ from the $Q[S_j]$, $\rM$ gives $P(Y\given\doo{V\setminus S})$, and, since $X\subseteq V\setminus S$, $\Rr{3}{-}$ gives $P(Y\given\doo{X})$.

(iii) In \textup{\textsc{IDS}}, a directed path in $G_{\overline{V\setminus T}}$ that ends in $T$ lies in $G_T$, and $A'$ is ancestral in $G_T$, so Lemma~\ref{lem:iddag:rule3} applies with $B=V\setminus T$, $Z=T\setminus A'$, and $C=\emptyset$. The steps of $\CD$ and $\CF$ are covered by the proof of Theorem~\ref{thm:iddag:main}(iii), with $B=V\setminus A'$ and $H=A'$, and with $B=V\setminus S$ and $H=S$. For the final step, a directed path in $G_{\overline{X}}$ from a vertex $w\notin S\cup X$ to $Y$ avoids $X$, whose vertices have no parents in $G_{\overline{X}}$, so it lies in $G_{V\setminus X}$, and $w$ would belong to $S$; hence Lemma~\ref{lem:iddag:rule3} applies with $B=X$.

(iv) $\rM$, constant extension, and $\CD$ preserve $\pi$-causality (facts (a) and (b) in the proof of Lemma~\ref{lem:iddag:causal}), so every $q_j$ is $\pi$-causal when the inputs are, and Lemma~\ref{lem:iddag:causal} shows that the $\Rr{3}{-}$ steps of $\CF$ are vacuous and that $\CF$ computes $\prod_jq_j$. Every other step computes what Algorithm~\ref{alg:iddag:gid} computes: $\sum_{t\setminus a'}q$ followed by a constant extension, Tian's product of conditionals, $\sum_{s\setminus y}$, and substitution of reference values for the free variables. For the second claim, let $M\in\Mod(G')$ and let $h$ be its inputs. By the proof of Theorem~\ref{thm:validation}, $\sem{v}_h=\tau(v)^M$ at every vertex $v$. At an $\Rr{3}{-}$ step of $\CF$, the side condition holds in $G'$, so by Rule~3 in $M$, the parent distribution $\tau(u)^M$ does not depend on the deleted variables. The step is therefore vacuous, $\CF$ computes $\prod_j\sem{q_j}_h$, and $f_\D(h)=f_{\mathrm{gID}}(h)$. Since $f_\D(h)=Q^M$ by Theorem~\ref{thm:validation}, $f_{\mathrm{gID}}$ identifies the query in $G'$.

(v) There are at most $l\le|V|$ factors, each with at most $m+1$ candidate inputs and at most $|V|$ iterations of \textup{\textsc{IDS}} per candidate, and each iteration needs only ancestor and c-component computations. Only the chosen candidate adds vertices, $O(|V|)$ per iteration, so each factor adds $O(|V|^2)$ vertices, and $\CF$ adds $O(|V|)$.

For the lazy variant, Lemma~\ref{lem:iddag:latent} applies as in Proposition~\ref{prop:iddag:lazy}, and the $\Rr{3}{\pm}$ steps that adjust intervention sets act on non-ancestors of the response, so Lemma~\ref{lem:iddag:rule3} applies. For c-gID-DAG, Lemma~\ref{lem:iddag:rule2forms}, applied to the MaxBI tests (in either form, by Remark~\ref{rem:iddag:maxbi}), gives the side condition $(Y\indep I_W\given X\cup Z)$ in $\aug{G}{X}$ of the $\Rr{2}{-}$ step, whose parent is $P(Y\given\doo{X\cup W},Z\setminus W)$ and whose child is $P(Y\given\doo{X},Z)$. The evaluation map of $\rC$ is Equation~6 of \citet{kivva2023conditional}, and $\Rr{2}{-}$ is the identity.
\end{proof}

\begin{remark}[The MaxBI test]\label{rem:iddag:maxbi}
Algorithm~1 of \citet{kivva2023conditional} states the test of MaxBI as $(Y\indep z\given X,Z\setminus\{z\})$ in $G_{\overline{X},\underline{Z\setminus\{z\}}}$, which removes the arrows out of the \emph{other} variables of $Z$. Removing arrows out of conditioned vertices does not change m-separation: on an m-connecting path, a conditioned vertex is a collider, so no edge of the path leaves it, and a shortest directed path from a collider to the conditioning set leaves no conditioned vertex. The printed test is therefore the test $(Y\indep z\given X,Z\setminus\{z\})$ in $G_{\overline{X}}$. It implies the Rule~2 test in $G_{\overline{X}\underline{z}}$, a subgraph, so Lemma~\ref{lem:iddag:rule2forms} and Theorem~\ref{thm:iddag:gid} cover c-gID-DAG with either test. The printed test can, however, select a smaller set than the maximal set of Theorem~2 of \citet{kivva2023conditional}, on which their Theorem~3 relies. Let $G$ have edges $X\to Z$, $X\leftrightarrow Z$, and $Z\to Y$, and let the only input be $P(V)$. The Rule~2 test moves $Z$, and gID identifies $P(Y\given\doo{X,Z})=P(Y\given X,Z)$, as \IDC{} does. The printed test keeps $Z$, because of the edge $Z\to Y$, and $P(Y,Z\given\doo{X})$ is not identifiable because of the \emph{bow} between $X$ and $Z$, that is, the pair of edges $X\to Z$ and $X\leftrightarrow Z$, so c-gID returns FAIL. With the printed test, c-gID would thus be incomplete, contrary to Theorem~3 of \citet{kivva2023conditional}. We therefore read the printed subscript as a typo for $\underline{z}$ and use the Rule~2 test, which matches their Theorem~2 and the completeness of \IDC.
\end{remark}

\begin{example}\label{ex:iddag:gid}
Let $G$ have edges $X\to A\to Y$, $X\to B\to Y$, $X\leftrightarrow A$, and $B\leftrightarrow Y$, and let the inputs be $P(X,A,B,Y)$ and $P(A,Y\given\doo{X,B})$. The query $P(Y\given\doo{X})$ is not identifiable from $P(V)$ alone, because $Q[A]=P(A\given\doo{X})$ is not. gID finds $S=\{A,B,Y\}$ with c-components $\{A\}$ and $\{B,Y\}$. It computes $Q[A]$ from the interventional input, by marginalizing $Y$, and $Q[\{B,Y\}]$ from $P(V)$, by c-component decomposition, which gives
\[
P(Y\given\doo{X})=\sum_{A,B}P(A\given\doo{X,B})\,P(B,Y\given X,A).
\]
gID-DAG has 18 vertices and six do-steps, including $(A\indep I_B,I_Y\given X)$ in $\aug{G}{X}$ from $\CF$, which removes the later variables $B$ and $Y$ from the intervention set of $Q[A]$. Its functional is $\sum_AP(A\given\doo{X,B^\circ})\,P(Y\given X,A)$. On $\pi$-causal inputs, in which $P(A\given\doo{X,B})$ does not depend on $B$, the two formulas agree; on the inputs of a model with an edge $B\to A$, they can differ.
\end{example}

\subsection{Example: Front-Door}
\label{app:iddag:example}

\begin{figure}[!ht]
\centering
\begin{tikzpicture}[x=1cm,y=1cm,
  term/.append style={font=\fontsize{8}{9.5}\selectfont},
  dl/.append style={inner sep=0.6pt, font=\scriptsize},
  rl/.append style={font=\scriptsize\sffamily},
  grp/.style={draw=black!25, fill=black!4, rounded corners=3pt, inner sep=5pt},
  gl/.style={font=\scriptsize\itshape, text=black!65, align=center}]
  \def\xA{0}\def\xB{3.7}\def\xC{7.4}
  \node[inp] (v0) at (\xB,0) {$P(X,M,Y)$};
  \node[term] (v1) at (\xA,-1) {$P(X,M)$};
  \node[term] (v2) at (\xA,-2) {$P(X,M\given\doo{Y})$};
  \node[term] (v3) at (\xA,-3) {$P(M\given\doo{Y},X)$};
  \node[term] (v4) at (\xA,-4) {$P(M\given\doo{X,Y})$};
  \node[term] (v5) at (\xB,-1) {$P(X)$};
  \node[term] (v6) at (\xB,-2) {$P(X\given\doo{M})$};
  \node[term] (v7) at (\xC,-1) {$P(Y\given X,M)$};
  \node[term] (v8) at (\xC,-2) {$P(Y\given\doo{M},X)$};
  \node[term] (v9) at (\xC,-3) {$P(X,Y\given\doo{M})$};
  \node[term] (v10) at (\xC,-4) {$P(Y\given\doo{M})$};
  \node[term] (v11) at (\xC,-5) {$P(Y\given\doo{X,M})$};
  \node[term] (v12) at (\xA,-6.2) {$P(M\given\doo{X})$};
  \node[term] (v13) at (\xC,-6.2) {$P(Y\given\doo{X},M)$};
  \node[term] (v14) at (\xB,-7.1) {$P(M,Y\given\doo{X})$};
  \node[qry, font=\fontsize{8}{9.5}\selectfont] (v15) at (\xB,-8.1) {$P(Y\given\doo{X})$};
  \begin{scope}[on background layer]
    \node[grp, fit=(v1)(v2)] (g1) {};
    \node[grp, fit=(v3)(v4)] (g2) {};
    \node[grp, fit=(v5)(v6)(v7)(v8)(v9)] (g3) {};
    \node[grp, fit=(v10)(v11)] (g4) {};
    \node[grp, fit=(v12)(v13)(v14)(v15)] (g5) {};
  \end{scope}
  \node[gl, anchor=east] at (g1.west) {line 2};
  \node[gl, anchor=east] at (g2.west) {line 6\\($\CD_{\{M\}}$)};
  \node[gl, anchor=west] at (g3.east) {line 7\\($\CD_{\{X,Y\}}$)};
  \node[gl, anchor=west] at (g4.east) {line 2};
  \node[gl, anchor=west] at (g5.east) {line 4\\($\CF$, then $\rM$)};
  \draw[->] (v0) -- node[rl]{M} (v1);
  \draw[->] (v0) -- node[rl]{M} (v5);
  \draw[->] (v0) -- node[rl]{C} (v7);
  \draw[->, thick] (v1) -- node[dl, right]{$\Rr{3}{+}_1$} (v2);
  \draw[->] (v2) -- node[rl]{C} (v3);
  \draw[->, thick] (v3) -- node[dl, right]{$\Rr{2}{+}_2$} (v4);
  \draw[->, thick] (v4) -- node[dl, right]{$\Rr{3}{-}_6$} (v12);
  \draw[->, thick] (v5) -- node[dl, right]{$\Rr{3}{+}_3$} (v6);
  \draw[->, thick] (v7) -- node[dl, right]{$\Rr{2}{+}_4$} (v8);
  \draw[->] (v8) -- node[rl]{P} (v9);
  \draw[->] (v6) -- node[rl]{P} (v9);
  \draw[->] (v9) -- node[rl]{M} (v10);
  \draw[->, thick] (v10) -- node[dl, right]{$\Rr{3}{+}_5$} (v11);
  \draw[->, thick] (v11) -- node[dl, right]{$\Rr{2}{-}_7$} (v13);
  \draw[->] (v12) -- node[rl]{P} (v14);
  \draw[->] (v13) -- node[rl]{P} (v14);
  \draw[->] (v14) -- node[rl]{M} (v15);
\end{tikzpicture}
\caption{The derivation DAG returned by \IDDAG{} for $P(Y\given\doo{X})$ in the front-door diagram $X\to M\to Y$, $X\leftrightarrow Y$, with $\pi=(X,M,Y)$. Boxes group the vertices by the line of \ID{} that creates them; the left column derives $Q[M]$ (call \ID$(M,\{X,Y\})$), and the middle and right columns derive $Q[Y]$ (call \ID$(Y,\{X,M\})$). Thick edges are do-steps, and the subscripts refer to the certificate: $\sigma_1$: $(M,X\indep I_Y)$ in $G^+$; $\sigma_2$: $(M\indep I_X\given X,Y)$ in $\aug{G}{Y}$; $\sigma_3$: $(X\indep I_M)$ in $G^+$; $\sigma_4$: $(Y\indep I_M\given M,X)$ in $G^+$; $\sigma_5$: $(Y\indep I_X\given M)$ in $\aug{G}{M}$; $\sigma_6$: $(M\indep I_Y\given X)$ in $\aug{G}{X}$; $\sigma_7$: $(Y\indep I_M\given M,X)$ in $\aug{G}{X}$. The induced functional is the front-door formula $\sum_M P(M\given X)\sum_{X'}P(X')P(Y\given X',M)$, which is also the output of \ID.}
\label{fig:iddag:frontdoor}
\end{figure}
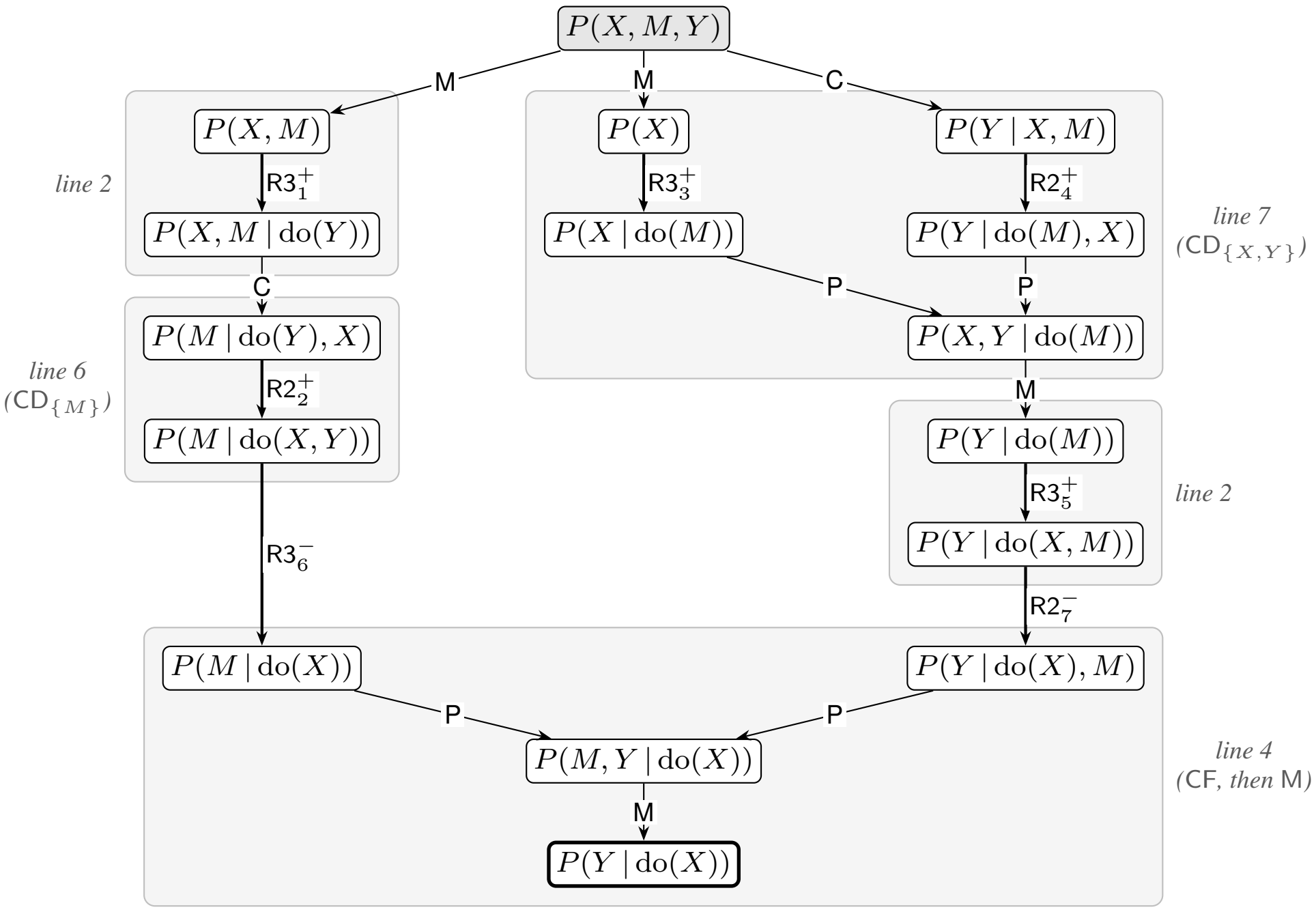

For the front-door diagram, \ID{} executes line~4 with $S_1=\{M\}$ and $S_2=\{Y\}$. The recursive call for $Q[M]$ executes lines~2 and~6. The recursive call for $Q[Y]$ executes line~7 with $S'=\{X,Y\}$, then line~2, which removes $X$ because $X$ is not an ancestor of $Y$ in $G_{\{X,Y\}}$, then line~1. Figure~\ref{fig:iddag:frontdoor} shows the resulting derivation DAG, with 16 vertices and 7 do-steps. The lazy variant has the same size. It replaces $\sigma_1$ and $\sigma_2$, which come from line~2 and $\CD_{\{M\}}$ of the recursive call for $Q[M]$, by $(M\indep I_X\given X)$ in $G^+$ and $(M\indep I_Y\given X)$ in $\aug{G}{X}$. For comparison, the front-door derivation in Table~\ref{tab:bench} has 14 vertices and 5 do-steps.

\subsection{Example: gID with Two Interventional Inputs}
\label{app:iddag:example2}

\begin{figure}[!ht]
\centering
\begin{tikzpicture}[x=1cm,y=1cm,
  term/.append style={font=\fontsize{8}{9.5}\selectfont},
  dl/.append style={inner sep=0.6pt, font=\scriptsize},
  rl/.append style={font=\scriptsize\sffamily},
  grp/.style={draw=black!25, fill=black!4, rounded corners=3pt, inner sep=5pt},
  gl/.style={font=\scriptsize\itshape, text=black!65, align=center}]
  \def\xL{0}\def\xM{4.2}\def\xR{8.4}
  \node[inp] (v0) at (\xL,0) {$P(A,Y\given\doo{X,C})$};
  \node[inp] (v3) at (\xM,0) {$P(C,Y\given\doo{X,A})$};
  \node[inp] (v6) at (\xR,0) {$P(X,A,C,Y)$};
  \node[term] (v1) at (\xL,-1.05) {$P(A\given\doo{X,C})$};
  \node[term] (v2) at (\xL,-2.05) {$P(A\given\doo{X,C,Y})$};
  \node[term] (v4) at (\xM,-1.05) {$P(C\given\doo{X,A})$};
  \node[term] (v5) at (\xM,-2.05) {$P(C\given\doo{X,A,Y})$};
  \node[term] (v7) at (\xR,-1.05) {$P(Y\given X,A,C)$};
  \node[term] (v8) at (\xR,-2.05) {$P(Y\given\doo{X,A,C})$};
  \node[term] (v9) at (\xL,-3.4) {$P(A\given\doo{X})$};
  \node[term] (v10) at (\xM,-3.4) {$P(C\given\doo{X,A})$};
  \node[term] (v11) at (\xM,-4.4) {$P(C\given\doo{X},A)$};
  \node[term] (v13) at (\xR,-4.4) {$P(Y\given\doo{X},A,C)$};
  \node[term] (v12) at (2.1,-5.4) {$P(A,C\given\doo{X})$};
  \node[term] (v14) at (5.25,-6.4) {$P(A,C,Y\given\doo{X})$};
  \node[qry, font=\fontsize{8}{9.5}\selectfont] (v15) at (5.25,-7.4) {$P(Y\given\doo{X})$};
  \begin{scope}[on background layer]
    \node[grp, fit=(v1)(v2)] (g1) {};
    \node[grp, fit=(v4)(v5)] (g2) {};
    \node[grp, fit=(v7)(v8)] (g3) {};
    \node[grp, fit=(v9)(v10)(v11)(v12)(v13)(v14)(v15)] (g4) {};
  \end{scope}
  \node[gl, anchor=east] at (g1.west) {$Q[A]$\\(\textup{\textsc{IDS}}:\\ancestral)};
  \node[gl, anchor=west] at (g3.east) {$Q[Y]$\\(\textup{\textsc{IDS}}:\\$\CD_{\{Y\}}$)};
  \node[gl] at ($(g2.east)!0.5!(g3.west)$) {$Q[C]$\\(\textup{\textsc{IDS}}:\\ancestral)};
  \node[gl, anchor=west] at (g4.east) {$\CF$,\\then $\rM$};
  \draw[->] (v0) -- node[rl]{M} (v1);
  \draw[->, thick] (v1) -- node[dl, right]{$\Rr{3}{+}_1$} (v2);
  \draw[->] (v3) -- node[rl]{M} (v4);
  \draw[->, thick] (v4) -- node[dl, right]{$\Rr{3}{+}_2$} (v5);
  \draw[->] (v6) -- node[rl]{C} (v7);
  \draw[->, thick] (v7) -- node[dl, right]{$\Rr{2}{+}_3$} (v8);
  \draw[->, thick] (v2) -- node[dl, right]{$\Rr{3}{-}_4$} (v9);
  \draw[->, thick] (v5) -- node[dl, right]{$\Rr{3}{-}_5$} (v10);
  \draw[->, thick] (v10) -- node[dl, right]{$\Rr{2}{-}_6$} (v11);
  \draw[->, thick] (v8) -- node[dl, right]{$\Rr{2}{-}_7$} (v13);
  \draw[->] (v9) -- node[rl]{P} (v12);
  \draw[->] (v11) -- node[rl]{P} (v12);
  \draw[->] (v12) -- node[rl]{P} (v14);
  \draw[->] (v13) -- node[rl]{P} (v14);
  \draw[->] (v14) -- node[rl]{M} (v15);
\end{tikzpicture}
\caption{The derivation DAG returned by gID-DAG for $P(Y\given\doo{X})$ in the diagram $X\to A\to Y$, $X\to C\to Y$, $X\leftrightarrow A$, $X\leftrightarrow C$, with $\pi=(X,A,C,Y)$ and three inputs: two interventional inputs (left and middle) and the observational distribution (right). Each upper box is one call of \textup{\textsc{IDS}}, which computes the factor $Q[S_j]$ from the input above it; the lower box combines the factors. Thick edges are do-steps, with certificate $\sigma_1$: $(A\indep I_Y\given X,C)$ in $\aug{G}{X,C}$; $\sigma_2$: $(C\indep I_Y\given X,A)$ in $\aug{G}{X,A}$; $\sigma_3$: $(Y\indep I_X,I_A,I_C\given X,A,C)$ in $G^+$; $\sigma_4$: $(A\indep I_C,I_Y\given X)$ in $\aug{G}{X}$; $\sigma_5$: $(C\indep I_Y\given X,A)$ in $\aug{G}{X,A}$; $\sigma_6$: $(C\indep I_A\given X,A)$ in $\aug{G}{X}$; $\sigma_7$: $(Y\indep I_A,I_C\given X,A,C)$ in $\aug{G}{X}$. The output of gID is $\sum_{A,C}P(A\given\doo{X,C})\,P(C\given\doo{X,A})\,P(Y\given X,A,C)$.}
\label{fig:iddag:gid}
\end{figure}
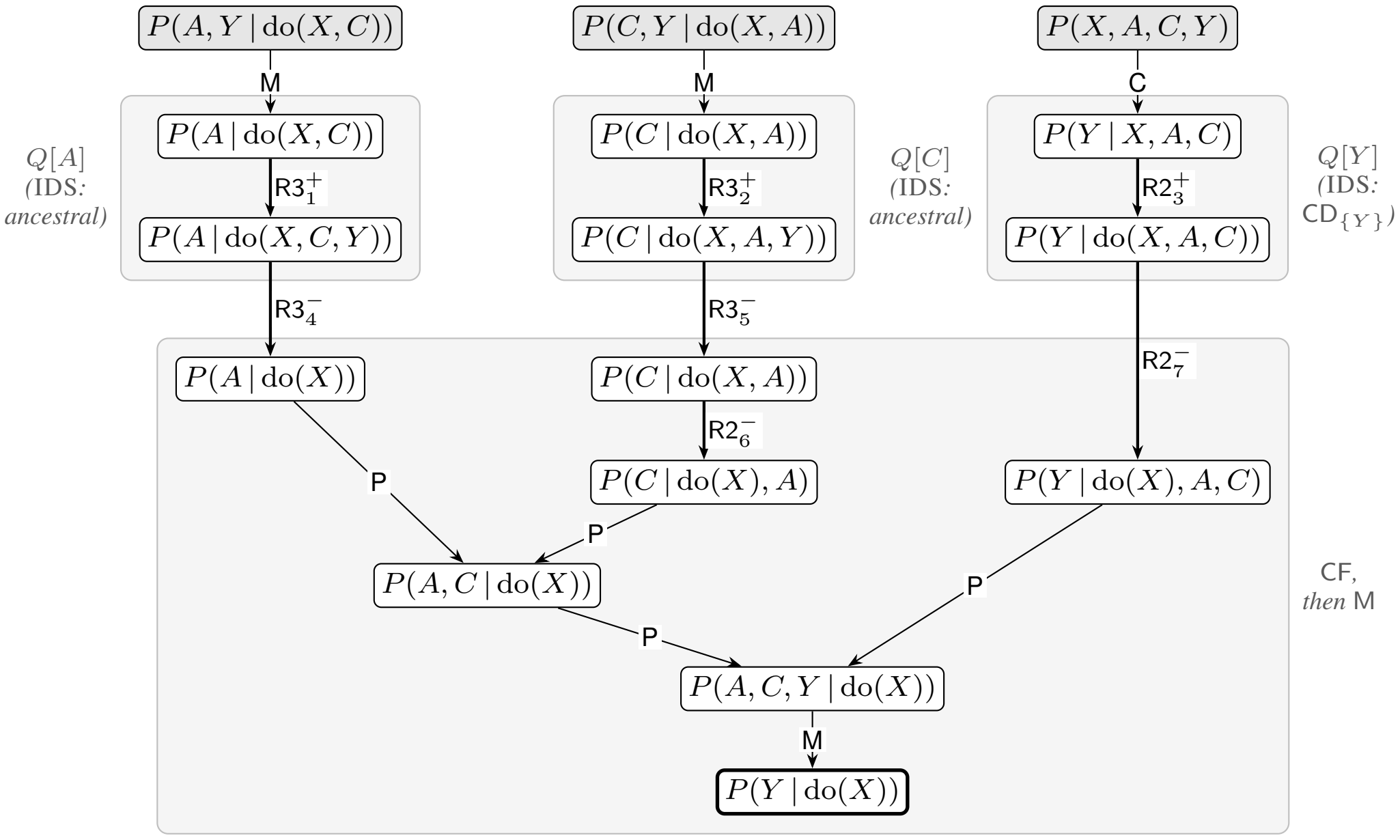

Let $G$ have edges $X\to A\to Y$, $X\to C\to Y$, $X\leftrightarrow A$, and $X\leftrightarrow C$, so that both mediators are confounded with the treatment. The inputs are, in this order, the observational distribution $P(X,A,C,Y)$ and two interventional inputs, each with an intervention on $X$ and one mediator: $Q[\{A,Y\}]=P(A,Y\given\doo{X,C})$ and $Q[\{C,Y\}]=P(C,Y\given\doo{X,A})$. The query $P(Y\given\doo{X})$ is not identifiable from $P(V)$, because of the bows $X\to A$, $X\leftrightarrow A$ and $X\to C$, $X\leftrightarrow C$, and gID also fails when only one of the two interventional inputs is added to $P(V)$.

gID finds $S=\{A,C,Y\}$ with c-components $\{A\}$, $\{C\}$, and $\{Y\}$. For $\{A\}$, \textup{\textsc{IDS}} fails on $P(V)$, and the next input that contains $A$ is the first interventional input; since $Y$ is not an ancestor of $A$, \textup{\textsc{IDS}} marginalizes it, which gives $Q[A]$ after one Rule~3 step ($\sigma_1$). Likewise, $Q[C]$ comes from the second interventional input ($\sigma_2$). $Q[Y]$ comes from $P(V)$ by c-component decomposition, $Q[Y]=P(Y\given X,A,C)$ ($\sigma_3$), and $\CF$ combines the three factors ($\sigma_4$ to $\sigma_7$). Figure~\ref{fig:iddag:gid} shows the derivation DAG, with 16 vertices, three leaves, and 7 do-steps, and the resulting formula
\[
P(Y\given\doo{X})=\sum_{A,C}P(A\given\doo{X,C})\,P(C\given\doo{X,A})\,P(Y\given X,A,C).
\]

Three features of the example are worth noting.
\begin{itemize}[leftmargin=*,itemsep=1pt,topsep=2pt]
\item \emph{Round trips.} $\sigma_5$ repeats $\sigma_2$: $\CF$ removes the intervention on $Y$ that \textup{\textsc{IDS}} added for $Q[C]$. The lazy variant avoids this. It has 13 vertices and 4 do-steps, $\sigma_3$, $\sigma_6$, $\sigma_7$, and $(A\indep I_C\given X)$ in $\aug{G}{X}$ in place of $\sigma_4$.
\item \emph{$\pi$-causality.} The functional of the derivation DAG is $\sum_{A,C}P(A\given\doo{X,C^\circ})\,P(C\given\doo{X,A})\,P(Y\given X,A,C)$, because $\CF$ deletes the later variable $C$ from the first factor. As in Example~\ref{ex:iddag:gid}, it equals the output of gID on $\pi$-causal inputs.
\item \emph{Validation.} Of the 11 diagrams obtained by adding or reversing one edge, the certificate holds in exactly the four in which the formula is valid by ground truth, for both variants: adding $X\to Y$ or $A\to C$, and reversing $X\to A$ or $X\to C$. A bidirected edge between $X$ and $Y$, between $A$ and $C$, or between a mediator and $Y$, an edge $C\to A$, and reversing $A\to Y$ or $C\to Y$ each make the formula invalid, and in each of these cases at least one statement fails.
\end{itemize}
The order of the inputs matters. If the interventional inputs are listed first, gID takes $Q[Y]$ from the first of them instead and returns $\sum_{A,C}P(A,Y\given\doo{X,C})\,P(C\given\doo{X,A})$, which does not use $P(V)$. Its derivation DAG has 15 vertices and 7 do-steps, and its certificate replaces $\sigma_3$ by $(Y\indep I_A\given X,A,C)$ in $\aug{G}{X,C}$.

\subsection{Size of the Derivation DAGs}
\label{app:iddag:size}

We apply the algorithms of this appendix to named examples and to random ADMGs and report the size of the derivation DAGs that they return. Table~\ref{tab:iddag:named} lists ten named examples for \IDDAG. For Table~\ref{tab:iddag:random}, we draw 500 random ADMGs for each $n=3,\dots,8$ and 166 for each $n=9,\dots,12$. A random order is drawn, each directed edge that agrees with it is added with a probability drawn uniformly from $[0.2,0.6]$, and each bidirected edge with a probability drawn uniformly from $[0.1,0.5]$. $X$ and $Y$ are random disjoint sets of one or two vertices each (one vertex each for $n=3$).

\begin{table}[t]
\caption{Named examples. Lines executed by \ID{} and \IDDAG{}, the number of vertices and do-steps of the output of \IDDAG{}, and the formula returned by \ID{} after exact simplification. The derivation DAG yields the same formula, with free variables at their reference values ($Z^\circ$, $W^\circ$).}
\label{tab:iddag:named}
\centering
\footnotesize
\setlength{\tabcolsep}{3pt}
\renewcommand{\arraystretch}{1.15}
\begin{tabular}{@{}p{4.4cm} l l r r l@{}}
\toprule
Diagram & Query & Lines & $|\D|$ & do & Formula\\
\midrule
back-door: $Z\to X\to Y$, $Z\to Y$ & $P(Y\given\doo{X})$ & 1,2,4,6 & 9 & 4 & $\sum_Z P(Z)P(Y\given Z,X)$\\
front-door: $X\to M\to Y$, $X\leftrightarrow Y$ & $P(Y\given\doo{X})$ & 1,2,4,6,7 & 16 & 7 & $\sum_M P(M\given X)\sum_{X'}P(X')P(Y\given X',M)$\\
napkin: $W\to Z\to X\to Y$, $W\leftrightarrow X$, $W\leftrightarrow Y$ & $P(Y\given\doo{X})$ & 2,3,6,7 & 15 & 6 & $\frac{\sum_W P(W)P(X,Y\given W,Z)}{\sum_W P(W)P(X\given W,Z)}$\\
$W\to X\to Y$ & $P(Y\given\doo{X})$ & 3,6 & 4 & 2 & $P(Y\given W,X)$\\
$G_\HR$ of Figure~\ref{fig:hr}a & $P(Y\given\doo{X})$ & 1,2,4,6 & 21 & 11 & $\sum_{A,E,B}P(A)P(E)P(B\given A,E,X)P(Y\given A,E,X,B)$\\
$X_1\to Z\to X_2\to Y$, $X_1\to Y$, $X_1\leftrightarrow Z$, $Z\leftrightarrow Y$ & $P(Y\given\doo{X_1,X_2})$ & 2,3,6,7 & 15 & 6 & $\sum_Z P(Z\given X_1)P(Y\given X_1,Z,X_2)$\\
$X\to Z\to Y_1$, $X\to Y_2$, $Z\to Y_2$, $X\leftrightarrow Y_1$, $Z\leftrightarrow Y_2$ & $P(Y_1,Y_2\given\doo{X})$ & 1,2,4,6,7 & 27 & 11 & $\sum_Z P(Z\given X)P(Y_2\given X,Z)\sum_{X'}P(X')P(Y_1\given X',Z)$\\
$A\to B\to C\to D$, $B\leftrightarrow D$ & $P(D\given\doo{A,C})$ & 1,2,3,7 & 11 & 5 & $\sum_B P(B\given A)P(D\given A,B,C)$\\
bow: $X\to Y$, $X\leftrightarrow Y$ & $P(Y\given\doo{X})$ & 5 & -- & -- & FAIL / $\bott$\\
$X\to Z\to Y$, $X\leftrightarrow Z$ & $P(Y\given\doo{X})$ & 2,4,5 & -- & -- & FAIL / $\bott$\\
\bottomrule
\end{tabular}
\end{table}

\begin{table}[t]
\caption{Random ADMGs: number of instances and of identifiable ones; mean and maximum number of vertices and of do-steps of the output of \IDDAG{}; mean number of vertices and of do-steps of the lazy variant; and the maximum number of recursive calls.}
\label{tab:iddag:random}
\centering
\small
\setlength{\tabcolsep}{5pt}
\begin{tabular}{@{}rrrrrrr@{}}
\toprule
$n$ & instances & identifiable & $|\D|$ mean / max & do mean / max & lazy $|\D|$ / do & calls\\
\midrule
3 & 500 & 471 & 4.5 / 16 & 2.0 / 7 & 3.5 / 1.1 & 6\\
4 & 500 & 419 & 5.7 / 26 & 2.6 / 12 & 5.0 / 1.9 & 8\\
5 & 500 & 408 & 6.7 / 29 & 3.1 / 14 & 5.8 / 2.2 & 9\\
6 & 500 & 406 & 8.3 / 38 & 3.8 / 17 & 7.2 / 2.8 & 11\\
7 & 500 & 391 & 8.1 / 51 & 3.7 / 21 & 7.1 / 2.6 & 12\\
8 & 500 & 366 & 8.9 / 53 & 4.1 / 21 & 7.8 / 3.0 & 14\\
9 & 166 & 126 & 9.1 / 64 & 4.1 / 28 & 8.0 / 3.0 & 12\\
10 & 166 & 122 & 8.5 / 64 & 3.8 / 30 & 7.5 / 2.7 & 13\\
11 & 166 & 110 & 9.1 / 64 & 4.0 / 28 & 8.0 / 2.9 & 13\\
12 & 166 & 102 & 14.8 / 100 & 6.2 / 36 & 13.7 / 5.1 & 15\\
\midrule
all & 3\,664 & 2\,921 & 7.4 / 100 & 3.4 / 36 & 6.5 / 2.4 & 15\\
\bottomrule
\end{tabular}
\end{table}

Of the 3\,664 random instances, 2\,921 are identifiable. Their derivation DAGs have 7.4 vertices and 3.4 do-steps on average, and 6.5 vertices and 2.4 do-steps with the lazy variant. The largest one, for $n=12$, has 100 vertices, and at most 15 recursive calls occur. In 50 instances, the formula of \ID{} has free variables from line~3, as in the napkin example. The mean running time per instance, with both algorithms implemented in Python, is 0.06\,ms for \ID{} and 0.13\,ms for \IDDAG.

For gID-DAG and c-gID-DAG, we draw 400 diagrams for each $n=3,\dots,8$, as above. For each diagram, we draw one unconditional query $P(Y\given\doo{X})$ and one conditional query $P(Y\given\doo{X},Z)$, with $|X|,|Y|,|Z|\in\{1,2\}$ depending on $n$, and two input collections: a random one with two to four sets $A_i$, each containing every vertex with a probability drawn uniformly from $[0.3,0.85]$ and equal to $V$ with probability $0.2$; and $P(V)$ alone. This gives 4\,800 instances per algorithm. gID identifies 3\,781 of them and c-gID 3\,299; 306 and 282 of these use more than one input, and 1\,481 and 1\,334 use $\CF$. On average, the derivation DAGs have 9.6 vertices and 4.5 do-steps for gID (12.1 and 5.3 for c-gID); those of the lazy variant have 4.1 (4.9) do-steps. Table~\ref{tab:iddag:gidnamed} lists the named examples.

By Theorem~\ref{thm:iddag:gid}, gID-DAG and gID induce the same functional on $\pi$-causal inputs. On other compatible inputs, the $\Rr{3}{-}$ steps of $\CF$ need not be vacuous, and the functionals can differ. We evaluate them on the inputs of random models whose diagram, unrelated to $G$, is a complete DAG along a random order with bidirected edges added with probability $0.25$. There, they differ in 119 of the 1\,481 gID instances that use $\CF$ and in 144 of the 1\,334 c-gID instances.

\begin{table}[t]
\caption{Named examples for gID and c-gID. $G_1$: $X\to A\to Y$, $X\to B\to Y$, $X\leftrightarrow A$, $B\leftrightarrow Y$ (Example~\ref{ex:iddag:gid}). $G_2$: $X\to Z\to Y$, $X\leftrightarrow Z$. $G_3$: $Z\to X\to W\to Y$, $Z\leftrightarrow Y$, $X\leftrightarrow W$. $G_4$: $Z\to X\to Y$, $X\leftrightarrow Y$. Inputs are given by their sets $A_i$; the formula is the output of gID or c-gID after exact simplification, written with the inputs.}
\label{tab:iddag:gidnamed}
\centering
\footnotesize
\setlength{\tabcolsep}{3pt}
\renewcommand{\arraystretch}{1.2}
\begin{tabular}{@{}l l l r r l@{}}
\toprule
$G$ & Query & Inputs $A_i$ & $|\D|$ & do & Formula\\
\midrule
$G_1$ & $P(Y\given\doo{X})$ & $V$, $\{A,Y\}$ & 18 & 6 & $\sum_{A,B}P(A\given\doo{X,B})P(B,Y\given X,A)$\\
$G_1$ & $P(Y\given\doo{X})$ & $V$ & -- & -- & FAIL / $\bott$\\
$G_2$ & $P(Y\given\doo{X})$ & $V$, $\{X,Y\}$ & -- & -- & FAIL / $\bott$\\
$G_2$ & $P(Y\given\doo{X})$ & $V$, $\{Z,Y\}$ & 10 & 4 & $\sum_ZP(Z\given\doo{X})P(Y\given X,Z)$\\
$G_1$ & $P(Y\given\doo{X},B)$ & $V$, $\{A,Y\}$ & 19 & 6 & $\frac{\sum_AP(A\given\doo{X,B})P(B,Y\given X,A)}{\sum_AP(A\given\doo{X,B})P(B\given X,A)}$\\
$G_3$ & $P(Y\given\doo{X},Z)$ & $V$, $\{Z,W,Y\}$ & 19 & 7 & $\sum_WP(W\given\doo{X})P(Y\given Z,X,W)$\\
$G_4$ & $P(Y\given\doo{X},Z)$ & $V$, $\{Z,Y\}$ & 4 & 2 & $P(Y\given\doo{X})$ \quad ($W=\{Z\}$)\\
$G_4$ & $P(Y\given\doo{X},Z)$ & $V$ & -- & -- & FAIL / $\bott$\\
\bottomrule
\end{tabular}
\end{table}

\subsection{Targets Certified by ID-DAG}
\label{app:iddag:explore}

All derivation DAGs in this section induce the same functional, $\fID$, so they differ only in their certificates. We repeat the \textsc{obs} setting of Section~\ref{sec:experiments} with $n\in\{5,6\}$: edge probabilities $0.45$ and $0.25$, a query $P(Y\given\doo{X})$ for a random pair with a directed path from $X$ to $Y$, identifiable instances with at least one do-step, 200 instances per $n$, all targets that differ from the source by one edge except deletions, and the same ground truth. We compare \IDDAG{} (Algorithm~\ref{alg:iddag:iddag}) and its lazy variant, each raw and after normalization. We use \ref{rw:n2}, \ref{rw:n3}, and a generalization (N1$'$) of \ref{rw:n1}: if every child of a do-vertex is a marginalization or conditioning vertex with no other parent, \ref{rw:n1} is applied to each child, which copies the do-step once per child. As in Proposition~\ref{prop:normalization}, every new statement follows from the old one by decomposition and weak union, so every target certified before (N1$'$) stays certified.

\begin{table}[t]
\caption{Certified targets as a share of valid targets for four derivation DAGs of the same functional $\fID$. Columns give the mean number of do-steps and the share for all targets other than deletions, followed by added directed edges, added bidirected edges, and reversals. No invalid target was certified.}
\label{tab:iddag:explore}
\centering
\small
\setlength{\tabcolsep}{4.5pt}
\begin{tabular}{@{}llrrrrr@{}}
\toprule
Setting & Derivation DAG & do & all & $+\!\to$ & $+\!\leftrightarrow$ & reverse\\
\midrule
\multirow{4}{*}{\shortstack[l]{$n=5$, 200 instances\\4\,067 targets, 2\,905 valid}}
 & \IDDAG{} & 6.5 & 75.8\% & 76.7\% & 84.8\% & 41.2\%\\
 & \IDDAG{} + (N1$'$), \ref{rw:n2}, \ref{rw:n3} & 6.5 & 85.1\% & 84.8\% & 95.0\% & 52.7\%\\
 & lazy & 4.7 & 89.7\% & 97.2\% & 84.8\% & 76.7\%\\
 & lazy + (N1$'$), \ref{rw:n2}, \ref{rw:n3} & 2.9 & 97.1\% & 99.1\% & 96.3\% & 92.2\%\\
\midrule
\multirow{4}{*}{\shortstack[l]{$n=6$, 200 instances\\6\,139 targets, 4\,571 valid}}
 & \IDDAG{} & 7.4 & 78.9\% & 78.5\% & 87.1\% & 52.5\%\\
 & \IDDAG{} + (N1$'$), \ref{rw:n2}, \ref{rw:n3} & 7.8 & 86.4\% & 85.5\% & 93.7\% & 65.1\%\\
 & lazy & 5.5 & 91.0\% & 96.9\% & 87.1\% & 80.5\%\\
 & lazy + (N1$'$), \ref{rw:n2}, \ref{rw:n3} & 3.8 & 96.1\% & 98.5\% & 94.8\% & 90.8\%\\
\bottomrule
\end{tabular}
\end{table}

Table~\ref{tab:iddag:explore} shows that \IDDAG{} certifies no invalid target but misses many valid ones. Many of its failing steps come from line~2. They state that no vertex outside $\An(Y)$ is an ancestor of $\An(Y)$, so they can fail when a new edge leaves a vertex that is summed out, although the functional often remains valid. The lazy variant removes these statements and raises recall to about 90\%. Normalization then raises it to 96--97\%, almost entirely by~\ref{rw:n3}: the recursive calls of \ID{} intervene on all variables outside a c-component, and line~4 moves most of these interventions back to the conditioning set. Dropping variables (Proposition~\ref{prop:drop}) certifies no further targets here. For context, the derivations found by our search certify about 99\% of the valid targets in the \textsc{obs} settings of Table~\ref{tab:random}, raw and after normalization. Those derivations induce different functionals on different random instances, so the comparison is only indicative.
\end{toappendix}

\begin{toappendix}
\section{Continuous and Mixed Variables}
\label{app:densities}

The main text assumes that every variable has a finite domain. This appendix gives the definitions for general variables and shows that all results except Proposition~\ref{prop:rational} continue to hold, with equalities almost everywhere. Where a proof differs from the one in Appendix~\ref{app:proofs}, we give the difference here.

\subsection{Variables, Models, and Densities}
Each variable $v$ takes values in a standard Borel space $\dom(v)$ with a $\sigma$-finite reference measure $\mu_v$. We call $v$ \emph{discrete} if $\mu_v$ is the counting measure on a countable set and \emph{continuous} if it is the Lebesgue measure; other reference measures are allowed, and discrete and continuous variables may be mixed. For a set $A$ of variables, $\mu_A$ is the product measure on $\dom(A)$. \emph{Almost everywhere} (a.e.) refers to these measures; for discrete variables it means everywhere. The functions of a causal model are measurable, and the model is \emph{positive} if, for every set $B$ of its variables, the distribution of the remaining variables $R$ under $\doo{B{=}b}$ has a density with respect to $\mu_R$ that is jointly measurable in $b$ and positive a.e.~\citep{huang2006identifiability,tikka2021dosearch}. A \emph{density for} a term $\tau=P(A\given\doo{B},C)$ is a measurable function $h$ on $\dom(\Var(\tau))$ that is positive and finite a.e.\ and such that $h(\cdot,b,c)$ is a probability density with respect to $\mu_A$ for a.e.\ $(b,c)$; densities that agree a.e.\ are identified. Densities take the place of the distributions for $\tau$ of Section~\ref{sec:prelim}, which are the densities for $\tau$ when all domains are finite. The $M$-interpretation $\tau^M$ is the conditional density of $A$ given $C{=}c$ under $\doo{B{=}b}$, obtained from the interventional density by marginalization and division, and it is a density for $\tau$ by positivity. The rules of do-calculus hold a.e.\ as functions of all arguments~\citep{forre2020causal}. Compatible inputs, functionals, identification, and validity are defined as in Section~\ref{sec:prelim}, with equality of densities a.e.

\subsection{Formulas and Evaluation Maps}
In a formula, a sum $\sum_Z$ stands for the integral $\int\cdot\,d\mu_Z$. Substitution, however, has no meaning for a continuous variable: a density is determined only a.e., so its value at a single point is arbitrary. We therefore fix for every variable $z$ a reference probability measure $\omega_z\ll\mu_z$ on $\dom(z)$, the point mass at $z^\circ$ if $z$ is discrete, let $\omega_Z=\bigotimes_{z\in Z}\omega_z$, and read $\phi[Z{:=}z^\circ]$ as the average $\int\phi\,d\omega_Z$. With $h$ the density of the parent ($h_1,h_2$ for $\rP$) and $g$ that of the child, the evaluation maps of Table~\ref{tab:rules} become
\begin{align*}
&\Rr{2}{\pm}:\ g=h, &&\Rr{1}{+},\Rr{3}{+}:\ g(a,b,c,z)=h(a,b,c), &&\Rr{1}{-},\Rr{3}{-}:\ g=\textstyle\int h\,d\omega_Z,\\
&\rM:\ g=\textstyle\int h\,d\mu_Z, &&\rC:\ g=h\big/\!\textstyle\int h\,d\mu_{A\setminus Z}, &&\rP:\ g=h_1\cdot h_2,
\end{align*}
and $\sem{v}_h$ is defined from them as in Definition~\ref{def:functional}. For discrete variables, these are the operations of Table~\ref{tab:rules}.

\begin{lemma}[Well-definedness for densities]\label{lem:dens:welldefined}
For every derivation DAG $\D$ and all input densities $h$, compatible or not, each $\sem{v}_h$ is a density for $\tau(v)$, and it is unchanged when the inputs are changed on null sets. In particular, $f_\D$ is a functional for $(\Pi,Q)$.
\end{lemma}
\begin{proof}
By induction along a topological order of $\D$; leaves carry the given densities. It suffices to show that each evaluation map takes densities for the parent terms to a density for the child term, and a.e.-equal arguments to a.e.-equal results. Measurability follows from Tonelli's theorem, as does the fact that a statement that holds a.e.\ on a product space holds, for a.e.\ value of some of the variables, at a.e.\ value of the others; a set $N\times\dom(Z)$ is null whenever $N$ is null. Let $h$ be a density for the parent term, with response set $A$.

\emph{Identity} ($\Rr{2}{\pm}$). Parent and child have the same variables and the same response set, so $h$ is a density for the child.

\emph{Constant extension} ($\Rr{1}{+}$, $\Rr{3}{+}$). $g(\cdot,b,c,z)=h(\cdot,b,c)$ is a probability density for a.e.\ $(b,c)$ and every $z$, hence for a.e.\ $(b,c,z)$, and $g$ is positive and finite a.e.

\emph{Averaging} ($\Rr{1}{-}$, $\Rr{3}{-}$). Write the arguments of $h$ as $(a,b,c,z)$. For a.e.\ $(b,c)$, the set of $z$ at which $h(\cdot,b,c,z)$ is not a probability density is $\mu_Z$-null and hence $\omega_Z$-null, because $\omega_Z\ll\mu_Z$; for such $(b,c)$, $\int g\,d\mu_A=\int\!\int h\,d\mu_A\,d\omega_Z=1$. Likewise, for a.e.\ $(a,b,c)$ the function $h(a,b,c,\cdot)$ is positive $\omega_Z$-a.e., so $g>0$ a.e., and $g<\infty$ a.e.\ because $g(\cdot,b,c)$ integrates to one. If $h=h'$ a.e., then for a.e.\ $(a,b,c)$ the functions $h(a,b,c,\cdot)$ and $h'(a,b,c,\cdot)$ agree $\mu_Z$-a.e., hence $\omega_Z$-a.e., and $g=g'$ a.e.

\emph{Marginalization} ($\rM$). $g=\int h\,d\mu_Z$ satisfies $\int g\,d\mu_{A\setminus Z}=\int h\,d\mu_A=1$ for a.e.\ $(b,c)$, so $g<\infty$ a.e.; and $g>0$ a.e.\ because $h>0$ a.e.\ and $\mu_Z$ is not the zero measure.

\emph{Conditioning} ($\rC$). The denominator $d=\int h\,d\mu_{A\setminus Z}$ is the marginalization of $h$ onto $Z$, hence positive and finite a.e.\ by the previous case. So $g=h/d$ is positive and finite a.e., and $g(\cdot,b,c,z)$ integrates to one wherever $0<d(z,b,c)<\infty$.

\emph{Product} ($\rP$). Let $h_1$ and $h_2$ be densities for $P(A\given\doo{B},C,Z)$ and $P(Z\given\doo{B},C)$. For a.e.\ $(b,c)$, $h_1(\cdot,b,c,z)$ integrates to one for $\mu_Z$-a.e.\ $z$, so $\int\!\int h_1h_2\,d\mu_A\,d\mu_Z=\int h_2\,d\mu_Z=1$. The product of a.e.\ positive and finite functions is positive and finite a.e.

Finally, identity, extension, and product act pointwise, and marginalization and conditioning act by integrals over some of the variables, so a.e.-equal arguments give a.e.-equal results; for averaging this was shown above.
\end{proof}

The reference distributions $\omega_z$ take the role of the reference values. For continuous $Z$, the average of a density over an absolutely continuous $\omega_Z$ is the same for all densities that agree a.e., whereas the value at a single point is not. As for discrete variables (Remark~\ref{rem:reference}), the choice of $\omega$ is immaterial whenever the step is admissible, but fixing it makes ``the same functional'' a well-defined notion across diagrams.

\subsection{Extension of the Results}
Lemma~\ref{lem:local} holds with equalities a.e. For probability vertices, the conditional densities of $M$ under $\doo{B{=}b}$ are obtained from one jointly measurable, a.e.\ positive density by integration and division, and they satisfy the identities of conditional densities a.e.; these identities are the evaluation maps of $\rM$, $\rC$, and $\rP$. For $\Rr{1}{-}$ and $\Rr{3}{-}$, do-calculus gives $\tau(u)^M(a,b,c,z)=\tau(v)^M(a,b,c)$ for a.e.\ $(a,b,c,z)$. By Tonelli's theorem, for a.e.\ $(a,b,c)$ this holds for $\mu_Z$-a.e.\ $z$, hence for $\omega_Z$-a.e.\ $z$, and integrating against the probability measure $\omega_Z$ gives $\int\tau(u)^M\,d\omega_Z=\tau(v)^M$ a.e. The other do-calculus rules are handled as in the discrete case, with equalities a.e. The proof of Theorem~\ref{thm:validation} carries over, with one addition: the equality $r(v)[\tau(u)^M]=r(v)[\sem{u}_h]$ uses that the evaluation maps take a.e.-equal arguments to a.e.-equal results (Lemma~\ref{lem:dens:welldefined}).

The other results of the main text extend as well. Corollaries~\ref{cor:complexity} and~\ref{cor:core} and Propositions~\ref{prop:repair}, \ref{prop:envelope}, \ref{prop:rule1}, and~\ref{prop:nonnecessity} concern graphs, certificates, or the structure of $\D$, and their proofs carry over with sums read as integrals, substitution read as averaging, and equalities a.e.; in the proof of Proposition~\ref{prop:nonnecessity}, $f_\D(h)(x,y)=\int h(y\given x,w)\,h(w\given x)\,d\mu_W(w)=h(y\given x)$ a.e. Proposition~\ref{prop:normalization} holds with one restriction on~\ref{rw:n1}: a conditioning vertex is moved ahead of a do-vertex only if the do-vertex deletes no continuous variable. In the proof, the do-steps act only on variables outside the response set and $\rM$ and $\rC$ only on response variables. Maps that act pointwise in disjoint sets of variables commute, and averaging commutes with marginalization by Tonelli's theorem. Averaging over a continuous variable does not in general commute with the normalization in $\rC$, because the average of a quotient differs from the quotient of the averages, and this is the case that the restriction excludes. In~\ref{rw:n2}, $\int h_1h_2\,d\mu_{Z_1}=(\int h_1\,d\mu_{Z_1})\,h_2$ because $h_2$ does not depend on the variables in $Z_1$. In~\ref{rw:n3}, the averaging that is omitted acts on a density that does not depend on $Z$, and it has no effect because $\omega_Z$ is a probability measure. The certificate part of the proof is unchanged. In Proposition~\ref{prop:drop}, $g_1$ does not depend on $Z_1$ a.e.\ and thus equals its average over $\omega_{Z_1}$, and the rest of the proof carries over. Proposition~\ref{prop:rational} is specific to finite domains, where formulas are finite sums; its consequence for validation needs no extension, because the instance of \citet{kivva2026incompleteness} has binary variables. Proposition~\ref{prop:noderivation} needs no extension either, because its proof uses binary variables.

The results of Appendix~\ref{app:iddag} carry over in the same way. The functional $\fID$, and likewise $f_{\mathrm{gID}}$ and $f_{\mathrm{c\text{-}gID}}$, average their free variables over $\omega$ instead of substituting reference values, and the statements on functionals hold a.e. A density $h$ is $\pi$-causal if each $h_{\le u}$ agrees a.e.\ with a function that does not depend on the variables in $B^{>u}$. In the proof of Lemma~\ref{lem:iddag:causal}, the sums over response variables become integrals, whose order may be exchanged by Tonelli's theorem, $\pi$-causality is also preserved by averaging intervention variables over $\omega$, and fact~(c) follows from Lemma~\ref{lem:dens:welldefined}. In the proof of Theorem~\ref{thm:iddag:main}(iv), the $\Rr{3}{-}$ steps of line~3 average $W$ over $\omega$, as $\fID$ does with the free variables.
\end{toappendix}

\begin{toappendix}
\section{Robustness Profile: Salt and Blood Pressure}
\label{app:profile}
This appendix gives the robustness profile (Section~\ref{sec:envelopes}) of a published formula. \citet{karvanen2021dosearch} estimate the effect of salt-adding behavior $X$, the habits of adding salt in cooking and at the table, on blood pressure $Y$. The effect is mediated by salt intake $Z$. Two data sources are combined: a survey provides $P(X,Z,W,E)$, and a meta-analysis of randomized trials that reduce salt intake provides $P(Y\given\doo{Z},W)$. Here, $W$ consists of age, gender, ethnicity, and hypertension status, and $E$ of education and the frequency of eating out ($H$ in the original paper); as there, each of the two is represented by one vertex. The diagram $G$ in Figure~\ref{fig:profile}a allows unobserved confounding between $X$ and $Y$ and between $W$ and $E$. Appendix~\ref{app:densities} covers continuous variables such as $Y$ and $Z$.

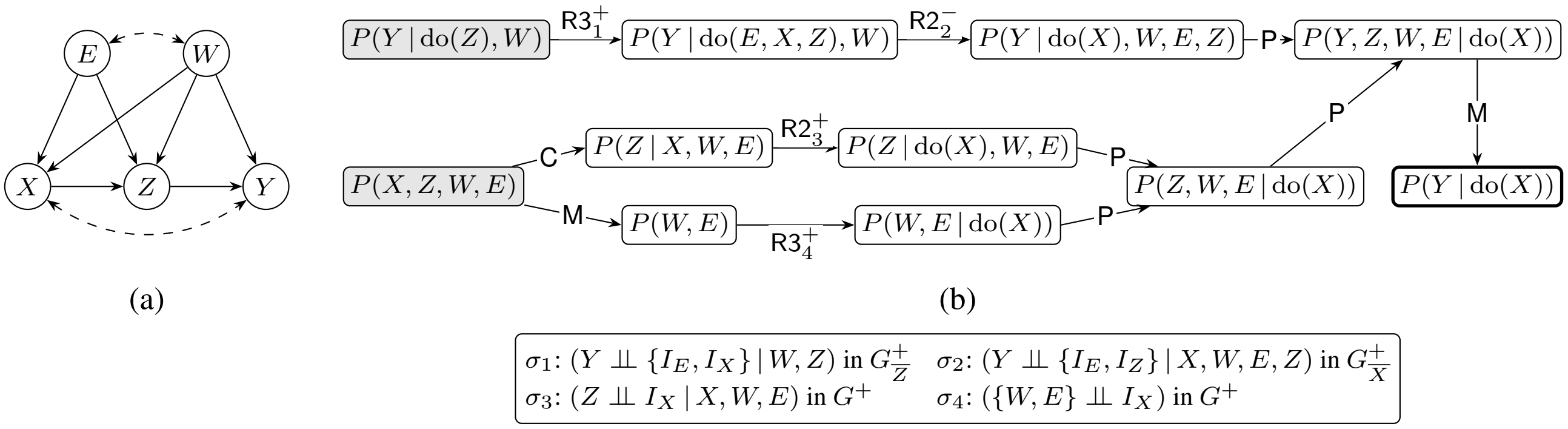
\begin{figure}[ht]
\centering
\begin{tikzpicture}[x=1cm,y=1cm,
  term/.append style={font=\fontsize{8}{9.5}\selectfont},
  dl/.append style={inner sep=0.5pt, font=\footnotesize},
  rl/.append style={font=\footnotesize\sffamily}]
  \begin{scope}
    \node[vtx] (X) at (0,0) {$X$};
    \node[vtx] (Z) at (1.3,0) {$Z$};
    \node[vtx] (Y) at (2.6,0) {$Y$};
    \node[vtx] (E) at (0.65,1.45) {$E$};
    \node[vtx] (W) at (1.95,1.45) {$W$};
    \draw[->] (X) -- (Z); \draw[->] (Z) -- (Y);
    \draw[->] (W) -- (X); \draw[->] (W) -- (Z); \draw[->] (W) -- (Y);
    \draw[->] (E) -- (X); \draw[->] (E) -- (Z);
    \draw[bi] (X) to[bend right=35] (Y);
    \draw[bi] (E) to[bend left=25] (W);
    \node at (1.3,-1.25) {(a)};
  \end{scope}
  \begin{scope}[xshift=3.45cm]
    \node[inp] (t0) at (1.12,1.6) {$P(Y\given\doo{Z},W)$};
    \node[term] (t1) at (4.54,1.6) {$P(Y\given\doo{E,X,Z},W)$};
    \node[term] (t2) at (8.33,1.6) {$P(Y\given\doo{X},W,E,Z)$};
    \node[inp] (s0) at (0.98,0) {$P(X,Z,W,E)$};
    \node[term] (z1) at (3.66,0.42) {$P(Z\given X,W,E)$};
    \node[term] (z2) at (6.70,0.42) {$P(Z\given\doo{X},W,E)$};
    \node[term] (w1) at (3.66,-0.42) {$P(W,E)$};
    \node[term] (w2) at (6.70,-0.42) {$P(W,E\given\doo{X})$};
    \node[term] (p1) at (9.84,0) {$P(Z,W,E\given\doo{X})$};
    \node[term] (p2) at (11.83,1.6) {$P(Y,Z,W,E\given\doo{X})$};
    \node[qry] (q) at (12.37,0) {$P(Y\given\doo{X})$};
    \draw[->] (t0) -- node[dl, above]{$\Rr{3}{+}_1$} (t1);
    \draw[->] (t1) -- node[dl, above]{$\Rr{2}{-}_2$} (t2);
    \draw[->] (s0) -- node[rl]{C} (z1.west);
    \draw[->] (s0) -- node[rl]{M} (w1.west);
    \draw[->] (z1) -- node[dl, above]{$\Rr{2}{+}_3$} (z2);
    \draw[->] (w1) -- node[dl, below]{$\Rr{3}{+}_4$} (w2);
    \draw[->] (z2.east) -- node[rl]{P} (p1);
    \draw[->] (w2.east) -- node[rl]{P} (p1);
    \draw[->] (t2) -- node[rl]{P} (p2);
    \draw[->] (p1) -- node[rl]{P} (p2);
    \draw[->] (q |- p2.south) -- node[rl]{M} (q);
    \node at (6.70,-1.25) {(b)};
  \end{scope}
  \node[draw, rounded corners=2pt, font=\fontsize{8}{9.5}\selectfont, inner sep=3pt, anchor=north] at (10.15,-1.6) {%
    \begin{tabular}{@{}l@{\quad}l@{}}
    $\sigma_1$: $(Y\indep\{I_E,I_X\}\given W,Z)$ in $\aug{G}{Z}$ & $\sigma_2$: $(Y\indep\{I_E,I_Z\}\given X,W,E,Z)$ in $\aug{G}{X}$\\[2pt]
    $\sigma_3$: $(Z\indep I_X\given X,W,E)$ in $G^+$ & $\sigma_4$: $(\{W,E\}\indep I_X)$ in $G^+$
    \end{tabular}};
\end{tikzpicture}
\caption{(a) Source diagram $G$ for the effect of salt-adding behavior $X$ on blood pressure $Y$ through salt intake $Z$, with background variables $W$ and $E$ \citep[Fig.~3]{karvanen2021dosearch}. (b) Derivation of~\eqref{eq:salt} and its certificate $\sigma_1,\dots,\sigma_4$, drawn as in Figure~\ref{fig:dg}.}
\label{fig:profile}
\end{figure}

The search returns the derivation in Figure~\ref{fig:profile}b, which induces the published formula
\begin{equation}\label{eq:salt}
P(Y\given\doo{X})=\sum_{W,E,Z}P(W,E)\,P(Z\given X,W,E)\,P(Y\given\doo{Z},W).
\end{equation}

We first consider changes of a single edge. Adding or reversing one edge of $G$ gives 16 diagrams. Table~\ref{tab:profile} lists for each of them whether~\eqref{eq:salt} is certified and, if not, which statements of the certificate are violated. Formula~\eqref{eq:salt} is certified in six of the diagrams: the background variables may affect each other, and they may share unobserved causes with salt-adding behavior or with salt intake. It is valid but not certified if $Z\to Y$ is reversed: then neither $X$ nor $Z$ affects $Y$, and both sides of~\eqref{eq:salt} equal $P(Y)$. In the other nine diagrams, \eqref{eq:salt} is not valid.

\begin{table}[ht]
\caption{Robustness profile of formula~\eqref{eq:salt}: all diagrams obtained from $G$ in Figure~\ref{fig:profile}a by adding or reversing one edge. All other additions and reversals would create a directed cycle.}
\label{tab:profile}
\centering
\small
\begin{tabular}{@{}lll@{}}
\toprule
Edge & Violated statements & Meaning\\
\midrule
\multicolumn{3}{@{}l}{\emph{Added edges}}\\
$W\to E$, $E\to W$ & none (certified) & one set of background variables affects the other\\
$W\leftrightarrow X$, $E\leftrightarrow X$ & none (certified) & unobserved confounding of background variables and salt-adding behavior\\
$W\leftrightarrow Z$, $E\leftrightarrow Z$ & none (certified) & unobserved confounding of background variables and salt intake\\
$X\to Y$ & $\sigma_1$ & salt-adding behavior affects blood pressure other than through salt intake\\
$E\to Y$ & $\sigma_1$ & education or eating out affects blood pressure directly\\
$W\leftrightarrow Y$, $E\leftrightarrow Y$ & $\sigma_2$ & unobserved confounding of background variables and blood pressure\\
$Z\leftrightarrow Y$ & $\sigma_2$ & unobserved confounding of salt intake and blood pressure\\
$X\leftrightarrow Z$ & $\sigma_3$ & unobserved confounding of salt-adding behavior and salt intake\\
\midrule
\multicolumn{3}{@{}l}{\emph{Reversed edges}}\\
$E\to X$ & $\sigma_4$ & salt-adding behavior affects education or eating out\\
$W\to X$ & $\sigma_1$, $\sigma_4$ & salt-adding behavior affects a variable in $W$, such as hypertension status\\
$X\to Z$ & $\sigma_3$ & salt intake affects salt-adding behavior\\
$Z\to Y$ & $\sigma_2$, $\sigma_3$ & blood pressure affects salt intake\\
\bottomrule
\end{tabular}
\end{table}

To interpret the profile, consider the violated statements, which show the assumption that each change contradicts. By $\sigma_1$, given $W$, salt-adding behavior and the variables in $E$ have no effect on blood pressure when salt intake is set by an intervention. By $\sigma_2$, blood pressure under $\doo{X}$ depends, given $W$, on $E$ and $Z$ in the same way whether these are observed or set by an intervention. This statement fails for $Z\leftrightarrow Y$ even though the trials intervene on salt intake: under $\doo{X}$, salt intake varies with the unobserved confounder, whereas in the trials it does not. By $\sigma_3$, the association between salt-adding behavior and salt intake given $W$ and $E$ is the effect of salt-adding behavior, and by $\sigma_4$, salt-adding behavior does not affect $W$ and $E$. For the six added edges that are not certified and for the reversal of $W\to X$, the Jacobian rank test (Appendix~\ref{app:experiments}) shows that the query is not identifiable from the inputs, so no other formula can replace~\eqref{eq:salt} without additional data. If $E\to X$ or $X\to Z$ is reversed, the search finds another formula.

Finally, we consider sets of edges, because edges that are certified alone need not be certified together. The edges $W\to E$, $W\leftrightarrow X$, and $E\leftrightarrow X$ are certified as a set, and so are $W\to E$, $W\leftrightarrow Z$, and $E\leftrightarrow Z$; the same holds with $E\to W$ in place of $W\to E$. By Proposition~\ref{prop:envelope}, each of these four tests also covers all subsets. In contrast, $\sigma_3$ fails whenever one of $W\leftrightarrow X$, $E\leftrightarrow X$ and one of $W\leftrightarrow Z$, $E\leftrightarrow Z$ are added together. For example, $W\leftrightarrow X$ and $E\leftrightarrow Z$ open the path $I_X\to X\leftrightarrow W\leftrightarrow E\leftrightarrow Z$, on which $X$, $W$, and $E$ are conditioned colliders, and~\eqref{eq:salt} is not valid. The formula thus tolerates unobserved confounding of the background variables with salt-adding behavior or with salt intake, but not with both.
\end{toappendix}

\end{document}